\documentclass[11pt,letterpaper]{article}
\usepackage[T1]{fontenc}
\usepackage[utf8]{inputenc}
\usepackage{lmodern}
\usepackage[margin=1in]{geometry}
\usepackage{titling}
\pretitle{\centering\LARGE}\posttitle{\par\vskip .6em}
\preauthor{\par\centering\large}\postauthor{\par}\predate{}\postdate{}
\usepackage{amsmath,amssymb,amsthm,mathtools}
\usepackage{microtype}
\usepackage{enumitem}
\usepackage{tikz}
\usetikzlibrary{arrows.meta,positioning,calc}
\usepackage[numbers]{natbib}
\usepackage{xcolor}
\usepackage{hyperref}
\usepackage{bookmark}
\usepackage[capitalise,noabbrev,nameinlink]{cleveref}
\hypersetup{
 bookmarksnumbered=true,
 bookmarksopen=true,
 bookmarksopenlevel=1,
 colorlinks=true,
 linkcolor=blue!50!black,
 citecolor=blue!50!black,
 urlcolor=blue!50!black,
 pdftitle={Reflected Entropy and the Holant Dichotomy},
 pdfauthor={Chenghua Liu},
 pdfsubject={Exact tensor contraction and ordinary complex Holant on finite domains},
 pdfkeywords={reflected entropy, mutual information, Holant, tensor networks, counting complexity}
}
\newtheorem{theorem}{Theorem}[section]
\newtheorem{lemma}[theorem]{Lemma}
\newtheorem{proposition}[theorem]{Proposition}
\newtheorem{corollary}[theorem]{Corollary}
\numberwithin{equation}{section}
\setlist{topsep=4pt,itemsep=2pt,parsep=0pt}
\allowdisplaybreaks[1]
\ifdefined\pdfglyphtounicode
\newcommand{\mapdelimiters}[1]{%
  \pdfglyphtounicode{parenleft#1}{0028}\pdfglyphtounicode{parenright#1}{0029}%
  \pdfglyphtounicode{bracketleft#1}{005B}\pdfglyphtounicode{bracketright#1}{005D}%
  \pdfglyphtounicode{braceleft#1}{007B}\pdfglyphtounicode{braceright#1}{007D}%
  \pdfglyphtounicode{floorleft#1}{230A}\pdfglyphtounicode{floorright#1}{230B}%
  \pdfglyphtounicode{ceilingleft#1}{2308}\pdfglyphtounicode{ceilingright#1}{2309}%
  \pdfglyphtounicode{angbracketleft#1}{27E8}\pdfglyphtounicode{angbracketright#1}{27E9}}
\mapdelimiters{big}\mapdelimiters{Big}\mapdelimiters{bigg}\mapdelimiters{Bigg}
\fi

\makeatletter
\newcommand{\resultmark}[1]{%
  \ifnum\value{subsection}=0
    \bookmark[level=2,dest=\@currentHref]{#1 \thetheorem.\space\@currentlabelname}%
  \else
    \bookmark[level=3,dest=\@currentHref]{#1 \thetheorem.\space\@currentlabelname}%
  \fi}
\newcommand{\algorithmstep}[1]{%
  \par\smallskip\noindent\phantomsection
  \def\@currentlabelname{#1}%
  \bookmark[level=3,dest=\@currentHref]{#1}%
  \textbf{#1.}\enspace}
\makeatother
\newcommand{\step}[1]{\par\smallskip\noindent\textbf{#1.}\enspace}

\colorlet{sea}{blue!60!black}
\colorlet{muted}{black}
\colorlet{ink}{black}
\newcommand{\C}{\mathbb C}\newcommand{\R}{\mathbb R}
\newcommand{\Z}{\mathbb Z}\newcommand{\Q}{\mathbb Q}\newcommand{\F}{\mathbb F}
\newcommand{\Tr}{\operatorname{Tr}}
\newcommand{\GL}{\operatorname{GL}}
\newcommand{\End}{\operatorname{End}}\newcommand{\rank}{\operatorname{rank}}
\newcommand{\im}{\operatorname{im}}\newcommand{\supp}{\operatorname{supp}}
\newcommand{\diag}{\operatorname{diag}}\newcommand{\swap}{\operatorname{Swap}}
\newcommand{\Span}{\operatorname{span}}\newcommand{\vecop}{\operatorname{vec}}
\newcommand{\Ad}{\operatorname{Ad}}
\newcommand{\ket}[1]{\lvert #1\rangle}\newcommand{\bra}[1]{\langle #1\rvert}
\newcommand{\FP}{\mathsf{FP}}\newcommand{\hard}{\#\mathsf P}
\newcommand{\Hol}{\operatorname{Holant}}
\newcommand{\DD}{\mathcal D}\newcommand{\CC}{\mathcal C}
\newcommand{\Sig}{\mathcal F}
\newcommand{\HS}{\mathrm{HS}}\newcommand{\KL}{\operatorname{KL}}
\newcommand{\one}{\mathbf 1}\newcommand{\EE}{\mathbb E}
\newcommand{\Alg}{\mathcal A}
\newcommand{\id}{\operatorname{id}}
\newcommand{\Choi}{\operatorname{Choi}}
\newcommand{\Fix}{\operatorname{Fix}}

\title{Reflected Entropy and the Holant Dichotomy}
\author{Chenghua Liu\\[3pt]
  {\normalsize Institute of Software, Chinese Academy of Sciences, Beijing, China}\\[1pt]
  {\small\href{mailto:liuch.russell@gmail.com}{\texttt{liuch.russell@gmail.com}}}}
\date{}

\begin{document}
\maketitle

\begin{abstract}
We characterize equality between reflected entropy and mutual information by a
single polynomial equation $p_d(\rho)=0$ in the entries of a bipartite state
$\rho$ of local dimension $d$. The polynomial is homogeneous and nonnegative on
states. We construct it by translating a condition for exact quantum recovery
into a rank bound on a matrix of tensor contractions.

The same polynomial yields a dichotomy for ordinary complex Holant on finite
domains. Let $\Sig$ be a finite family of complex tensors over a domain of size $d$.
If $p_d$ vanishes on every tensor $T$ represented by a network over $\Sig$ with
four open indices, then all closed networks over $\Sig$ can be contracted exactly
in polynomial time. If instead $p_d(T)\ne0$ for some such $T$, then contraction is
$\hard$-hard, even when the input consists of just two permutations specifying how
to connect copies of $T$. The polynomial $p_d(T)$ is itself an integer linear
combination of such contractions on $q$ copies of $T$, where $q$ depends only on $d$.
\end{abstract}

\section{Introduction}\label{sec:intro}
Many counting problems in combinatorics and statistical physics amount to the
contraction of a tensor network: a tensor is placed at each vertex of a graph, an
index is assigned to each edge, and one sums, over all such assignments, the product
of the entries selected at the vertices. The Holant framework, which grew out of
Valiant's holographic algorithms~\cite{valiant}, asks how the complexity of this
computation depends on the tensors that are allowed. The aim is a dichotomy: every
finite family should be either tractable or $\hard$-hard, with an explicit criterion
telling the two cases apart. In this paper we prove such a dichotomy for ordinary
complex Holant on domains of every finite size. What we find perhaps most interesting
is the form the criterion takes. It is a single polynomial identity, and on quantum
states the same polynomial detects precisely when the reflected entropy of a bipartite
state equals its mutual information or, equivalently, when a natural quantum recovery
problem for its canonical purification admits an exact solution.

We begin with an example that already exhibits the phenomenon. Suppose that two
parties share $n$ Bell pairs. Relabelling the pairs does no harm as long as both
parties relabel them in the same way. What happens if they permute their qubits
independently?

Write $\ket{\Phi}=(\ket{00}+\ket{11})/\sqrt{2}$, and let $\pi,\sigma\in S_n$ be the
permutations applied by the two parties, where $S_n$ is the symmetric group on
$\{1,\dots,n\}$. With the qubits grouped by party, the overlap with the original state is
\[
 \bra{\Phi}^{\otimes n}(P_\pi\otimes P_\sigma)\ket{\Phi}^{\otimes n}
    =2^{-n}\sum_{x\in\{0,1\}^n}\one_{\pi x=\sigma x}
    =2^{c(\pi^{-1}\sigma)-n},
\]
where $P_\pi\ket{x}=\ket{\pi x}$, the string $\pi x$ is obtained from $x$ by moving
bit $j$ to position $\pi(j)$, and $\one_{\pi x=\sigma x}$ is the indicator of the
condition $\pi x=\sigma x$. This condition forces $x$ to be constant on each cycle of
the relative permutation $\pi^{-1}\sigma$, so it leaves one free bit for each cycle;
here $c(\tau)$ denotes the number of cycles of a permutation $\tau$, fixed points
included.

Once the overlap is written as a trace, nothing prevents us from replacing
$\ket{\Phi}\bra{\Phi}$ by an arbitrary operator $T$ on $X\otimes Y$, where $X$ and
$Y$ are $d$-dimensional systems. We regard $T^{\otimes n}$ as an operator on
$X^{\otimes n}\otimes Y^{\otimes n}$, and let $P_\pi$ and $P_\sigma$ permute the $n$
copies of $X$ and of $Y$, respectively. The tensor network obtained in this way, in
which $n$ copies of $T$ are wired together along the two permutations, is a
\emph{two-loop cover} of $T$.

\medskip
\noindent\begin{minipage}[c]{.42\linewidth}
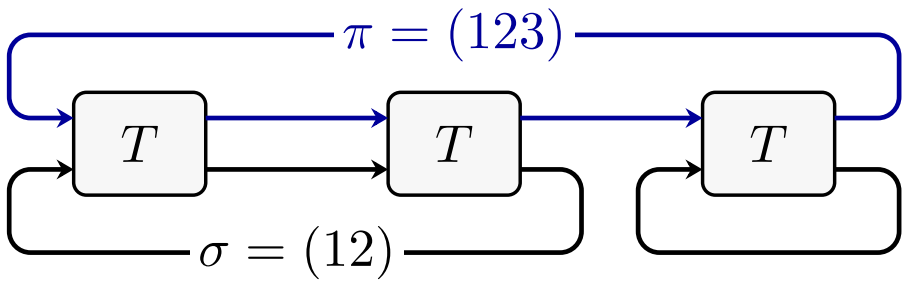
\centering
\begin{tikzpicture}[x=1.04cm,y=1cm,every node/.style={font=\small},
  track/.style={rounded corners=4pt,line width=.88pt},
  arr/.style={-{Stealth[length=3.2pt,width=3.7pt]}}]
\foreach \n in {0,1,2}{
 \draw[draw=ink,fill=ink!3,rounded corners=2.4pt,line width=.65pt] (2*\n-.42,-.34) rectangle (2*\n+.42,.34);
 \node[text=ink] at (2*\n,0) {$T$};
}
\draw[track,sea,arr] (.42,.17)--(1.58,.17);
\draw[track,sea,arr] (2.42,.17)--(3.58,.17);
\draw[track,sea,arr] (4.42,.17)--(4.83,.17)--(4.83,.72)--(-.83,.72)--(-.83,.17)--(-.42,.17);
\draw[track,muted,arr] (.42,-.17)--(1.58,-.17);
\draw[track,muted,arr] (2.42,-.17)--(2.81,-.17)--(2.81,-.72)--(-.83,-.72)--(-.83,-.17)--(-.42,-.17);
\draw[track,muted,arr] (4.42,-.17)--(4.83,-.17)--(4.83,-.72)--(3.17,-.72)--(3.17,-.17)--(3.58,-.17);
\node[fill=white,text=sea,inner sep=1.5pt] at (2,.72) {$\pi=(123)$};
\node[fill=white,text=muted,inner sep=1.5pt] at (1,-.72) {$\sigma=(12)$};
\end{tikzpicture}
\end{minipage}\hfill
\begin{minipage}[c]{.55\linewidth}
The $X$-output of copy $j$ feeds the $X$-input of copy $\pi(j)$, and its
$Y$-output feeds the $Y$-input of copy $\sigma(j)$. The value of the network is
\[
 Z_{\pi,\sigma}(T)=\Tr\big[(P_\pi\otimes P_\sigma)T^{\otimes n}\big].
\]
\end{minipage}
\medskip

Now replace each Bell pair by a classical counterpart: two uniformly random bits
that agree with probability $2/3$. The resulting state $\rho_{\rm cl}=\diag(2,1,1,2)/6$,
written in the basis $\ket{00},\ket{01},\ket{10},\ket{11}$, has the same marginals as
the Bell state, yet its two-loop covers behave very differently. To evaluate $Z_{\pi,\sigma}(\rho_{\rm cl})$, assign a bit to each cycle
of $\pi$ and to each cycle of $\sigma$. Every position $j$ lies on one cycle of each
kind and contributes a factor $1/3$ if their bits agree and $1/6$ otherwise.
The sum over the bit assignments is the partition function of a two-state spin
system on the cycles.

For a Bell pair it suffices to count cycles, whereas for $\rho_{\rm cl}$ evaluating
the same contraction, given $\pi$ and $\sigma$, is $\hard$-hard. This distinction
has an entropic counterpart: the reflected entropy equals the mutual information
for a Bell pair and strictly exceeds it for $\rho_{\rm cl}$ (Section~\ref{sec:gap}).
We show that a single integer linear combination of the values $Z_{\pi,\sigma}$ detects this
equality. We then let $T$ range over the networks with four open ends that can be
built from a fixed family of tensors, and show that the same test determines the
complexity of contracting arbitrary closed networks over that family.

To state the result precisely, let $D$ be a finite set of size $d\ge1$. A function
$f:D^r\to\C$ is called a \emph{signature} of arity $r$; we regard it as a tensor
whose $r$ indices range over $D$. Fix a finite family $\Sig$ of signatures with
entries in a number field $K$. A closed network over $\Sig$ is a multigraph $H$
together with a signature $f_v\in\Sig$ at each vertex $v$, whose arguments are
identified with the incident edge ends in a specified order, a loop being counted
twice. For an edge labelling $\lambda:E(H)\to D$, let $\lambda|_v\in D^{r_v}$ list the
labels at $v$ in this order, where $r_v$ is the arity of $f_v$. Given $H$, the
\emph{Holant problem} $\Hol_D(\Sig)$ asks for the exact value in $K$ of
\[
 Z(H)=\sum_{\lambda:E(H)\to D}\prod_{v\in V(H)} f_v(\lambda|_v).
\]

\subsection{The four-port dichotomy}
In \emph{ordinary} Holant each edge contracts its ends by the bilinear pairing
$u^{\mathsf T}v$. Neither complex conjugates nor arbitrary unary signatures are
available for free. A \emph{gadget} is a network with some indices left
uncontracted. Its ordered open ends are its \emph{ports}. We also allow bare
wires, each of which identifies two indices. Designating two ports as inputs
and two as outputs turns a four-port gadget into an operator $T$ on $X\otimes Y$,
where $X$ and $Y$ have bases indexed by $D$. Its \emph{two-loop base} is the
cover with $n=1$, obtained by joining each output to the corresponding input.

\begin{theorem}[Four-port dichotomy]\label{thm:main}\resultmark{Theorem}
For each $d$ one can compute a homogeneous polynomial
\begin{equation}\label{eq:poly}
    p_d(T)=\sum_{\pi,\sigma\in S_q}c_{\pi,\sigma}Z_{\pi,\sigma}(T),
       \qquad q=q(d)\ge1,\quad c_{\pi,\sigma}\in\Z .
\end{equation}
If $p_d$ vanishes on all four-port gadgets over $\Sig$, then $\Hol_D(\Sig)\in\FP$.
Otherwise $\Hol_D(\Sig)$ is $\hard$-hard even on two-loop covers of any
such gadget $T$ with $p_d(T)\ne0$.
\end{theorem}

The criterion quantifies over \emph{all} four-port gadgets, even when $\Sig$ consists
of a single signature. We call a gadget $T$ with $p_d(T)\ne0$ a \emph{witness}. Each
term of the test involves $q$ copies of $T$, whereas the hard instances keep $T$
fixed and let the number of copies grow. Since expanding each copy of $T$ yields a
network over $\Sig$, hardness holds for $\Hol_D(\{T\})$ and $\Hol_D(\Sig)$ alike.
Throughout, reductions are polynomial-time Turing reductions.

Every witness is genuinely four-partite (Theorem~\ref{thm:decide}). A \emph{cut}
partitions the four ports into two nonempty sets. The rank across a cut is the
rank of the matrix obtained by grouping the indices on each side. For a witness
this rank is at least two on all seven cuts.

If a family of maximum arity $r$ has a witness, then it has a connected one on
at most $B(d,r)=(r+1)^{O_d(1)}$ vertices (Corollary~\ref{cor:finitecuts}).
Building on this bound, Section~\ref{sec:search} gives a deterministic algorithm that
finds a smallest connected witness or certifies that none exists. For fixed $d$, it
runs in polynomial time when the signatures are given by their full tables of values
(\emph{dense tables}) over a common number field supplied with the input. The search
relies on averaging over the orthogonal group.

On the tractable side, the evaluation algorithm does not need to construct $p_d$.
Section~\ref{sec:parameters} extends the theorem from number fields to arbitrary
fixed complex entries.

\subsection{Quantum recovery and the Markov gap}\label{sec:gap}
We now explain what $p_d$ measures. We write $XY$ for $X\otimes Y$ and, for an
operator $\rho$ on $XY$, write $\rho_X=\Tr_Y\rho$ and $\rho_Y=\Tr_X\rho$ for its
marginals; the same convention applies to other subsystems. For a pure state $\rho$
on $XY$, the calculation carried out for Bell pairs goes through in a Schmidt basis,
and each cycle of length $\ell$ in $\pi^{-1}\sigma$ contributes a factor
$\Tr(\rho_X^\ell)$. For an arbitrary operator $\rho$ and any $n$-cycle $\gamma\in S_n$
we have
\[
 Z_{\gamma,\id}(\rho)=\Tr(\rho_X^n),\qquad
 Z_{\id,\gamma}(\rho)=\Tr(\rho_Y^n),\qquad
 Z_{\gamma,\gamma}(\rho)=\Tr(\rho^n).
\]
As $n$ varies, these moments determine the spectra of $\rho_X$, $\rho_Y$ and $\rho$.
For a state $\rho$ they therefore determine the mutual information
\[
 I(X:Y)_\rho=S(X)_\rho+S(Y)_\rho-S(XY)_\rho,
 \qquad S(A)_\rho=-\Tr(\rho_A\log\rho_A),
\]
where $S(A)_\rho$ is the von Neumann entropy of the marginal on a subsystem $A$.
Thus two-loop covers see at least the mutual information. The polynomial $p_d$
detects something finer, namely whether the mutual information coincides with the
reflected entropy. To define the latter, let $X'Y'$ be a copy of $XY$ and form the
\emph{canonical purification}
\[
 \ket{\sqrt{\rho}}_{XYX'Y'}
    =\sum_{a,b}(\sqrt{\rho})_{a,b}\ket{a}_{XY}\ket{b}_{X'Y'} ,
\]
where $\{\ket a\}$ is a fixed product basis of $XY$, copied to $X'Y'$. Let
$\omega=\ket{\sqrt\rho}\bra{\sqrt\rho}$ be the corresponding density operator. The \emph{reflected entropy} is the entropy of $\omega$
across the cut $XX'\mid YY'$, that is, $S_R(X:Y)_\rho=S(XX')_\omega$~\cite{df}.
Since the marginal of $\omega$ on $X'Y'$ is the transpose $\rho^{\mathsf T}$ in this
basis, purity gives
$S(XYX')_\omega=S(Y')_\omega=S(Y)_\rho$, and consequently
\[
 \begin{aligned}
 I(Y:X'\mid X)_\omega
    &=S(XY)_\omega+S(XX')_\omega-S(X)_\omega-S(XYX')_\omega\\
    &=S_R(X:Y)_\rho-I(X:Y)_\rho .
 \end{aligned}
\]
The difference on the right is the \emph{Markov gap}~\cite{hps}. Strong
subadditivity~\cite{lr} implies that it is nonnegative. By the equality
condition~\cite{petz,hjpw}, it vanishes precisely when $Y$ can be recovered
from $X$ alone, in the sense that some channel (completely positive
trace-preserving map) $\mathcal R$ from $X$ to $XY$ satisfies
\[
                (\mathcal R\otimes\id_{X'})(\omega_{XX'})=\omega_{XYX'} .
\]
The reference system $X'$ is essential here. Preparing a fresh copy of $\rho$ would
restore the state of $XY$, but would in general destroy its correlations with $X'$.

\step{The equality case}
Let $M$ be a nonzero positive semidefinite operator on $XY$, and restrict $X$ and $Y$
to the supports of $M_X$ and $M_Y$, respectively. We say that $M$ has \emph{matched
form} if, up to unitary identifications, there are orthogonal decompositions
\begin{equation}\label{eq:positive}
 \begin{gathered}
   X=\bigoplus_i U_i\otimes V_i,\qquad Y=\bigoplus_i W_i\otimes\overline V_i,\\
   M=\bigoplus_i A_i\otimes B_i\otimes\ket{\psi_i}\bra{\psi_i},
 \end{gathered}
\end{equation}
whose summands we call \emph{sectors}. Here $\overline V_i$ is the conjugate space of
$V_i$, the operators $A_i$ and $B_i$ are positive definite on $U_i$ and $W_i$,
respectively, and $\ket{\psi_i}$ is a unit vector of full Schmidt rank in
$V_i\otimes\overline V_i$. In the second line the tensor factors have been reordered,
and the blocks with unequal labels, which vanish, have been omitted. Operationally,
matched form means that both parties can read off the same classical label $i$ and
that, conditioned on $i$, they hold independent private states together with a single
shared pure state.

For a state $\rho$ on two $d$-dimensional systems we prove that $p_d(\rho)\ge 0$ and
\begin{equation}\label{eq:markov}
 p_d(\rho)=0
   \quad\Longleftrightarrow\quad \rho\text{ has matched form}
   \quad\Longleftrightarrow\quad S_R(X:Y)_\rho=I(X:Y)_\rho .
\end{equation}
The first equivalence is what links the entropic question to ordinary Holant; we prove
it in Section~\ref{sec:growth}. The second follows from the characterization of
equality due to Zou et al.~\cite[Theorem~4]{sots}.

\medskip
\noindent\begin{minipage}[c]{.41\linewidth}\centering
\begin{tikzpicture}[x=1cm,y=1cm,every node/.style={font=\small},
   party/.style={draw=ink,fill=ink!3,rounded corners=2pt,line width=.55pt},
   pair/.style={line width=.8pt}]
 \draw[party] (-3.03,-.30) rectangle (-1.05,.30);
 \draw[party] (1.05,-.30) rectangle (3.03,.30);
 \draw[party,densely dashed] (-1.04,1.30) rectangle (1.04,1.90);
 \node at (-2.58,0) {$U_i$}; \node at (-1.49,0) {$V_i$};
 \node at (1.49,0) {$\overline V_i$}; \node at (2.58,0) {$W_i$};
 \node at (-.57,1.6) {$U'_i$}; \node at (.57,1.6) {$W'_i$};
 \draw[pair,rounded corners=5pt] (-2.58,.30) -- (-2.58,1.6) -- (-1.04,1.6);
 \draw[pair,rounded corners=5pt] (2.58,.30) -- (2.58,1.6) -- (1.04,1.6);
 \node at (-1.83,1.15) {$\ket{a_i}$}; \node at (1.83,1.15) {$\ket{b_i}$};
 \draw[pair,sea] (-1.05,0) -- (1.05,0)
      node[midway,above=1pt] {$\ket{\psi_i}$};
 \node at (-2.04,-.58) {$X$}; \node at (2.04,-.58) {$Y$};
 \node at (0,2.19) {$Z$};
\end{tikzpicture}
\end{minipage}\hfill
\begin{minipage}[c]{.565\linewidth}
Zou et al.\ phrase the equality case in terms of a purification on $XYZ$.
Let $Z$ record the sector and purify the two private states separately,
by systems $U'_i$ and $W'_i$ in $Z$. The resulting pairs $\ket{a_i}$ on $U_i U'_i$ and $\ket{b_i}$ on $W_i W'_i$
close a triangle with $\ket{\psi_i}$. Conversely, tracing out $Z$ from an
orthogonal sum of such triangles yields \eqref{eq:positive}.
\end{minipage}
\medskip

One direction of the entropic characterization can be checked directly. Suppose that a
state $\rho$ has matched form, let $p_i$ be the probability of sector $i$, and let
$\eta_i$ be the marginal of $\ket{\psi_i}$ on $V_i$.
The private states drop out of the mutual information, and in each sector of the
canonical purification they become pure states lying on a single side of the cut
$XX'\mid YY'$. Writing $H(p)$ for the Shannon entropy of the label, we therefore obtain
\[
              I(X:Y)_\rho=H(p)+2\sum_i p_i S(\eta_i)=S_R(X:Y)_\rho .
\]

\step{Bell pairs and classical bits}
For the Bell state this formula gives $S_R=I=2\log 2$. More generally, every pure
bipartite state has matched form, while a full-rank state has matched form precisely
when it is a product. To see how the condition separates operators of higher rank,
consider the diagonal operators
\[
     E=\sum_i\ket{ii}\bra{ii},\qquad
     M_t=\sum_{i,j}t^{\one_{i\ne j}}\ket{ij}\bra{ij},\qquad 0<t<1,\quad d\ge2 .
\]
Both have rank at least two across every cut, so the rank condition on witnesses
does not distinguish them. The operator $E$ has matched form with $d$ one-dimensional
sectors: the parties share a classical label and nothing else, and accordingly each
connected component of a network over $E$ contributes $d$. The positive definite
operator $M_t$, by contrast, is not a product, since its table of diagonal entries
$(t^{\one_{i\ne j}})_{i,j}$ has the nonzero $2\times2$ minor $1-t^2$. By \eqref{eq:markov} and homogeneity, $p_d(E)=0$ while $p_d(M_t)>0$.
For $d=2$ we have $\rho_{\rm cl}=M_{1/2}/3$, so Theorem~\ref{thm:main} yields the
hardness claimed at the outset. For the state proportional to $M_t$,
Section~\ref{sec:entropy} computes the channel on $X$ obtained by recovering $Y$
and then tracing it out.

Every gadget over $M_t$ has even arity. With fewer than four ports one obtains only
scalars and matrices, and networks of these reduce to products of scalars and traces
of matrix products. Four ports are the fewest that allow two cycles to interact.

\subsection{Proof strategy}\label{sec:strategy}
Our approach is to express exact recovery as a rank condition on a matrix of ordinary
contractions. A rank bound is equivalent to the vanishing of minors and is therefore a
Zariski-closed condition. Consequently, a violation anywhere in the Zariski closure of
a family of \emph{diagrams} (gadgets built from fixed tensors) implies a violation on an actual diagram, and we may work freely
in such closures.

The first task is to recover the adjoint, which ordinary Holant does not provide.
Fix a connected network and form its covers, the networks obtained by taking several
copies of every vertex and permuting the copies of each edge independently. A change
of basis $g$ at one end of an edge, together with $g^{-\mathsf T}$ at the other end,
preserves all cover values. At a point of minimum norm in the closure of the orbit of
the vertex tensors under these changes, the marginals at the two ends of every edge
agree up to transposition, and this balance persists under tensor powers. In
Section~\ref{sec:ordinary} we use it to show that adjoints lie in the Zariski closure
of scalar multiples of diagrams built from this balanced representative.

With adjoints available, quantum information enters. Given a bipartite state in this
closure, apply the Petz recovery channel~\cite{petz} for discarding $Y$ and then
discard $Y$ again. The resulting
channel on $X$ is idempotent precisely when the Markov gap vanishes. Otherwise its
fixed points yield a positive definite nonproduct interaction on a subspace.
Differentiating a log partition function then produces commuting observables on two
copies, whose joint spectrum defines a hard classical spin model~\cite{bg}. We simulate
this model by interpolation, using covers alone.

If recovery always succeeds, we can instead compare the sector labels of two copies
and swap their shared factors (the $V_i$ in~\eqref{eq:positive}) when the labels agree. Section~\ref{sec:controls} uses
these operations to find a single decomposition of each edge that is valid at both of
its ends. Once the labels are fixed, all that remains are stabilizer states and pure
states shared by pairs of factors.

To turn this into a single polynomial, we observe that any failure of recovery can
already be witnessed on two single wires (Corollary~\ref{cor:width}). To detect it,
leave $k$ inputs and $k$ outputs of one wire type open, and let $L_m$ be the span of
$A^{\otimes m}$ as the boundary tensor $A$ varies. In the recovery case only finitely
many tensors occur up to local changes of basis, so $\dim L_m\le m^{O_d(k)}$ for large
$m$. A state with positive Markov gap, on the other hand, supplies an independent
direction for every even subset of the $k$ positions, which gives
$\dim L_m=\Omega_k(m^{2^{k-1}-1})$. For suitable $k$ and $m$ these bounds separate.
Pairing each diagram with the reversal of another, obtained by reversing all its
wires, produces a matrix of ordinary contractions which, on states, is a Gram matrix
for $L_m$. A sum of its principal minors is $p_d$
(Section~\ref{sec:finitecriterion}).

Finally, the balanced representative may live in a large number field. The algorithm
in Section~\ref{sec:algorithm} recovers the local factors directly over small residue
fields. Relative entropy minimization justifies this step in \cref{sec:bridge}.
The algorithm evaluates stabilizer overlaps and matrix traces, and then sums over the
classical labels by grouping proportional rows of the label tables, as in counting
CSP~\cite{cc}.

\subsection{Related work}\label{sec:related}
\pdfbookmark[3]{Independent and concurrent work}{intro.concurrent}
\step{Independent and concurrent work}
Zhou~\cite[Theorems~1.3 and~1.5]{zhou} proves a dichotomy for
the same model, building on his analysis of binary gadgets~\cite{zhouStructure}.
Both proofs yield hardness on two-loop covers and the matched form~\eqref{eq:positive}.
Zhou's equations characterize when an individual two-loop base passes, and
his algorithm finds a smallest connected gadget whose base
fails~\cite[Corollaries~1.7 and~1.8]{zhou}. Ours finds a smallest connected
gadget $T$ with $p_d(T)\ne0$ (Section~\ref{sec:search}). This condition
certifies failure of the base and holds for at least one gadget of every
failing family (Corollary~\ref{cor:finitecuts}). On quantum states,
$p_d(\rho)=0$ holds exactly when $S_R=I$.

Notes shared by R.~Curticapean give a symmetry test for Holant with
adjoints~\cite{adjointdraft} and characterize ordinary Holant hardness via
positive definite nonproduct interactions~\cite[Theorem~1.6]{ordinarydraft}.
A third manuscript~\cite[Theorem~1.3]{connectiondraft} proves a growth
dichotomy for the ranks of entrywise powers of connection matrices,
analogous to the one in Section~\ref{sec:growth}.

\pdfbookmark[3]{Holant and counting CSP}{intro.csp}
\step{Holant and counting CSP}
Cai, Lu and Xia~\cite{clx} encoded counting CSP in Holant by placing a $k$-ary
equality signature at each variable with $k$ occurrences. An ordinary wire
identifies two indices, but copying to three or more positions need not be
possible. We can copy the sector labels in~\eqref{eq:positive} and thus recover
the row structure familiar from counting CSP~\cite{cc,cspdec}.

\pdfbookmark[3]{Boolean Holant}{intro.boolean}
\step{Boolean Holant}
Early dichotomies covered symmetric complex signatures~\cite{vanishing} and
arbitrary nonnegative signatures~\cite{lw}. For real weights, Cai, Fu and
Shao~\cite{cfs} used entanglement to classify families containing a nonzero
signature of odd arity. Shao and Cai~\cite{sc} proved the full real dichotomy.
For complex weights, Meng et~al.~\cite{mwxz} obtained an
$\FP^{\mathsf{NP}}$ versus $\hard$-hard dichotomy in the odd-arity case.
Guan, Shao and Shi~\cite{gss} improved the upper bound to $\FP$ by solving
the remaining cases of counting weighted Eulerian orientations.

If all signatures have even arity, every gadget has an even number of open
ends. The simplest gadgets with open ends are then binary, and composing them
in series amounts to multiplying matrices. Xia~\cite{xia} studied the groups
that arise from these matrices up to scalar multiples. Liu and
Meng~\cite[Theorem~1.1]{lmDiseq} proved a dichotomy for complex Boolean Holant
when binary disequality is available as a vertex signature. Liu, Meng and
Wang~\cite{bool} removed this assumption and completed the Boolean classification.

\pdfbookmark[3]{Larger domains}{intro.domains}
\step{Larger domains}
Cai, Guo and Williams~\cite{cgw} classified ordinary Holant for a single
symmetric ternary signature invariant under permutations of the domain.
For $\Hol^*$, where all unary signatures are freely available, Cai, Lu and
Xia~\cite{clxThree} treated a single symmetric ternary signature on a
three-element domain. On the same domain, Cai and Ihm classified symmetric
families of arbitrary arity, first for real weights~\cite{ciReal} and then for
complex weights~\cite{ciComplex}. Li~\cite{liStar} extended the real case to
every finite domain with real unaries. For a single real symmetric ternary
signature, Liu and Meng~\cite{lmStar} allowed all complex algebraic unaries
on any finite domain.

\pdfbookmark[3]{Tensor networks and quantum circuits}{intro.tensors}
\step{Tensor networks and quantum circuits}
Cai and Young~\cite{cy} relate equality of Holant values to orbit closure.
For uniform projected entangled pair states, Acuaviva et al.~\cite{peps}
use the same permutation contractions as our two-loop covers and likewise
work with minimum-norm representatives of gauge orbits. Our dimension
comparison is motivated by work on exact circuit amplitudes~\cite{amp} and
additive estimation~\cite{additive}, and our use of $\log\Tr\exp$ adapts
the maximum entropy argument for planar graph homomorphisms~\cite[Lemma~3.3]{plgh}.

Liu and Meng~\cite[Theorems~1.2 and~1.3]{mult} give a local criterion for the
multiplicative approximation of circuit output probabilities. In their model,
the hard case occurs precisely when a circuit with computational-basis
preparations and postselection realizes a one-qubit map with singular values
$s_1>s_2>0$. For ordinary Holant, the witness is a four-port gadget $T$
with $p_d(T)\ne0$.

\section{Hardness from quantum correlations}\label{sec:ordinary}

Fix a connected network over $\Sig$ with at least one edge, called a \emph{base}.
When is it $\hard$-hard to evaluate its covers? Theorem~\ref{thm:positive}
gives a sufficient condition in terms of the positive operators generated by the
base. In Section~\ref{sec:finitecriterion} we show that the two-loop base of
every witness satisfies this condition.

We first balance the base by taking a limit of changes of basis on its edges.
If the balanced representative is zero, every cover has value zero. Otherwise
consider the tensors represented by diagrams over the balanced representative.
The Zariski closure of their scalar multiples is closed under adjoints, although
ordinary Holant provides no complex conjugation. If this closure contains a
nonzero positive operator on two bundles of wires that lacks matched
form~\eqref{eq:positive}, then evaluating covers is $\hard$-hard.

Section~\ref{sec:interpolation} explains which elements of
the closure can be inserted into a polynomial-time reduction. Section~\ref{sec:entropy}
relates matched form to the Markov gap through the Petz recovery channel. A matched
operator yields the comparison of sector labels and the swap of shared factors, whereas
an operator without matched form yields a positive definite interaction that is not a
product. Section~\ref{sec:continuation} converts such an interaction into a
$\hard$-hard classical spin model that can be simulated by covers.

An ordinary wire pairs $u$ and $v$ by the bilinear form $u^{\mathsf T}v$. For
$u=(1,\mathrm i)^{\mathsf T}$ we have $u^{\mathsf T}u=0$, whereas $u^*u=2$.
If $f\ne 0$ and $\bar f$ are both available, joining corresponding slots of
$f$ and $\bar f$ gives a reduced density matrix up to normalization.
Guan, Shao and Tang~\cite{gst} use this observation in their dichotomy for
Boolean families closed under conjugation. Here, without assuming that $\bar f$ is
available, we obtain adjoints in a closure of the allowed diagrams.

\step{Balancing the two ends of a wire}
We allow binary equalities in the base and can suppress them by joining their
incident wires. A bare circle (a closed wire without vertices) contributes $d$.
Orient each edge $e$ and give it a distinct type $V_e=\C^d$. Its two ends, or
\emph{slots}, $e^+$ and $e^-$ carry $V_e$ and its dual $V_e^*$, respectively. A
change of basis $g_e$ at $e^+$ together with $g_e^{-\mathsf T}$ at $e^-$ leaves
their contraction unchanged. These changes define an action of
$G=\prod_e\GL(V_e)$, whose elements we call \emph{edge gauges}, on the tuple
$x=(x_v)_v$ of vertex tensors, each of which lies in the tensor product of its
slot spaces. For $n\ge1$, an $n$-fold \emph{cover} of the base takes $n$ copies of
each vertex and, for each edge $e$, joins the $n$ copies of $e^+$ to those of
$e^-$ along a permutation in $S_n$.

Choose a tuple $y$ of minimum squared norm $\sum_v\|y_v\|^2$ in the orbit closure
$\overline{Gx}$; for orbits of complex algebraic groups the Zariski and Euclidean
closures agree. By the Kempf--Ness theorem~\cite{kn}, the minima form one unitary
orbit, $Gy$ is closed, and the stabilizer of $y$ is closed under adjoints. For
opposite slots $e^+$ at $v$ and $e^-$ at $w$, the minimum condition reads
\[
    \Tr_{\ne e^+}(y_v y_v^*) =
    \bigl(\Tr_{\ne e^-}(y_w y_w^*)\bigr)^{\mathsf T},
\]
where $\Tr_{\ne e^+}$ traces out all slots of $v$ other than $e^+$. Indeed, along
$g_e=\exp(tH)$ with $H$ Hermitian, the derivative of the squared norm at zero is
twice the trace pairing of $H$ with the difference of these two operators;
convexity along Hermitian exponentials and polar decomposition give the converse.
We call this equality of unnormalized marginals \emph{balance}. It applies equally
to the two distinct slots of a loop.

Taking traces and using connectivity shows that all vertex norms are equal. Unless
$y=0$, we restrict each edge to the support of its marginal and take dual
orthonormal bases at opposite ends. A \emph{typed diagram} wires copies of the
$y_v$ by matching slots of a given type with slots of its dual. Every closed
diagram without bare circles is a cover of the base: each edge matches the copies
of its endpoints bijectively, so by connectivity all vertices occur equally often.
Its contraction is therefore a polynomial invariant of $G$, hence constant on
$\overline{Gx}$, and takes the same value on $y$ as on $x$.

\step{Why the closure contains adjoints}
For each ordered boundary (an ordered list of open slot types), let $\CC$ be the
Zariski closure of scalar multiples of the tensors represented by typed diagrams
on $y$ with that boundary. Together these sets form the \emph{diagram cone}; we
suppress the boundary from the notation. Since tensor products and contractions
are polynomial maps, the cones are closed under wiring, although they need not be
closed under addition. In orthonormal coordinates we identify $V^*$ with $\bar V$
and write $A^*$ for the adjoint. Bending an output into a dual input transposes
that index; the following argument supplies complex conjugation as well.

Fix $m\ge1$ and regroup $z=(y_v^{\otimes m})_v$ by slot, so that each slot carries
$V_e^{\otimes m}$ or its dual. Each one-slot marginal becomes the $m$th tensor
power of the original one, so $z$ is balanced even for the full group
$\prod_e\GL(V_e^{\otimes m})$ acting on the enlarged wires. Its orbit is therefore
closed, and its stabilizer, being closed under adjoints, fixes the dual vector
$w=(y_v^*)^{\otimes m}$ for any chosen $v$.

Consequently, $gz\mapsto gw$ is a well-defined regular equivariant map on the
closed orbit. We extend its coordinates polynomially to the ambient space and
average over the unitary group; by Zariski density, the resulting polynomial map
is equivariant for the full group. By polarization and the first fundamental
theorem for the general linear group~\cite{weyl}, it is a linear combination of
contractions pairing dual slots of like type. On ungrouping the slots, each
contraction uses \emph{the same wiring} in every copy. Thus
\[
       (y_v^*)^{\otimes m}\in
           \Span\{T^{\otimes m}:T\text{ is a typed diagram with the boundary of }y_v^*\}.
\]
A homogeneous polynomial of degree $m$ is a linear functional on such powers, so
every homogeneous identity satisfied by the diagrams also holds at $y_v^*$. Since
scalar multiples were allowed and $m$ was arbitrary, $y_v^*\in\CC$. Taking adjoints
of diagrams and conjugating the equations of their closures then shows that the
entire cone is closed under adjoints.

\step{The positive test}
A \emph{bundle} is a tensor product of typed wires, possibly dualized, and a
bundle endomorphism in $\CC$ is a \emph{return}. We use \emph{positive} for
positive semidefinite, and call an operator on $X\otimes Y$ a \emph{nonproduct} if
it is not of the form $A\otimes B$. A base \emph{passes} if $y=0$ or every nonzero
positive return on $X\otimes Y$, for any bundles $X,Y$, has matched
form~\eqref{eq:positive} on its marginal supports, and \emph{fails} otherwise; a
family passes if all its bases pass. Since the minima are unitarily equivalent,
the test does not depend on our choices. A positive return in matched form is
\emph{matched}. On either side of it, the \emph{sectors} are the summands
in~\eqref{eq:positive}, the \emph{private} and \emph{shared factors} are the $U_i$
and $V_i$ (respectively $W_i$ and $\overline V_i$), and the projection onto
\emph{equal sectors} of two copies is $\sum_iP_i\otimes P_i$, where $P_i$ projects
onto the $i$th sector.

\begin{theorem}[Positive returns]\label{thm:positive}\resultmark{Theorem}
Evaluating covers of a failing base is $\hard$-hard.
On two copies of either side of a matched return, $\CC$ contains the
projection onto equal sectors and the swap of the shared factors
restricted to that subspace.
\end{theorem}

Section~\ref{sec:controls} uses the two operations in the second assertion.
For hardness, we extract a positive definite nonproduct operator and use it to
simulate a hard spin model. Both steps require an efficient way to insert certain
tensors from $\CC$ into a network.

\subsection{Interpolation and compression}\label{sec:interpolation}

An element of $\CC$ need not be the value of a diagram. We first show that
certain spectral operations on returns preserve membership in $\CC$. We then
explain how a reduction can interpolate invertible returns and restrict wires
to subspaces cut out by projections in $\CC$.

A \emph{gate} is a fixed tensor that we insert into networks. We call a gate
\emph{oracle available} if evaluating closed diagrams with insertions of that gate
reduces in polynomial time to evaluating covers; we require this for any fixed list
of gates used together. For the reductions we always choose algebraic data: by real
closed field transfer, $y$ and the support bases can be chosen algebraic. Fix a
number field containing their entries. We call a typed diagram multiplied by a
scalar from this field \emph{actual}, since the scalar can be handled separately in
a query. Because the field is infinite, actual tensors are Zariski dense in each
cone, and hence in any irreducible component, as one sees by first removing the
other components. In each degree, a finite basis of the evaluation functionals
defines the identities of the cone over that field. Positivity, rank conditions
and matched form in fixed dimensions are semialgebraic, so any failure also has an
algebraic witness.

\step{Spectral operations in the cone}
For a return $A$, let $P_\lambda$ be its generalized spectral projections (onto
its generalized eigenspaces along the others). If $\chi$ is a multiplicative
character (a homomorphism into $\C^\times$) of the group generated by the nonzero
eigenvalues of $A$, then
\[
                       A[\chi]=\sum_{\lambda\ne 0}\chi(\lambda)P_\lambda
                       \quad\text{belongs to }\CC .
\]
To see this, let $f$ be a polynomial vanishing on $\CC$. For $\lambda\ne0$, put
$N_\lambda=(A-\lambda I)P_\lambda$. For any $m$ with $N_\lambda^m=0$, the binomial
theorem gives
\[
 A^jP_\lambda=\sum_{\kappa=0}^{m-1}\binom{j}{\kappa}
       \lambda^{j-\kappa}N_\lambda^\kappa P_\lambda .
\]
For large $j$, $A^j$ annihilates the generalized zero eigenspace, so substitution
in $f(A^j)=0$ gives $\sum_\beta p_\beta(j)\beta^j=0$ with distinct nonzero bases
$\beta$, each a product of eigenvalues, and polynomials $p_\beta$. Successive shift
differences show that every $p_\beta$ is zero. Write
$f(\sum_{\lambda\ne0}\mu_\lambda P_\lambda)=\sum_\gamma C_\gamma\mu^\gamma$ in
variables $\mu_\lambda$. Nilpotent terms enter only through $\binom{j}{\kappa}$
with $\kappa\ge1$, which vanish at $j=0$; hence the constant term of $p_\beta$ is
$\sum_{\lambda^\gamma=\beta}C_\gamma$, and it vanishes. Since
$\chi(\lambda^\gamma)=\chi(\lambda)^\gamma$, we obtain
$f(A[\chi])=\sum_\beta\chi(\beta)\sum_{\lambda^\gamma=\beta}C_\gamma=0$. For
positive $A$ this yields every real power on the support, the exponent zero giving
the support projection $\supp A$. For invertible $A$, evaluating the original
expansion, including the Jordan terms, at $j=-1$ also gives $A^{-1}\in\CC$.

\step{Interpolating an invertible return}
Since invertibility is an open condition, actual invertible diagrams are dense
among invertible returns, and a fixed finite subset of them suffices for
interpolation. More generally, let $\mathcal S$ be a semigroup of invertible
$n\times n$ matrices over a number field $K$; by the inverse argument above, its
closure $G_0$ in $\GL_n$ is a group. Choose a finite subset of $\mathcal S$ whose
generated semigroup has closure of largest dimension. The identity component $H$
of this closure does not change under finite enlargements of the subset, by
inclusion and dimension, so for each $s\in\mathcal S$ some power $s^a$ lies in $H$.

In fact one exponent works for every $s$. Let $N$ be the least common multiple of
the orders of roots of unity of degree at most $n![K:\Q]$. For a polynomial $f$
vanishing on $H$, expand $f(s^j)$ as above. Setting $j=at$ (with $s^a\in H$)
groups the bases with equal $a$th powers. Within each group their ratios are roots
of unity in the splitting field of the characteristic polynomial of $s$, so their
$N$th powers also agree. Each grouped polynomial therefore vanishes identically,
whence $f(s^N)=0$. By density, $g^N\in H$ for all $g\in G_0$, and differentiating
at the identity gives $\operatorname{Lie}G_0=\operatorname{Lie}H$. Thus $H$ is
the identity component of $G_0$, and adding one actual representative of each
component gives a finite set generating a dense semigroup.

For $\ell$ identical insertions of a matrix $A$, the output is linear in the
vector of degree-$\ell$ monomials in the entries of $A$, which has length
$\binom{\ell+n^2-1}{n^2-1}$ (polynomial in $\ell$ for fixed $n$). Starting at the
identity, we grow a basis of such vectors by right multiplication by the chosen
generators, which acts linearly. Once the span stabilizes, it contains the vectors
of all words, hence of every matrix in the affine closure (the Zariski closure
among all $n\times n$ matrices, including singular ones). We query the words giving
the basis and interpolate the target. Word lengths, query counts and bit costs over
fixed number fields are polynomial, and a fixed list of gates is eliminated one at
a time.

The same argument works if only $U(\text{word})V$ can be inserted, for fixed
outside maps $U,V$, provided $UV$ is available for the empty word; it then
supplies $UAV$ for any fixed algebraic $A$ in the affine closure.

\step{Restricting to a subspace}
Suppose $P=\iota\iota^*\in\CC$ is an algebraic orthogonal projection, with
$\iota:S\hookrightarrow X$ an isometric inclusion. We can then use $S$ as a new
wire type in a reduction, with precisely the restricted cones, that is, the tensors
that become members of $\CC$ when each new slot is extended by zero to $X$.

To implement a join on $S$ without assuming that $P$ is oracle available, let $D$
be an irreducible component of the cone of returns on $X$ through $P$, and let $r$
be the maximum rank of its elements. The variety
$\overline{DD^*}=\overline{\{ab^*:a,b\in D\}}$ is irreducible and contains $P$, so
we can choose an actual diagram $q\in\overline{DD^*}$ with
\[
                \rank q^2=r,\qquad A=\iota^*q\iota\ \text{invertible}.
\]
These open conditions hold at $aa^*$ (for any $a\in D$ of rank $r$) and at $P$,
respectively, and actual products are dense since $D^*$ is also a component.
Factor $q=UV$ through dimension $r$. Then $VTU$ is generically invertible on
$\overline{DD^*}$ (witnessed by $T=q$), so $VPU$ lies in the affine closure of
the invertible $VTU$ with $T$ actual. Taking all such matrices (allowing
$T\notin\overline{DD^*}$) gives a semigroup, since
$(VT_1U)(VT_2U)=V(T_1qT_2)U$, and we can interpolate with outside maps $U,V$ via
\[
          U(VT_1U)\cdots(VT_\ell U)V=qT_1q\cdots T_\ell q .
\]
This makes $qPq$ oracle available.

Using $\iota^*q$ at each new output and $q\iota$ at each new input inserts
exactly $qPq$ at every internal join. The two maps extend to $Pq$ and $qP$ in
the old cone. Conversely, the positive integer powers of $PqP$ put
$\iota A^{-1}\iota^*$ in the old cone by the inverse argument on $S$. For example,
if $\iota Z\iota^*$ lies there, then so does $T=\iota A^{-1}ZA^{-1}\iota^*$, with
$\iota^*qTq\iota=Z$. Applying this correction at each new slot and using density
yields all restricted tensors. The construction repeats on any fixed number of
subspaces.

\subsection{The Markov gap and a recovery channel}\label{sec:entropy}

We now relate the positive test to the Markov gap of Section~\ref{sec:gap}. We
show that a positive return is matched exactly when its Petz recovery channel,
followed by discarding $Y$, is idempotent; otherwise the fixed points of this
channel yield a positive definite nonproduct block in $\CC$.

Fix a nonzero positive return $M$ on $X\otimes Y$, normalize it to trace one,
restrict both systems to their marginal supports, and set $\sigma=\Tr_Y M$. The
Petz recovery channel~\cite{petz} for discarding $Y$, with reference state $M$, is
\[
 R(Z)=\sqrt M\bigl(\sigma^{-1/2}Z\sigma^{-1/2}\otimes I_Y\bigr)\sqrt M .
\]
Here and below, inverses of positive operators are taken on the support and
extended by zero on the kernel. The map $R$ is completely positive, with
$\Tr R(Z)=\Tr(\sigma^{-1/2}Z\sigma^{-1/2}\sigma)=\Tr Z$, and tracing out $Y$ again
gives the channel $F=\Tr_Y\circ R$ on $X$. Viewed as tensors with a row and a
column index for each system, both channels belong to $\CC$ by the spectral
operations of Section~\ref{sec:interpolation}. We always have $R(\sigma)=M$ and
$F(\sigma)=\sigma$. Can a second application of $F$ change the output of the
first?

For the operator $M_t$ of Section~\ref{sec:gap}, write $w_{ij}=t^{\one_{i\ne j}}$.
After normalization $\sigma=I/d$, and on matrix units
\[
 F(\ket{i}\bra{j})=
   \frac{\sum_a\sqrt{w_{ia}w_{ja}}}{1+(d-1)t}\ket{i}\bra{j} .
\]
The diagonal units are fixed, whereas each off-diagonal unit is multiplied by
$(2\sqrt t+(d-2)t)/(1+(d-1)t)$. For $0<t<1$ this factor lies strictly between zero
and one, so $F^2\ne F$. At $t=0,1$ the continuous extensions give complete
dephasing and the identity channel, both idempotent.

For a general $M$, failure of idempotence will isolate a nonproduct interaction.
We must allow several blocks, because a diagram can compare two labels without
being able to select one. A \emph{block witness} on $X$ is a positive return on
$X\otimes X$ or $X\otimes\bar X$ of the form $\bigoplus_i M_i$, where the $X_i$
are mutually orthogonal subspaces of $X$, each $M_i$ is positive definite on
$X_i\otimes X_i$ or $X_i\otimes\overline X_i$, respectively, and at least one $M_i$
is a nonproduct; the return vanishes outside these blocks. As in
Section~\ref{sec:gap}, $\omega$ denotes the canonical purification and
$I(Y:X'\mid X)_\omega$ the Markov gap.

\begin{lemma}[Exact recovery]\label{lem:twooutputs}\resultmark{Lemma}
For the canonical purification $\omega$ of $M$,
\[
 F^2=F
 \quad\Longleftrightarrow\quad I(Y:X'\mid X)_\omega=0
 \quad\Longleftrightarrow\quad M\text{ has matched form}.
\]
In this case $R$ recovers $Y$ from $X$ while preserving $X'$.
Otherwise $\CC$ contains a block witness on $X$.
\end{lemma}

\begin{proof}
Write $H(Z)=\sigma^{1/2}Z\sigma^{1/2}$ and denote composition by juxtaposition.
For the Hilbert--Schmidt inner product $\langle A,B\rangle_{\HS}=\Tr(A^*B)$,
\[
 \langle Z,FH(Z)\rangle_{\HS}
     =\Tr\bigl[(Z^*\otimes I)\sqrt M(Z\otimes I)\sqrt M\bigr]
     =\bigl\|M^{1/4}(Z\otimes I)M^{1/4}\bigr\|_{\HS}^2 .
\]
Since $M^{1/4}$ and $\sqrt M$ have the same support, this vanishes exactly when
$RH(Z)=0$. Thus $FH$ is a positive operator on $\End(X)$ and $\ker F=\ker R$. If
$F^2=F$, then $Z-F(Z)\in\ker F$ for all $Z$, whence $RF=R$.

To see what this recovers, we use the Choi convention
$\Choi(\Phi)=\sum_{i,j}\Phi(\ket{i}\bra{j})\otimes\ket{i}\bra{j}$. Expanding
the canonical purification by its column indices gives
\[
      \omega_{XYX'}=\Choi(RH),\qquad
      \omega_{XX'}=\Choi(FH).
\]
Consequently $(R\otimes\id_{X'})(\omega_{XX'})=\Choi(RFH)=\omega_{XYX'}$.
Conversely, if some channel performs this recovery, data processing under it and
under $\Tr_Y$ gives
\[
   0=I(X':XY)_\omega-I(X':X)_\omega
    =I(Y:X'\mid X)_\omega=S_R(X:Y)_M-I(X:Y)_M .
\]
By Zou et al.~\cite[Theorem~4]{sots}, the last equality gives matched form.

To close the cycle, suppose $M$ has matched form~\eqref{eq:positive}. Write
$\beta_i=B_i/\Tr B_i$, and let $Z_{ii}$ be the diagonal block of $Z$ on
$U_i\otimes V_i$. Substituting into the Petz formula gives
\[
          R(Z)=\bigoplus_i\Tr_{V_i}(Z_{ii})\otimes\beta_i
                                      \otimes\ket{\psi_i}\bra{\psi_i}.
\]
Indeed, the sectors of $Y$ are orthogonal, so the cross terms vanish, and the
inverse marginal cancels the private density on $U_i$ and the Schmidt weights on
$V_i$. Thus $F$ retains $U_i$ and replaces $V_i$ by the marginal of $\psi_i$, so
a second application has no effect.

\step{The information preserved by the channel}
For arbitrary $M$, let $B=F^*$ be the Hilbert--Schmidt adjoint. It is unital, and
$\sigma$ is a faithful stationary state for its action on observables. Since $F$
is similar to the positive operator $H^{-1/2}(FH)H^{-1/2}$, where
$H^{-1/2}(Z)=\sigma^{-1/4}Z\sigma^{-1/4}$, and $B$ is contractive in operator
norm, $B$ is diagonalizable with spectrum in $[0,1]$. Hence $B^n$ converges to the
projection onto its fixed-point space $\Fix B$.

Write $B(Z)=\sum_a K_a^* Z K_a$ in Kraus form. If $B(Z)=Z$, then
\[
            \sum_a[Z,K_a]^*[Z,K_a]= B(Z^*Z)-Z^*Z .
\]
The right-hand side has zero expectation in $\sigma$, so faithfulness implies
$[Z,K_a]=0$ for every $a$; the same argument applied to $Z^*$ gives
$[Z,K_a^*]=0$. The converse follows from unitality. Thus $\Fix B$ is a
finite-dimensional $*$-algebra, and in suitable orthonormal coordinates
\[
      X=\bigoplus_i U_i\otimes V_i,\qquad
      \Fix B=\bigoplus_i\End(U_i)\otimes I_{V_i},\qquad
      (\Fix B)'=\bigoplus_i I_{U_i}\otimes\End(V_i),
\]
where the prime denotes the commutant. Every power of $B$ commutes with left and
right multiplication by fixed observables, so the limit deletes the cross terms
and acts in each block by $A\otimes C\mapsto A\otimes\Tr(\eta_i C)I_{V_i}$ for a
state $\eta_i$ on $V_i$, which is faithful by stationarity of $\sigma$.

Let $\ket{A}=\vecop(A)=\sum_{a,b}A_{a,b}\ket{a}\ket{b}$ denote vectorization (as
in the canonical purification of Section~\ref{sec:gap}). For all sufficiently
large \emph{finite} $n$, the Choi matrix $N=\Choi(B^n)$ has image
$\vecop((\Fix B)')$: all Kraus products lie in the commutant, and the limiting
Choi matrix is positive definite on its vectorization by faithfulness of each
$\eta_i$.

\step{Comparing labels and swapping factors}
Let $P_i$ project onto $X_i=U_i\otimes V_i$. In the $i$th block, the projection
onto $\im N$ is $\ket{I_{U_i}}\bra{I_{U_i}}/\dim U_i$ tensored with the identity
on $V_i\otimes\overline V_i$. Bending the second wire implements its partial
transpose $\Gamma$, so
\begin{equation}\label{eq:comparison}
 \begin{aligned}
   T&=(\supp N)^\Gamma
       =\bigoplus_i\frac{\swap_{U_i}\otimes I_{V_i}^{\otimes2}}{\dim U_i},\\
   J&=\supp(T^2)=\sum_i P_i\otimes P_i,\qquad
   S=T(T^2)^{-1/2}.
 \end{aligned}
\end{equation}
These three returns belong to $\CC$. We call $J$ the \emph{comparison}; it
projects onto equal sectors. On equal sectors $S$ swaps the $U_i$ factors, so
$\swap_X S$ swaps the $V_i$ factors. When $M$ is matched, the formula for $F$
identifies these with its private and shared factors, which proves the second
assertion of Theorem~\ref{thm:positive} (and on $Y$ by symmetry).

\step{Extracting a witness}
We first record a way of merging sectors. Suppose $\CC$ contains
$\sum_{ij}w_{ij}P_i\otimes P_j$ for a nonnegative invertible $k\times k$ table $w$
with positive diagonal and some positive off-diagonal entry. Tracing one wire
shared by two copies gives the table $G=wD w^{\mathsf T}$, where
$D=\diag(\rank P_i)$, and joining $k$ such tables along a path gives
\[
      G(DG)^{k-1}=D^{-1/2}(D^{1/2}G D^{1/2})^kD^{-1/2}.
\]
This matrix is positive definite and, since $G$ has a loop at every vertex,
entrywise positive within each connected component of its support graph. Merging
sectors by component therefore gives a return that is positive definite on every
diagonal block; any component with at least two labels has table rank at least two
and thus yields a nonproduct block. The result is a block witness with fewer than
$k$ blocks.

Now set $Q_i=P_i\otimes I$ on $X\otimes\bar X$. If $Q_i N Q_j\ne0$ for some
$i\ne j$, insert two comparisons $J$ on the first wire in $\Tr N^2$, leaving
their second factors open. The resulting table is
\[
            w_{ij}=\Tr(Q_iNQ_jN)=\|Q_iNQ_j\|_{\HS}^2 .
\]
It is the Gram matrix of the $\sqrt N Q_i\sqrt N$, which are linearly independent
since the $Q_i$ restrict to nonzero orthogonal projections on $\im N$, so merging
applies.

Otherwise $N$ is block diagonal, with blocks
$N_i=\ket{I_{U_i}}\bra{I_{U_i}}\otimes D_i$ and $D_i\succ0$ on
$V_i\otimes\overline V_i$. The return $(N^\Gamma S)^\Gamma$ has blocks
$I_{U_i\otimes\overline U_i}\otimes D_i$, so if some $D_i$ is a nonproduct, we are
done. If every $D_i$ is a product, each map with Choi matrix $D_i$ has
one-dimensional image, giving $\rank B^n=\sum_i(\dim U_i)^2=\dim\Fix B$. Since $B$
is diagonalizable, all its eigenvalues other than one must then vanish, so
$F^2=F$.
\end{proof}

The proof also gives a scalar test for states. Since $F$ is diagonalizable with
eigenvalues in $[0,1]$, the Markov gap vanishes exactly when
$\Tr_{\End(X)}(F-F^2)=0$. This trace still involves square roots and an inverse;
Section~\ref{sec:finitecriterion} obtains a polynomial with the same zero set.

\step{Reading the shared factor from slices}
For later use, let $\sigma=\Tr_Y M$ now denote the marginal without trace
normalization, and define, on the marginal supports,
\begin{equation}\label{eq:normalize}
       L_M(Z)=\Tr_Y[M(I\otimes Z^{\mathsf T})]\sigma^{-1},
       \qquad \DD_X(M)=\im L_M .
\end{equation}
Here $Z$ acts on $Y^*$, so $Z^{\mathsf T}$ acts on $Y$; we call the $L_M(Z)$ the
\emph{normalized slices} of $M$ on $X$. For a pure state $M=\ket{K}\bra{K}$ with
invertible coefficient matrix $K:Y^*\to X$, the numerator is $KZK^*$ and
$\sigma=KK^*$, so $L_M(Z)=\Ad_K(Z)=KZK^{-1}$. Applying this in each block of
a matched $M$ yields
\begin{equation}\label{eq:slicessupport}
       \DD_X(M)=\DD_X(\supp M)=\bigoplus_i I_{U_i}\otimes\End(V_i).
\end{equation}
For a block witness the support yields only scalars on each block, whereas a
nonproduct block has more than one independent slice. Hence no block witness is
matched.

\begin{corollary}[Single-wire test]\label{cor:width}\resultmark{Corollary}
It suffices to test positive returns on $A\otimes A$ and $A\otimes\bar A$ for
each single wire $A$.
\end{corollary}
\begin{proof}
If these tests succeed, there is no block witness on $A$, so
Lemma~\ref{lem:twooutputs} gives matched form for $A$ against any bundle. We show
that this also excludes block witnesses on larger bundles.

More generally, suppose a positive return on $X\otimes Y$ has blocks $M_j$ with
$\im M_j=S_j\otimes T_j$, where $S_j\subseteq X$, $T_j\subseteq Y$, and only the
$T_j$ need be mutually orthogonal. We show by induction on the number of wires in
$X$ that each $M_j$ is a product, the empty case being immediate. Write
$X=A\otimes B$ with $A$ a single wire and put $R=\Tr_A M$. Its blocks still have
product supports, since the support of a partial trace depends only on the
original support. By induction, each block of $R$ is a product on $B\otimes T_j$.

Now use matched form across $A\mid BY$. By~\eqref{eq:slicessupport} (with $BY$ in
place of $X$), the normalized slices on $BY$ are those of
$\supp M=\sum_j P_{S_j}\otimes P_{T_j}$, where $P_S$ projects orthogonally onto
$S$; they act as the identity on each $T_j$. Equivalently,
\[
                   M(I_A\otimes R^{-1})=\bigoplus_j H_j\otimes I_{T_j}
\]
on the support, for operators $H_j$ on $A\otimes B$. Multiplying back by
$I_A\otimes R$ proves the claim. This rules out every block witness, and
Lemma~\ref{lem:twooutputs} completes the proof.
\end{proof}

\begin{lemma}[Selecting a block]\label{lem:recoverJ}\resultmark{Lemma}
If $\CC$ contains a block witness, there exists a positive definite nonproduct
gate $M$ with algebraic entries for which evaluating closed directed networks
of copies of $M$ reduces in polynomial time to evaluating covers of the base.
\end{lemma}
\begin{proof}
Let $X$ be a bundle on which $\CC$ contains a block witness; grouping its wires,
we regard $X$ as a single wire. We minimize the number of blocks over all
witnesses on $X\otimes X$ and $X\otimes\bar X$; by real closed field transfer we
may take an algebraic minimizer. We restrict $X$ to $\bigoplus_i X_i$ via the
marginal support projection; the support of the witness then supplies the
comparison $J=\sum_i P_i\otimes P_i$, after transposing the second wire if
necessary.

Apply the subspace construction of Section~\ref{sec:interpolation} to $J$. We
claim that every element of the component $D$ through $J$ commutes with $J$.
Otherwise, replacing $D$ by $D^*$ if necessary, we can choose $u\in D$ arbitrarily
close to $J$ with $(I-J)uJ\ne0$, since a nonempty Zariski open subset of an
irreducible complex variety is Euclidean dense. Tracing $uJu^*$ through two
comparisons gives the table
\[
          w_{ij}=\bigl\|(P_i\otimes P_j)uJ\bigr\|_{\HS}^2 .
\]
It has a positive off-diagonal entry and tends to $\diag((\rank P_i)^2)$ as
$u\to J$, so for $u$ near $J$ it is invertible with positive diagonal. Merging
sectors as in the proof of Lemma~\ref{lem:twooutputs} and extending by zero would
then give a witness with fewer blocks.

Thus the diagram $q$ in the subspace construction commutes with $J$, and the gate
$qJq$ is oracle available, invertible on $\im J$ and zero on its complement.
Interpolating its strictly positive powers, keeping one copy as an outside map,
gives $J$ itself. We may now sandwich actual diagrams between support projections
of the witness and interpolate the witness on its image, where it is invertible.

In any connected network of copies of the witness, a single label propagates
throughout. Write $z_i(H)$ for the value of such a network $H$ using only block
$i$. Inserting a comparison between wires of $H$ and of a fixed test network $H'$
gives $\sum_i z_i(H)z_i(H')$, and additional tests multiply in further factors.
Choose one connected test for each pair of labels that such a network can
distinguish. The resulting finite vectors of test values distinguish the
equivalence classes of labels, and polynomial interpolation on these vectors
expresses each class indicator as a linear combination of products of test values.
This recovers the sum over any one class, and dividing by its size gives $z_i(H)$
for each member. We apply this to a nonproduct block and multiply over connected
components.
\end{proof}

\subsection{From a quantum interaction to a classical spin model}\label{sec:continuation}

To complete the proof of Theorem~\ref{thm:positive}, we turn the gate of
Lemma~\ref{lem:recoverJ} into a hard spin model. Let $M\succ0$ on $X\otimes Y$ be
this nonproduct gate. Diagonalizing $M$ alone does not help, since its
eigenvectors may be entangled, whereas each vertex of a spin model must carry its
own label. We instead construct an interaction diagonal in a product basis, using
two copies of $X$ for each spin; the basis will be a joint eigenbasis of a family
of observables on $X\otimes X$.

\step{Directions and contractions}
We work in the \emph{directed cone} generated by $M$ (the Zariski closure of scalar
multiples of diagrams joining copies of $M$ output to input). On each bundle the
invertible returns form a closed subgroup of $\GL$ by the inverse argument of
Section~\ref{sec:interpolation}; we call the elements of its Lie algebra
\emph{directions}. Thus $C$ is a direction precisely when $e^{tC}$ belongs to the
group for all real $t$. The Lie algebra is a complex vector space because the
group is complex algebraic. For any analytic family of returns through the
identity, the Taylor coefficients of its local logarithm lie in the Lie algebra
and are thus directions. By differentiation, any identity-preserving linear wiring
preserves directions; examples include the normalized partial trace
$\tau_Z=\Tr_Z/\dim Z$ and the wiring $A\otimes B\mapsto AB$.

We also need to contract two directions. If $C,D$ overlap only on a bundle $Z$ and
$\tau_Z(C)=\tau_Z(D)=0$, then
\begin{equation}\label{eq:join}
 [st]\log\tau_Z\bigl(e^{sC}e^{tD}\bigr)=\tau_Z(CD).
\end{equation}
Here $[st]$ extracts the coefficient of $st$. The linear terms vanish after the
trace, so the logarithm leaves the mixed coefficient unchanged.

Since $M^t$ belongs to the cone, $L=\log M$ is a direction. Removing its scalar
and one-body terms gives
\[
        L_0=L-\tau_Y(L)\otimes I-I\otimes\tau_X(L)+\tau_{XY}(L) I .
\]
Both partial traces of $L_0$ vanish, and $L_0\ne0$, since otherwise $e^L$ would be
a product. In orthonormal bases of traceless Hermitian operators on $X$ and $Y$
for the real inner product $\tau(AB)$ (with $\tau$ the normalized trace), let $h$
be the coefficient matrix of $L_0$, with rows indexed by $X$. Contracting two
copies on $Y$ by~\eqref{eq:join} gives $hh^{\mathsf T}$ on the coefficient space of
$X$, and further contractions give its positive integer powers. A polynomial
vanishing at zero and equal to one on the nonzero spectrum then gives the range
projection. Thus, for \emph{any} orthonormal basis $A_1,\ldots,A_u$ of $E=\im h$
(viewed as traceless Hermitian operators on $X$), the operator
\[
                  K=\sum_{a=1}^u A_a\otimes A_a
\]
is a direction. We must work with this sum, since we cannot assume that the
individual $A_a$ can be inserted in a diagram.

\step{Cumulants of the interaction}
The continuation argument in \cite[Lemma~3.3]{plgh} uses maximum entropy. Writing
$\tau=\Tr/\dim X$, we use its dual function on $E$,
\[
 f(B)=\log\tau(e^B)=\max_{\rho}
 \bigl\{\Tr(\rho B)-\Tr(\rho\log\rho)-\log\dim X\bigr\}.
\]
The maximum is over density operators $\rho$, and the gap at $\rho$ is its
relative entropy to $e^B/\Tr(e^B)$. In our orthonormal basis, $Df(0)=0$ and
$D^2f(0)=I$.

The higher derivatives $C_j=D^jf(0)$ are symmetric tensors. To obtain all their
entries at once, couple copies $1,\ldots,j$ of $X$ to a common copy $0$ via copies
$K_{0r}$ of $K$ acting on systems $0$ and $r$. Then
\begin{equation}\label{eq:cum}
 [t_1\cdots t_j]\log\tau_0\exp\Big(\sum_{r=1}^j t_r K_{0r}\Big)
   =\sum_{a_1,\ldots,a_j}(C_j)_{a_1\cdots a_j}
                  A_{a_1}\otimes\cdots\otimes A_{a_j}.
\end{equation}
Indeed, a square-free monomial in the exponential symmetrizes the corresponding
observables on system $0$. Once system $0$ is traced out, terms indexed by
disjoint sets of variables act on disjoint systems, so the logarithm combines them
exactly as in the scalar Taylor expansion of $f$. In particular, the right-hand
side of~\eqref{eq:cum} is a direction.

\step{Commutation between summands}
For $j\ge3$, fixing all but two indices of $C_j$ gives a real symmetric matrix $S$
on $E$, which we call a \emph{slice} of $C_j$. Choose finitely many orders $j\ge3$
whose slices span all such matrices, and use all slices at these orders. Their
common kernel is zero. Otherwise, for a nonzero $B$ in the kernel, all derivatives
of $t\mapsto f(tB)$ of order at least three would vanish at zero, and real
analyticity would give $f(tB)=t^2\tau(B^2)/2$ for all real $t$, contradicting
$f(tB)\le |t|\,\|B\|$.

Let $\Alg$ be the real span of nonempty words in the slices. It is closed under
transposition and contains $I$, by polynomial interpolation on $\sum_S S^2\succ0$.
We claim that its commutant $\Alg'$ is abelian. If $\Omega\in\Alg'$ is
skew-symmetric, then $\Omega S+S\Omega^{\mathsf T}=0$, and by symmetry of $C_j$
this gives $(\Omega_r+\Omega_s)C_j=0$ for every pair of positions, where
$\Omega_r$ acts on the $r$th index. Taking the three pairs in any triple gives
$\Omega_rC_j=0$, so $\Omega$ kills the ranges of all slices, which span $E$. Hence
every element of $\Alg'$ is symmetric, as is every product of two elements, which
proves the claim.

Let $P_i$ be the minimal projections of $\Alg'$ and put $E_i=P_iE$. All slices are
block diagonal for $E=\bigoplus_i E_i$. For $B,C$ in distinct summands, every
mixed derivative of $f(sB+tC)$ at zero vanishes (the second by orthogonality), and
analytic continuation gives
\[
                  \tau(e^{sB+tC})=\tau(e^{sB})\,\tau(e^{tC}).
\]
This factorization forces $[B,C]=0$. To see why, diagonalize $B=\diag(b_a)$ and
differentiate twice in $t$ at zero; Duhamel's formula gives
\[
  \sum_{a,c}|C_{ac}|^2\int_0^1 e^{s((1-v)b_a+v b_c)}\,dv
      =\tau(C^2)\Tr(e^{sB}).
\]
The right-hand side involves only the eigenvalues of $B$, whereas each
off-diagonal term on the left samples the entire interval between two eigenvalues.
For $p(x)=\prod_a(x-b_a)$, apply $p(\partial_s)^2$ at $s=0$. The right-hand side
vanishes, while each integral on the left becomes the integral of
$p((1-v)b_a+v b_c)^2$, which is strictly positive if $b_a\ne b_c$. Hence $C$
preserves every eigenspace of $B$.

\step{Obtaining the interaction without selecting a slice}
We implement the splitting using only contractions of~\eqref{eq:cum}. For words
$w$ of length $\ell$ in the chosen slices, form the Gram operator
\[
        (Q_\ell)_{ab,cd}=\sum_{|w|=\ell}w_{ab}w_{cd}.
\]
We claim that $Q_\ell$, read as a four-index array, is the coefficient tensor of a
direction on four copies of $X$. For $Q_1$, join two copies of~\eqref{eq:cum} on
$j-2$ systems and sum over the chosen orders; this sums over every choice of the
fixed indices. To append a letter to both words, join two systems using
\[
       (Q_{\ell+1})_{ab,cd}
          =\sum_{x,y}(Q_\ell)_{ax,cy}(Q_1)_{xb,yd}.
\]
Every join satisfies the hypotheses of~\eqref{eq:join}, because each system
carries traceless observables.

Words of lengths $1$ through $u^2$ span $\Alg$, since their successive spans
stabilize once one of them stops growing. Hence
$Q=\sum_{\ell=1}^{u^2}Q_\ell$ has image $\vecop\Alg$. Contracting two indices at a
time gives ordinary matrix powers of $Q$ and, by interpolation, its range
projection. By the double commutant theorem applied after complexification,
$\Alg=\bigoplus_i\End_{\R}(E_i)$, so the projection acts by
$Z\mapsto\sum_i P_i ZP_i$. Its $(ab,cd)$ entry is
$\sum_i(P_i)_{ac}(P_i)_{bd}$. Grouping the four systems as $(a,c)$ and $(b,d)$ in
a basis of $E$ adapted to the splitting yields the direction
\begin{equation}\label{eq:Pi}
       \Pi=\sum_i H_i\otimes H_i,\qquad
       H_i=\sum_{A_a\in E_i} A_a\otimes A_a .
\end{equation}
The $H_i$ commute by the preceding argument. Composing the two halves of $\Pi$
gives the direction $D=\sum_i H_i^2$. If $v_a$ is the vector of eigenvalues of the
$H_i$ on the $a$th joint eigenvector, then in the corresponding product basis
\[
      2\Pi-D\otimes I-I\otimes D
                    =\diag_{a,b}\bigl(-\|v_a-v_b\|^2\bigr).
\]
The vectors $v_a$ cannot all coincide, since each $H_i$ is nonzero and traceless.

Exponentiating gives an invertible gate with strictly positive symmetric table
$W_{ab}=\exp(-\|v_a-v_b\|^2)$, unit diagonal and some entry below one; we need
only these properties of $W$. Let $U$ be the unitary from the standard basis of
$X\otimes X$ to the joint eigenbasis. Requiring these properties of $W$, unitarity
of $U$, and membership of $(U\otimes U)\diag_{a,b}(W_{ab})(U\otimes U)^*$ in the
cone gives a semialgebraic system over the real algebraic numbers. Hence we may
choose $U,W$ with algebraic entries, despite the logarithms and exponentials
above, and interpolation supplies the gate. To realize the spin model with edge
weights $W$, we put one gate on each edge and join the incidences at each vertex
in a directed cycle. The changes of basis cancel around each cycle, leaving one
spin label per vertex, and an isolated vertex contributes $\dim(X\otimes X)$.
Since every entry of $W$ is strictly positive, its support is connected and
nonbipartite, and a principal minor of order two is nonzero. The Bulatov--Grohe
dichotomy for algebraic weights~\cite{bg} therefore gives $\hard$-hardness (see
also~\cite[Theorem~3.2]{gt}). Together with~\eqref{eq:comparison}, this proves
Theorem~\ref{thm:positive}.

\step{Example}
For $M=I+t\,\swap$ on $\C^d\otimes\C^d$, with $d\ge2$ and $0<t<1$, the logarithm
is a scalar plus a nonzero multiple of the swap. Trace duality gives
$K=d\,\swap-I$, and $E$ comprises all traceless Hermitian matrices. Since distinct
summands commute, invariance of the trace inner product under conjugation makes
each $\mathrm i E_i$ an ideal of $\mathfrak{su}(d)$, and simplicity leaves only
$H_1=K$. Its eigenvalues on the symmetric and alternating subspaces are $d-1$ and
$-d-1$, respectively, so the squared distance between these two spin classes is
$4d^2$.
\section{Classical labels and quantum factors}\label{sec:controls}

Throughout this section the base passes. If $y=0$, every nonempty cover has value
zero, so we assume henceforth that $y\ne0$. In matched form~\eqref{eq:positive},
either party can compare the sector labels of two copies and, when they agree,
exchange their shared factors; Theorem~\ref{thm:positive} realizes both operations
in $\CC$. We use them to answer two questions: which parts of a wire can carry
classical information, and which states can occur on the remaining quantum systems?

Section~\ref{sec:classical} uses comparisons as classical controls and shows that
tables of values indexed by sector labels have the row structure familiar from
counting CSP (Lemma~\ref{lem:classical}). Section~\ref{sec:stabilizer} considers an
available state on $VBC$ in which $V$ is independent of $B$ and of $C$ separately.
If the slices against $BC$ span $\End(V)$, then $V$ is marked by Weyl lines.
Available pure states on marked systems are stabilizer states (Lemma~\ref{lem:mark}).
Section~\ref{sec:ports} combines these results into a single
decomposition of each edge that is valid at both of its ends
(Theorem~\ref{thm:ports}): once a sector is fixed on every edge, each block of a vertex
tensor is a stabilizer state on the marked factors tensored with pure pairs on the
others. Finally, Section~\ref{sec:covers} removes the remaining continuous parameters
and shows that only finitely many local templates occur up to diagonal scaling
(Lemma~\ref{lem:finite}). These results give the upper bound in
Section~\ref{sec:finitecriterion} and the evaluation algorithm in
Section~\ref{sec:algorithm}.

\subsection{Classical controls}\label{sec:classical}

A comparison~\eqref{eq:comparison} tests whether two labels are equal without
selecting a value for either. To reason about a fixed value, we keep a register
that records the choice. More precisely, let $Q_\lambda$ be nonzero mutually
orthogonal projections on a bundle of wires (the \emph{register}); we allow
$\sum_\lambda Q_\lambda$ to be a proper projection. Given
\[
  J_Q=\sum_\lambda Q_\lambda\otimes Q_\lambda\in\CC,\qquad
  \widetilde T=\sum_\lambda Q_\lambda\otimes T_\lambda\in\CC ,
\]
we call $\widetilde T$ a \emph{controlled family} (or simply a \emph{family})
and each branch $T_\lambda$ \emph{available}, writing $T_\lambda\in\CC^\#$.
This is a structural assertion: an oracle for covers need not allow us to pin
the register to $\lambda$.

An empty register gives $\CC\subseteq\CC^\#$, and tensoring registers lets us
wire available tensors together and take adjoints. With a common register,
chaining comparisons identifies any number of occurrences of the same label; to
sum over that label with unit weights, we insert the inverse on the support of
$\Tr_2 J_Q=\sum_\lambda(\rank Q_\lambda)Q_\lambda$ before tracing. Spectral
powers of a positive branch are available through the corresponding half-powers
of $\widetilde T\widetilde T^*$. We also use the spectral characters of
Section~\ref{sec:interpolation} of the form $a\mapsto\exp(\ell(a))$, where $\ell$ is a homomorphism into $(\R,+)$ from the group generated by the
nonzero eigenvalues of a branch; tensoring with $\Q$ extends $\ell$ linearly to
the group generated by the nonzero eigenvalues of all branches.

\step{Conditioning on a register}
To test a nonzero positive branch $T_\lambda$ on $X\otimes Y$, we give each
party a copy of the register. Since the base passes, matched form applies to
\[
       \sum_\lambda Q_\lambda\otimes Q_\lambda\otimes
                      T_\lambda T_\lambda^*\in\CC ,
\]
which is obtained from $\widetilde T\widetilde T^*$ and $J_Q$. We use
$T_\lambda T_\lambda^*$ because the other branches need not be positive; on the
designated branch it equals $T_\lambda^2$. Each side can read $\lambda$ from the
other, so the label projections are central in the algebras of normalized slices
\eqref{eq:slicessupport} on either side. Within a label the register contributes
an identity, and its full matrix algebra commutes with the slice algebra, which
acts on the shared factors; hence it acts on the private factor (the $U_i$
in~\eqref{eq:positive}). Removing these identities and taking a positive square
root therefore gives \eqref{eq:positive} for the designated branch, with the same
sectors and shared factors.

Before the registers are removed, the left central projections have the form
$R_{\lambda i}=Q_\lambda\otimes P_{\lambda i}$, where $P_{\lambda i}$ are the
sector projections of $T_\lambda$ on $X$. Hence the comparison and the shared swap
of~\eqref{eq:comparison} yield the corresponding operations in each branch: we
retain one register and trace out the other with the multiplicity correction
above. If the designated branch is itself a comparison $\sum_i P_i\otimes P_i$,
we even recover the individual $P_i$: the comparison of the $R_{\lambda i}$ lies
in $\CC$, and tracing out its second register yields a family controlled by
$R_{\lambda i}$ with values $P_{\lambda i}$ up to known scalars. Contracting a
controlled tensor against the selected $P_i$ then extracts its branch. Thus
$(\CC^\#)^\#=\CC^\#$.

A projection acts as the identity on its image. Within such an image
$U\otimes V$, an available swap of the $V$ factors lets us work with tensors
that have equally many $V$ and $V^*$ slots: we exchange $V$ with its counterpart
on a fresh identity wire and trace out the unused systems. The extra $U$ factors
then become identity wires joining opposite slots, and since composing the $V$
swap with the full swap gives the $U$ swap, these wires may be matched
arbitrarily, each closed wire contributing $\dim U$.

We call a pure \emph{state} $t$ available if $tt^*\in\CC^\#$; partial traces
then give the density of any pure tensor factor of $t$. When we also need its
phase, we require explicitly that $t\in\CC^\#$ as a \emph{tensor}. A \emph{pure
pair} on two systems is a pure state $\ket{K}=\sum_{a,b}K_{a,b}\ket{a}\ket{b}$,
with \emph{coefficient matrix} $K$.

\step{Tables on the labels}
A \emph{table} is a return
$\sum_{\lambda}w(\lambda)\,Q^1_{\lambda_1}\otimes\cdots\otimes Q^k_{\lambda_k}$
acting by scalars on the joint sectors of registers $Q^1,\ldots,Q^k$ (with
available comparisons), identified with the function $w$ on label tuples.
Tables and controlled families $\sum_a P_a\otimes E_a$ (over a register with
available comparison) are available when they lie in $\CC^\#$. We can multiply
tables pointwise, conjugate their entries, sum out variables, and take support
indicators via the support projection of the squared modulus. Rows and columns
refer to any bipartition of the coordinates. A \emph{Mal'tsev operation} is a
ternary operation $\mu$ satisfying $\mu(a,b,b)=\mu(b,b,a)=a$.

\begin{lemma}[Classical tables]\label{lem:classical}\resultmark{Lemma}
In an available family $\sum_a P_a\otimes E_a\succeq0$, any two nonzero
$E_a$ are proportional or have orthogonal supports.
The rows of an available table are pairwise proportional or orthogonal.
If the table is nonnegative and has positive arity, its support and unary
marginals determine it.

For any finite set of register types there is a choice of one Mal'tsev
operation per type, on the labels of that type, that preserves the supports of
all available tables when applied coordinatewise.
\end{lemma}

\begin{proof}
The normalized slices on the register commute, so by \eqref{eq:slicessupport}
every shared factor is one-dimensional. Hence labels in the same sector give
proportional operators, and labels in different sectors give operators with
orthogonal supports. When the second system is a tuple of registers, the
proportional rows form rank-one rectangles, and distinct rectangles have
disjoint sets of rows and columns.

Now let $T(x,a)$ be a nonnegative table with last coordinate $a$, row sums $r(x)$
and column sums $q(a)$, and let $E(a,b)$ indicate that columns $a$ and $b$
overlap (the support of their Gram table). Within a rectangle the mass of a row
is distributed in proportion to the column sums, so on the support
\begin{equation}\label{eq:unary}
       T(x,a)=r(x)\frac{q(a)}{\sum_b E(a,b)q(b)} .
\end{equation}
Applied recursively to $r$, this factors $T$ on its support into available unary
weights and proves uniqueness. For complex rows $u,v$, we apply the rectangle
assertion to $|\langle u,v\rangle|^2$, the Gram table of the operators $uu^*$.
If $\langle u,v\rangle\ne0$, the corresponding Gram rows overlap and are
therefore proportional; hence so are $uu^*$ and $vv^*$, since their inner
products with a spanning set of row operators determine them.

For the last claim, first fix finitely many supports. For each register type and
each triple of labels of that type, introduce a variable $z_{abc}$, standing for
$\mu(a,b,c)$. For each support and each triple of tuples in it, we require their
coordinatewise $z$-image to lie in that support. We multiply these indicators,
keep the $z_{abb}$ as row variables and the $z_{bba}$ ($a\ne b$) as column
variables, and sum out the rest. The three coordinate projections preserve every
support, and on the two variable lists they give the three corners
$(a,b),(b,b),(b,a)$, where each entry denotes the indicated choice throughout its
list. The rectangle property supplies $(a,a)$, which imposes both identities at
once. Since there are only finitely many choices of operations, some choice
works for all supports.
\end{proof}

\subsection{Stabilizer states}\label{sec:stabilizer}

Matched form pairs each shared factor with a single partner. A system can,
however, be correlated with two others only jointly: $V$ can be independent of
$B$ and of $C$ separately while its correlations with $BC$ distinguish every
operator on $V$. For example, take four qutrits in the state
\[
 \ket{\phi}_{VBCR}=\frac13\sum_{a,b\in\Z/3\Z}
             \ket{a}_V\ket{b}_B\ket{a+b}_C\ket{a+2b}_R .
\]
Any two of the four indices determine $a$ and $b$, so every two-qutrit marginal
is maximally mixed. Yet the permutation $\ket{b,c}\mapsto\ket{c-b,b+c}$ on $BC$
turns $\ket{\phi}$ into a product of two maximally entangled pairs, pairing the
first output with $V$ and the second with $R$. Thus, even after $R$ is
discarded, the slices against $BC$ give all of $\End(V)$.

In a passing base this pattern singles out an orthogonal basis of operators on
$V$; since the comparison acts on their \emph{lines}, phases play no role. We
call $V$ \emph{marked} if $E=\End(V)$ is an orthogonal direct sum of lines
for the Hilbert--Schmidt inner product, one of them $\C I$, whose comparison is
available: $\sum_g Q_g\otimes Q_g\in\CC^\#$, where $Q_g$ is the orthogonal
projection onto line $g$ (viewed on $V\otimes\overline V$).

\begin{lemma}[Marking]\label{lem:mark}\resultmark{Lemma}
Let $M\succeq0$ be available on $VBC$. If $M_{VB}$ and $M_{VC}$ are products
and the slices against $BC$, namely the operators $\Tr_{BC}[M(I_V\otimes Z)]$
with $Z\in\End(BC)$, span $\End(V)$, then $V$ is marked.
Marks propagate through available pure pairs with invertible coefficient matrices.

In suitable orthonormal bases the marked lines are the Weyl lines of finite
abelian groups, and available pure states on marked systems are stabilizer states.
\end{lemma}

\begin{proof}
We first obtain a comparison with a single distinguished line; matrix
multiplication will then force every sector to be a line.

\step{Isolating the identity}
The slice hypothesis forces $M_V$ to have full rank. We \emph{filter} on $V$ by
$M_V^{-1/2}$, conjugating $M$ by $M_V^{-1/2}\otimes I_{BC}$ (in general, a
filter applies an invertible operator to a system), and vectorize the result as
$\ket{\Delta}\in E\otimes\End(B)\otimes\End(C)$. The slice hypothesis gives
full support on $E$, and contracting either of the last two systems with the
identity gives a nonzero product vector with first factor $\ket{I}$.

We apply \eqref{eq:positive} to the reduction of $\ket{\Delta}\bra{\Delta}$ to
the first two systems. Up to an isometry on the third system, its purification
consists of orthogonal sectors of the form
\[
 \ket{\sqrt{A_i}}_{U_i U_i'}\otimes
 \ket{\sqrt{B_i}}_{W_i W_i'}\otimes
 \ket{\psi_i}_{V_i\overline V_i},
 \qquad E=\bigoplus_i E_i,\quad E_i=U_i\otimes V_i ,
\]
in the notation of \eqref{eq:positive} ($V_i,B_i$ unrelated to $V,B$), with
primed factors on the third system. A product vector in the support on the first
two systems must lie in a single sector. Since the shared pair in that sector
has full Schmidt rank, the product vector with first factor $\ket{I}$ forces
$\dim V_i=1$; the product vector on the first and third systems selects the same
sector and forces $\dim U_i=1$. Thus the sector comparison, which is available,
isolates $\C I$.

\step{Multiplication determines the lines}
Write $Q_i$ for the sector projections on $E$, with $Q_0$ projecting onto
$\C I$. Since matrix multiplication $m(X\otimes Y)=XY$ is a contraction of
indices, the comparisons give the nonnegative table
\[
             w_{ij,k}=\|Q_k m(Q_i\otimes Q_j)\|_{\HS}^2 .
\]
Row $(0,j)$ is supported precisely at $j$, and every nonzero row overlaps one of
these rows, so every nonzero row has singleton support by
Lemma~\ref{lem:classical}. Given $0\ne X\in E_i$, nondegeneracy of the trace
pairing provides $Y\in E_j$ with $\Tr(XY)\ne0$. Then $E_iE_j\subseteq\C I$, so
$XY$ is a nonzero scalar matrix. Hence $X$ and $Y$ are invertible, and right
multiplication by $Y$ embeds $E_i$ into $\C I$. This proves the marking
assertion.

Next, consider an available pure pair on $X$ and $Y$ with invertible coefficient
matrix $K:Y^*\to X$, and suppose that $Y$ is marked. Transposing its marked lines
gives a mark on $Y^*$, to which we apply the normalized slice map $L=\Ad_K$
of~\eqref{eq:normalize} (it transports $Z$ to $KZ^{\mathsf T}K^{-1}$ in physical
coordinates). With $Q_i$ the transposed line projections, the controlled positive
operators $LQ_iL^*$ have distinct image lines by invertibility, hence orthogonal
images by Lemma~\ref{lem:classical}. Taking their support projections and
identifying the labels of two copies gives a comparison on $X$, and $L$ fixes
$\C I$.

\step{Weyl coordinates}
The multiplication argument applies to any mark and shows that its lines form a
group $G$ of order $(\dim V)^2$. For $X$ on line $g$, the functional
$Y\mapsto\Tr(XY)$ vanishes on every line except $g^{-1}$, so $X^*$ lies on the
inverse line, and we may choose unitary representatives $U_g$. Multiplying the
support indicators of $w_{gh,k}$ and $w_{hg,k}$ and summing over $k$ gives the
table $\one_{gh=hg}$. Every row overlaps the all-ones identity row, so all
entries are one and $G$ is abelian.

The commutator phases $U_gU_hU_g^*U_h^*$ form an alternating bicharacter, which
is nondegenerate since the $U_g$ span $\End(V)$. If $G$ is nontrivial, an
element of maximal order $m$ defines a character of order $m$, and we choose a
partner at which it takes a primitive $m$-th root of unity. The two elements
generate a nondegenerate copy of $(\Z/m)^2$, which we split off before repeating
on its orthogonal complement under the bicharacter. Rephasing the generators to
their prescribed orders gives the relations of shifts and diagonal characters on
the product $A$ of these cyclic groups, one per pair. The respective ordered
monomials give matrix bases with identical multiplication and adjoint tables,
and the resulting $*$-isomorphism is unitary conjugation. The lines of these
monomials are the \emph{Weyl lines}, spanned by
$\ket{x}\mapsto\chi(x)\ket{x+a}$ on $\C^A$ for $a\in A$ and characters $\chi$ of
$A$.

\step{The stabilizer}
Let $t$ be an available pure state on marked systems of total dimension $D$,
and write $U_g$ for the product Weyl operators. Each line projector
$\ket{U_g}\bra{U_g}/D$ is the Choi matrix of conjugation by $U_g$, divided by
$D$, so applying the comparison to $tt^*$ gives the controlled family
$U_gtt^*U_g^*$ up to a common scalar. Its image lines coincide or are orthogonal
by Lemma~\ref{lem:classical}, and they span the state space because the $U_g$
span all matrices. Thus there are $D$ orbit lines, and the subgroup $S$ fixing
the line of $t$ has order $D^2/D=D$.

For $g\in S$, divide $U_g$ by its eigenvalue on $t$. The resulting $Y_g$ fix $t$
exactly and therefore form an ordinary representation of $S$. Its average is a
trace-one projection fixing $t$, as every nonidentity Weyl operator is
traceless. Hence
\begin{equation}\label{eq:stabilizer}
          tt^*/\|t\|^2=D^{-1}\sum_{g\in S}Y_g .
\end{equation}
A partial trace retains only the subgroup acting trivially on the discarded
factors, so every marginal is proportional to a projection. In Weyl coordinates,
enumerating the groups, subgroups and eigenvalues in \eqref{eq:stabilizer} gives
a finite list of state lines at bounded total dimension. We call these the
\emph{standard stabilizer lines} and fix a unit representative of each, a
\emph{standard stabilizer state}.
\end{proof}

In particular, every available positive definite operator $A$ on a marked system
$V$ is scalar. Indeed, vectorize $A$ in $V\otimes\overline V$ using the
conjugate mark on the second system; the first marginal $A^2$ of this stabilizer
state has full rank and is therefore scalar.

\subsection{A common decomposition on each edge}\label{sec:ports}

Matched form describes a single bipartite state, whereas we need one
decomposition of each edge that works for every star at either end. We obtain it
by combining the classical controls of Section~\ref{sec:classical} with the marks
of Section~\ref{sec:stabilizer}.

A \emph{star} is a vertex tensor $y_v$ with distinguished slots; we write
$x,\bar x$ for the opposite slots of an edge, which are distinct even on a loop.
We assume that the densities $y_vy_v^*$ are available and that opposite
normalized marginals agree up to transposition, as balance guarantees for the base of
Section~\ref{sec:ordinary}. On their supports we consider orthogonal
decompositions, dual at opposite ends,
\[
                V_e=\bigoplus_a V_{ea},\qquad V_{ea}=\bigotimes_j W_{eaj},
\]
padded with one-dimensional factors as needed. The $j$th \emph{simultaneous
swap} exchanges factor $j$ between two copies in every equal sector and vanishes
on unequal sectors. For a sector tuple $\alpha=(\alpha_x)$ on the slots of $v$,
we write $y_v(\alpha)$ for the corresponding projection of $y_v$ and, if
$y_v(\alpha)\ne0$, $\rho_x(\alpha)$ for its normalized marginal on
$V_{e,\alpha_x}$ at slot $x$ of edge $e$.

A \emph{position} $p=(x,j)$ specifies a slot and a factor index, and a
(combinatorial) \emph{state} $s=(p,a)$ adds a sector $a$; a bar changes $x$ to
$\bar x$. We form a directed graph whose vertices are the states of nontrivial
(at least two-dimensional) unmarked factors. Each pair (a factor $\ket{K_{uw}}$
in the theorem below) on $s,\bar t$ in a nonzero block contributes the steps
$s\to t$ and $\bar t\to\bar s$.

\begin{theorem}[Edge decomposition]\label{thm:ports}\resultmark{Theorem}
The edges admit such decompositions with available sector comparisons and
simultaneous swaps. In dual orthonormal bases each nonzero block satisfies
\[
 y_v(\alpha)=c_{v,\alpha}\ket{\phi_{v,\alpha}}
             \otimes\bigotimes_{\{u,w\}}\ket{K_{uw}},
 \qquad
 \rho_x(\alpha)=\bigotimes_j\rho_{xj}(\alpha_x)\succ0 .
\]
Here $\phi_{v,\alpha}$ is a unit stabilizer state on the marked factors, and
$\rho_{xj}(a)$ is a state on the $j$th factor of sector $a$ at slot $x$. The
remaining nontrivial factors occur in disjoint pairs $\{u,w\}$, and
$\ket{K_{uw}}$ is the vector with coefficient matrix $K_{uw}$.

Every step lies on a cycle, and the initial state of a walk determines the
sequence of positions it visits, which is periodic. In each strong component
$C$, the pair matrices $K_{uw}$ of all pairs contributing steps in $C$ equal the same
invertible diagonal matrix $R_C$; as $R_C$ is diagonal, the order of $u$ and $w$ does
not matter.
The bases may be chosen algebraic for algebraic data.
\end{theorem}

\begin{proof}
On each edge we choose an available comparison $J=\sum_a P_a\otimes P_a$ with
$\sum_a P_a=I$ and as many sectors as possible. Every available $B\succ0$ on
this edge commutes with the $P_a$. Indeed,
\[
         G_{ab}=\Tr(P_a B P_b B)=\|P_a B P_b\|_{\HS}^2
\]
is an available nonnegative table, the Gram matrix of the linearly independent
operators $B^{1/2}P_a B^{1/2}$. An off-diagonal entry $G_{ab}>0$ would make rows
$a$ and $b$ overlap at column $b$, forcing them to be proportional by
Lemma~\ref{lem:classical} and contradicting invertibility.

We repeatedly use the following observation. Suppose a positive return on a left
edge and a right system has the form
\[
       N=\sum_\gamma N_\gamma\otimes Q_\gamma,
       \qquad (P_{a(\gamma)}\otimes I)N_\gamma=N_\gamma,
\]
where the $Q_\gamma$ are mutually orthogonal projections on a right register
recording $a(\gamma)$ and possibly other labels, and each $N_\gamma$ acts on the
left edge and the rest of the right system. Assume that the total left marginal
has full support. In the slice algebra \eqref{eq:slicessupport}, selecting $a$
on the right gives $P_a$ on the left, and every slice commutes with $P_a$. Thus
the $P_a$ are central, and by maximality they are the minimal central
projections, since any further splitting would yield a finer comparison.

Within each sector, every right register projection commutes with the right
slice algebra and thus acts only on the private system $W_i$ in
\eqref{eq:positive}. Consequently, \emph{conditioning on any nonzero branch with
the same label $a$ preserves both the shared factor and the normalized left
marginal}. For example, project a star onto the tuples $\alpha$ and keep
$\alpha$ on the right. At slot $x$, the unnormalized marginals with $\alpha_x=a$
sum to $P_a\Tr_{\ne x}(y_vy_v^*)P_a$. Thus on every nonzero branch the
normalized marginal has full support in its sector (\emph{full sector support})
and depends only on $\alpha_x$. We may specify the projections separately at
distinct slots, even at the two ends of a loop.

\step{Splitting the quantum factors}
Within the sectors we maximize the total number of nontrivial factors with
available simultaneous swaps
\[
      T_j=\bigoplus_a\swap_{W_{eaj}}\otimes I_{\rm rest}^{\otimes2}
\]
(vanishing on unequal sectors). The full swap times $J$ starts the construction,
and the count is bounded by $\sum_a\log_2\rank P_a$. Any available positive
definite operator on a sector factors across this decomposition. To see this,
tensor it with a fresh sector identity and conjugate by one of the swaps; the
result is positive definite, hence a product across the two copies by
\eqref{eq:positive}. Tracing out the identity factors gives a factorization
across this factor and its complement, and repeating gives full factorization.
For $s=((x,j),a)$, we write $\rho_s=\rho_{xj}(a)$ for its normalized marginal.

To test one \emph{target} position against any subset of the others, we move
each position involved to a fresh copy of its slot via $T_j$, trace out the old
slots, and keep all labels on the right. Unused factors in the fresh copies are
identity spectators; if their dimension on sector $a$ is $m_a$, we normalize
them to trace one using the inverse of $\Tr_2 T_j=\sum_a m_aP_a$. By our
observation, for a fixed target label $a$ the shared factor is the same on all
supported branches. Were it a proper nontrivial part of the target at even one
label, \eqref{eq:comparison} would supply its swap simultaneously at all labels,
and composing with $T_j$ would supply the complementary swap, contradicting
maximality. Thus the target is either independent of the tested subset or
\emph{shared in full}, meaning that the pure pair in \eqref{eq:positive} uses
the entire target.

Two correlated positions are shared in full in both directions, so their
marginal is a pure pair of full Schmidt rank; this pair factors out of the star,
and its positions lie in different slots by full sector support. By purity, each
remaining nontrivial position is correlated with the rest. A smallest subset
correlated with such a position has size at least two, so we partition it into
two nonempty sets. The target is independent of each set and has full slice
space against their union, so Lemma~\ref{lem:mark} marks it. We mark all factors
admitting a mark at either end of an edge, choosing Weyl coordinates in dual
bases at opposite ends. Since marks propagate through invertible pairs, tracing
out the unmarked pairs leaves a stabilizer state by Lemma~\ref{lem:mark}.

\step{Following an unmarked factor}
Fix positions $p_0,\ldots,p_\ell$ such that, at step $i$, $p_{i-1}$ and
$\bar p_i$ are distinct positions of one star; we use a fresh copy at each step.
A \emph{history} chooses a \emph{supported tuple} (a tuple $\alpha$ with
$y_v(\alpha)\ne0$) for each copy, subject only to the condition that the labels
agree at the prescribed joins. Every starting label extends to a history, since
every label occurs at both ends of its edge.

For a step from $s$ to $t$, the pair on $s,\bar t$ has coefficient matrix
$X_{st}$, which maps the space at $t$ to that at $s$. The bilinear edge pairing
fixes the order of multiplication along a path; for two successive steps it
reads
\[
 (I_s\otimes\bra{I}_{\bar t\,t}\otimes I_{\bar u})
   \bigl(\ket{X_{st}}_{s\bar t}\otimes\ket{X_{tu}}_{t\bar u}\bigr)
           =\ket{X_{st}X_{tu}}_{s\bar u}.
\]
We compose the two-position marginals along the path on both the ket and the bra
layer, retaining all labels. If every step transmits a nontrivial pure pair, the
endpoint state is a pure pair with the product matrix. Any interruption,
including a one-dimensional padding factor, gives a product of full-rank states
at the endpoints: an invertible pair acts by congruence, and joining two
full-rank products gives a positive scalar at the join. Since the total starting
marginal has full support, our observation makes transmission independent of
the history at a fixed starting label. Two walks from one unmarked state must
therefore visit the same positions: at a first divergence, testing the next
position of the first walk would give transmission for the first history and an
interruption for the second.

Normalize $X_{st}$ to Hilbert--Schmidt norm one; for now it may depend on the
entire tuple. Its marginals are $X_{st}X_{st}^*$ and
$(X_{st}^*X_{st})^{\mathsf T}$, so balance and polar decomposition give
\[
 \begin{aligned}
 X_{st}&=\rho_s^{1/2}U_{st},\qquad U_{st}\rho_t U_{st}^*=\rho_s,\\
 X_{s_0s_1}\cdots X_{s_{\ell-1}s_\ell}
   &=\rho_{s_0}^{\ell/2}U_{s_0s_1}\cdots U_{s_{\ell-1}s_\ell}
 \end{aligned}
\]
for unitary $U_{st}$. We trace out the history register, keeping copies of both
endpoint labels on the right. The total starting marginal still has full
support, so maximality of the sectors and swaps applies to this return. Fix two
transmitting endpoints; their mixture is either a product or a pure pair (if the
start is shared in full, the pair uses the entire ending space since the
endpoint dimensions agree). In the product case, consider the state just before
the history is traced out. The start is independent of the end, and also of the
history, because its normalized marginal is proportional to $\rho_{s_0}^{\ell}$.
Against both together, however, its slices span the full matrix algebra, since
one history suffices, so Lemma~\ref{lem:mark} would mark it. Thus for an
unmarked start the mixture is pure, and all products with the same endpoints and
length are proportional.

\step{Choosing compatible bases}
Weight each step arising from a tuple $\alpha$ by
$\|y_v(\alpha)\|^2/\|y_v\|^2$, summing parallel steps. The outgoing and incoming
masses at $s$ are the sector probabilities at $s$ and $\bar s$, which agree by
balance; this positive circulation puts each step on a cycle. In a strong
component, choose a root $o$ and let $h$ be the gcd of the closed-walk lengths
at $o$. The length of a path from $o$ to $s$ is well defined modulo $h$ (append
a common return); we call it the \emph{phase} of $s$. States of one phase are
reachable at equal lengths by prepending root loops: the closed-walk lengths at
$o$ form an additive semigroup with gcd $h$, hence contain all sufficiently
large multiples of $h$, and the two path lengths differ by a multiple of $h$.
Such states therefore have the same position, and as every step advances the
phase by one, the positions repeat with period $h$.

Write $[U]$ for a unitary modulo phase. Products $[U]$ around $o$ depend only on
length, so concatenation gives a homomorphism on the additive semigroup of loop
lengths. Its images commute, so it extends by quotients to $h\Z$. A
representative of the image of $h$ commutes with $\rho_o$, and we choose a
unitary $h$-th root $A$ commuting with $\rho_o$. Writing $U_{o\leadsto s}$ for
the product of the $U_{st}$ along a path of length $\ell$ from $o$ to $s$, we set
\[
        [B_s]=[A^{-\ell}U_{o\leadsto s}].
\]
Appending a common return shows path independence. Now $B_s\rho_s B_s^*=\rho_o$
and $[B_s U_{st} B_t^{-1}]=[A]$, and jointly diagonalizing $\rho_o$ and $A$ gives
$R_C=\rho_o^{1/2}A$.

Reversal takes $s\to t$ to $\bar t\to\bar s$. If it preserved $C$, it would act
on phases by $j\mapsto c-j$ modulo $h$ for some $c$. A fixed phase would then
contain opposite positions; otherwise $h$ is even and $c$ is odd, so some phase
maps to its successor, and a step out of it would pair a position with itself.
Both are impossible. We therefore use conjugate bases in the reverse component,
where the matrices are transposes. Absorbing each pair's scalar into
$c_{v,\alpha}$ makes its coefficient matrix exactly $R_C$. For algebraic data,
fix the finite controls witnessing the comparisons, swaps and marks; the cone
equations have algebraic coefficients, so real closed field transfer allows
algebraic choices throughout.
\end{proof}

\subsection{Finite local templates}\label{sec:covers}

The edge decomposition of Theorem~\ref{thm:ports} leaves two sources of
continuous parameters, the diagonal matrices $R_C$ and the coefficients
$c_{v,\alpha}$. We remove the first by independent changes of basis at the slots
of a star. To control the second, we compare products of coefficients in which
every slot label occurs equally often on both sides, and for this we need a way
of making several such comparisons on the same graph. In a cover
(Section~\ref{sec:ordinary}), we call the copies \emph{sheets} and the sheets
over a vertex its \emph{fibre}.

\begin{lemma}[A common nonvanishing cover]\label{lem:cover}\resultmark{Lemma}
Finitely many networks on the same graph admit a common cover with all
contractions nonzero if every star is nonzero and has scalar one-slot marginals.
\end{lemma}
\begin{proof}
Take the tensor product of the networks, grouping the factors at each slot;
their edge dimensions may differ. The grouped stars still have scalar one-slot
marginals and hence minimize the norm under independent special linear changes
on their slots. By compact averaging, each star has a homogeneous invariant of
positive degree separating its closed orbit from zero. We raise these invariants
to a common degree $k$ divisible by all grouped dimensions; on a slot of
dimension $m$, the resulting polynomial then transforms by $\det^{k/m}$. Since
the characters cancel across each edge, the product over vertices is invariant
under the edge gauges. Polarization and the first fundamental theorem
\cite{weyl} expand it into permutation contractions on $k$ sheets, and a nonzero
term factors as the product of the original contractions on the same cover.
\end{proof}

\step{Sampling on a cover}
A \emph{flow} assigns to each vertex a probability law on supported tuples
(those $\alpha$ with $y_v(\alpha)\ne0$), with matching marginals across edges.
For finitely many rational flows indexed by $a$, choose a common denominator $n$
and realize the law at $v$ by a list $A_v^a(1),\ldots,A_v^a(n)$. On an oriented
edge $e$, match equal labels from tail to head by a permutation $\sigma_e^a$ of
$\{1,\ldots,n\}$. We use the cover with fibre $\prod_a S_n$ and edge bijections
$g\mapsto(\sigma_e^a)_a g$. For flow $a$ and sample $j$, we assign to the lifted
vertex $(v,g)$ the tuple $A_v^a(g_a(j))$. These choices agree across joins, and
as $j$ varies the prescribed frequencies hold at \emph{each} lifted vertex and
edge separately; they persist on every further cover. We may omit any coordinate
whose matchings are all trivial.

For each sample the marked part has scalar marginals even when grouped by slot,
by full sector support and \eqref{eq:stabilizer}, so Lemma~\ref{lem:cover}
yields a further cover on which all these contractions are nonzero.
Simultaneously, for finitely many \emph{cyclically nonbacktracking} closed walks
on the original graph (closed walks that never leave a vertex through their
entry slot, including at the start), we may require all cycles of their induced
sheet permutations (composites of the edge bijections along each walk) to have
length divisible by a prescribed integer $M\ge1$. To this end we construct, for
each walk, an auxiliary network on the original graph: each traversed edge gets
a separate $M$-dimensional factor per occurrence, and successive factors are
paired by identity matrices except for one cyclic shift at one join.
Nonbacktracking places each pair on distinct slots, so slot marginals are
scalar. We include the pullbacks of these networks to the sampling cover when
applying Lemma~\ref{lem:cover}. On the final cover, a sheet cycle of length $r$
contributes the trace of the $r$-th power of the shift, which is nonzero
precisely when $M\mid r$.

A \emph{coordinate deletion} sets to zero all entries of a star outside a chosen
set of coordinates in the given bases. Fixed orbit representatives in the
following lemma are called \emph{templates}.

\begin{lemma}[Finite templates]\label{lem:finite}\resultmark{Lemma}
For fixed dimensions and arity, the stars of Theorem~\ref{thm:ports} lie in
a computable finite union of orbits under independent diagonal slot scalings.
The same holds after coordinate deletions.
\end{lemma}
\begin{proof}
We apply the inverse fourth root of each one-slot density. Up to scalars this
leaves the marked factors unchanged, and each pair matrix becomes
$\rho_s^{-1/4}X_{st}\rho_t^{-1/4}=U_{st}$. Choosing one of each pair of reversed
components, we undo its common diagonal unitary (the $h$-th root from the proof
of Theorem~\ref{thm:ports}) on the starting factors. This last change need not
be available, but it commutes with the sector projections and cancels against
its conjugate whenever corresponding slots of a star and its adjoint are joined.
We now have blocks $c_\alpha s_\alpha$, with new coefficients $c_\alpha$ and
fixed tensors $s_\alpha$ made of unit stabilizer representatives and identity
pairs.

Let $A,B$ be lists of $m$ supported tuples with identical label frequencies at
each slot, and consider the ratio
\[
                  q=\frac{\prod_{j=1}^m c_{B_j}}{\prod_{j=1}^m c_{A_j}}.
\]
On the graph joining the star to its adjoint, we sample the flows $(A,A)$ and
$(A,B)$ (laws at the star and the adjoint, respectively), with trivial matchings
for $(A,A)$, so that the fibre is $S_m$. We take a further cover of degree $k$ as
above and write $C_j,U_j$ for the sample-$j$ assignments of the two flows.
Leaving all edge labels as arguments yields the contraction table $F$. Since the
extra diagonal unitaries cancel across each join, we can group the equally many
stars and adjoints into copies of the available filtered density before wiring,
so $F$ is available. Its sampled entries are nonzero, as the marked contractions
are nonzero and every identity loop contributes its dimension.

Write $F^b$ for the entrywise power. Some $1\le b\le16^{|\supp F|}$ makes all
nonzero entries of $F^b$ have arguments in $(-\pi/8,\pi/8)$: partition the
circle into $16$ equal arcs and subtract two exponents whose powers occupy the
same arcs at every nonzero entry. Marginalization preserves this bound.
Overlapping rows then have inner product with positive real part and hence are
proportional by Lemma~\ref{lem:classical}, so the rank-one rectangle calculation
\eqref{eq:unary} factors $F^b$ on its support into unary weights.

At every lifted edge these weights cancel between the two sample lists, since
the label frequencies agree. The coefficients $c_\alpha$ also cancel at vertices
carrying the star, whereas on the adjoint side each lifted vertex contributes
$\overline q$ before the power is taken. Hence
\[
    1=\left(\frac{\prod_j F(U_j)}{\prod_j F(C_j)}\right)^b
      =\left(M_0\,\overline q^{\,k m!}\right)^b,
\]
where $M_0\ne0$ depends only on the $s_\alpha$ and the chosen cover.

To see which ratios suffice, form the matrix $D_{(x,a),\alpha}=\one_{\alpha_x=a}$
(indexed by slot--label pairs and supported tuples). For each basis vector of its
integer kernel, take $A,B$ with its negative and positive multiplicities. The
resulting ratios determine the coefficients up to
$c_\alpha\mapsto c_\alpha\prod_x z_{x,\alpha_x}$: Smith normal form reduces the
equations for $z_{x,a}$ to taking roots in $\C^\times$ and checking just these
ratios.

At fixed dimensions and arity, we choose the sectors on each slot and, for each
factor in each sector, fix its dimension, whether it is marked and, if so, its
Weyl group, consistently across tuples. We enumerate the finitely many label
supports, pairings and standard stabilizer lines for these choices, keeping
those with full scalar marked marginals at each slot. We find the covers by
enumeration, bound $|\supp F|$ by the number of edge labellings, try the
finitely many resulting roots, and solve the consistent monomial systems by
Smith normal form. Since coordinate deletions commute with diagonal scaling,
deleting the same coordinates in these lists suffices.
\end{proof}
\section{The four-port criterion}\label{sec:finitecriterion}

This section turns the criterion of Section~\ref{sec:ordinary} into the polynomial
test of Theorem~\ref{thm:main} and bounds the size of a smallest witness. The recovery
channel of Lemma~\ref{lem:twooutputs} involves a square root and an inverse on the
marginal support, so it cannot be implemented directly by ordinary contractions. We
instead compare the dimensions of two spaces of tensors. In the passing case, the edge
decomposition of Theorem~\ref{thm:ports} expresses every boundary tensor through finitely
many templates and at most one matrix per boundary leg; this bounds the dimension by a
polynomial whose degree is linear in the boundary size. When matched form fails, the
observables $H_i$ of~\eqref{eq:Pi} supply exponentially many independent directions.
Section~\ref{sec:growth} turns this gap into the polynomial $p_d$ of
Theorem~\ref{thm:decide} and derives the size bound of Corollary~\ref{cor:finitecuts}.
Section~\ref{sec:search} then finds a smallest witness in polynomial time for fixed $d$.

For a collection of generators and an ordered boundary, with ordinary or directed wiring fixed
(Sections~\ref{sec:ordinary} and~\ref{sec:continuation}), put
\[
 L_m=\Span\{T^{\otimes m}:T\text{ is the value of a diagram with this boundary}\}.
\]
The copies are \emph{synchronized}: we choose a single wiring and repeat it $m$ times. A linear
functional on these powers evaluates a degree-$m$ homogeneous polynomial at $T$. Consequently,
passing to the diagram cone, or to the directed cone in the directed case, leaves $L_m$ unchanged.

\subsection{One polynomial from growth at fixed width}\label{sec:growth}

We now take a single generator $Z\in\End(X\otimes Y)$, where $X,Y$ are distinct directed wire
types of dimension $d$, and define $L_m$ by leaving $k$ inputs and $k$ outputs of type $X$ open
and closing all wires of type $Y$. For fixed $k$, we bound the growth of $\dim L_m$ in $m$ from
above in three situations that include matched form, and from below when matched form fails; the
gap between the two bounds yields $p_d$.

\step{An upper bound from local changes of basis}
Suppose each boundary tensor, up to a scalar, is given by one of $H_{d,k}$ expressions,
each multilinear in at most $2k$ variable $d\times d$ matrices. In the $m$th tensor power,
each matrix contributes only monomials of degree $m$ in its entries. The coefficient vectors
of these monomials span a space containing $L_m$, so
\begin{equation}\label{eq:spanupper}
             \dim L_m\le H_{d,k}\binom{m+d^2-1}{d^2-1}^{2k}.
\end{equation}
Liu and Meng~\cite[Lemma~3.2 and Proposition~3.3]{matchgate} use a similar monomial
count to bound the degree of a nontrivial polynomial relation among the entries
of low-width matchgate star tables.

We can choose a common computable $H_{d,k}$ in each of the following three situations.

\begin{enumerate}
\item \emph{The tensors come from a passing cone} (the diagram cone of a passing base,
Section~\ref{sec:ordinary}). Join any nonzero boundary tensor $t$ in the cone to $t^*$ on their
marginal supports, giving each leg a separate type. This two-vertex base is balanced, and its
diagrams lift to the original cone by zero extension, since the marginals supply the support
projections. It therefore passes, so Theorem~\ref{thm:ports} and Lemma~\ref{lem:finite} give
finitely many templates up to one matrix per boundary leg. Here we allow zero padding and separate
bare wires of dimension $d$.

\item \emph{The operator $Z$ has the matched form \eqref{eq:positive}.}
Every connected component containing vertices carries one sector label. Within a sector the
private factors $A_i,B_i$ follow the wires, while at each vertex the shared factor
$\ket{\psi_i}\bra{\psi_i}$ pairs the two outputs and pairs the two inputs. The resulting paths
pair boundary factors. We absorb the matrix along each path at one endpoint and any closed-path
scalars at one leg of the component. Doing this independently in each sector, with a block
diagonal matrix at each leg, leaves only the boundary partitions, dimensions and pairings to
specify.

\item \emph{The tensor $Z$ has rank at most one across some cut} (Section~\ref{sec:intro}).
We may assume $Z\ne0$. A split into two pairs leaves only matrix paths and cycles. If a single
$Y$ leg splits off, its unary vector contracts the opposite $Y$ leg at every vertex, again
leaving only matrix paths and cycles. If a single $X$ leg splits off, the same contraction occurs
at every internal $X$ join, and at most $k$ ternary tensors survive, one for each exposed opposite
leg. On the $Y$ cycles containing them we replace each intervening path by its matrix, giving at
most $k$ matrices in total. The remaining factors are fixed unary vectors, bare wires and scalars.
The fixed tensors may depend on $Z$, but the number of expressions is bounded in terms of $d,k$
alone.
\end{enumerate}

\step{A direction for every even subset}
Suppose $0\ne Z\succeq0$ fails \eqref{eq:positive}. Since $Z$ is Hermitian, its directed cone
(Section~\ref{sec:continuation}) is Zariski closed and closed under directed wiring (including
bending wires) and adjoints. The spectral operations of Section~\ref{sec:interpolation} and the
proof of Lemma~\ref{lem:twooutputs} therefore apply to it, giving a block witness
(Section~\ref{sec:entropy}) with a positive definite nonproduct block on $S\otimes S$ or
$S\otimes\overline S$, where $S\subseteq X$. In the second case a wire of type
$\bar S$ is an $S$ wire with reversed orientation. In either case both factors of the block are
wires of type $X$, possibly reversed, so a boundary exposing only wires of type $X$ suffices. We
project each boundary leg to $S$, using the dual projection on inputs; this can only decrease
$\dim L_m$.

After projection, the closure contains the directed cone generated by the chosen block at this
boundary. Indeed, we may omit closed components, which contribute scalars, and replace every
occurrence of the block by the whole witness; the boundary projection then selects the required
sector throughout each remaining component. In particular, this dimension argument does not
require an oracle to select the block.

We apply the construction of Section~\ref{sec:continuation} to the block, calling each tensor
factor $S$ a \emph{site}; the boundary carries $k$ sites. With $A_a$, $K$ and $H_i$ as there,
we start with $K=\sum_i H_i$ and obtain the directions
\[
                         \sum_i H_i^{\otimes j}\qquad(j\ge1)
\]
by repeatedly joining one site to a site of $\Pi$ in \eqref{eq:Pi}. At each join,
$\tau(A_aA_b)=\delta_{ab}$, with $\tau$ the normalized trace, identifies the two observables and
forces the summand indices $i$ to agree. Each join adds two sites. We place the resulting
direction on any $2j$ of the $k$ sites and identities on the rest. Because every $A_a$ is
traceless, different subsets give nonzero vectors in distinct summands of
$\End(S)^{\otimes k}=(\C I\oplus\ker\Tr)^{\otimes k}$. Including the scalar direction for the
empty set gives $b=2^{k-1}$ independent directions, one for each even subset of the sites.

Exponentiating their complex linear span in the Lie algebra gives returns on the boundary bundle,
hence boundary tensors in the closure. We project them linearly onto $b$ tensor coordinates with
independent differentials at the identity. By the inverse function theorem, the image contains an
open set in $\C^b$, on which no nonzero homogeneous polynomial in these coordinates vanishes
identically. Since the coordinates are linear in $T$, each degree-$m$ homogeneous polynomial in
them is a linear functional on $T^{\otimes m}$. Counting monomials gives
\begin{equation}\label{eq:gap}
                 \dim L_m\ge h=\binom{m+b-1}{b-1}.
\end{equation}
The exponent of $m$ in \eqref{eq:gap} grows exponentially in $k$, whereas the exponent in
\eqref{eq:spanupper} grows linearly. To exploit this separation we need an effective finite list
of diagrams, which the next lemma provides. We use it twice: to construct the polynomial and to
bound the size of a witness.

\begin{lemma}[Synchronized span]\label{lem:span}\resultmark{Lemma}
Fix the wire spaces, the ordered boundary and $\ell\ge1$. For any finite set
of generators of arity at most $r$, the powers $T^{\otimes\ell}$ of tensors $T$
represented by diagrams with at most $(r+1)^{O(1)}$ vertices span $L_\ell$.
The bound is effective for both ordinary and directed wiring.
\end{lemma}
\begin{proof}
Replace each generator $f$ by $f^{\otimes\ell}$, grouping the copies by slot. A contraction on
the enlarged wires then performs the same contraction on every copy. Let $x$ be the tuple of these
new generators, $W$ the enlarged boundary space and $G$ the product of the full orthogonal or
general linear groups on the enlarged wire spaces, according to the wiring convention.

Set $U=\Span(Gx)$. A $j$-vertex diagram gives a degree-$j$ equivariant polynomial map $U\to W$.
Conversely, any such map extends to the ambient tuple space by an equivariant linear projection
onto $U$, which exists by reductivity; polarization and the first fundamental theorem
\cite{weyl} then express the extension as a linear combination of $j$-vertex diagrams, allowing
pairings between boundary slots. Thus the values at $x$ of these maps, over all degrees, span
$L_\ell$.

To make the action faithful, adjoin the direct sum $E$ of the defining wire representations. Take
multihomogeneous generators of $\C[U\oplus W^*\oplus E]^G$ and set $E=0$. The part linear in
$W^*$ corresponds to the equivariant maps above. Each contributing monomial contains exactly one
generator linear in $W^*$, and all remaining factors evaluate to scalars at $x$. A bound on the
generating degree therefore bounds the number of vertices needed.

Describe $G$ by $t$ matrix entries, including inverse entries for general linear factors. The
coefficient vectors of the polynomial $gx$, of degree at most $r$ in these entries, span a space
containing $U$, so $\dim U\le\binom{r+t}{t}$ independently of the list length. The group equations
are quadratic, and the action on $U\oplus W^*\oplus E$ has degree at most
$A=\max\{1,r,\text{number of boundary slots}\}$. With $s=\dim G$, Derksen's bounds
\cite[Theorem~1.1 and Proposition~1.2]{derksen} give generating degree at most
$2+4^{t-s}A^{2s}(\dim U+\dim W+\dim E)$.
\end{proof}

\begin{theorem}[The polynomial test]\label{thm:decide}\resultmark{Theorem}
There is a computable polynomial $p_d$ of the form \eqref{eq:poly} that is
nonnegative on states and satisfies \eqref{eq:markov}.
It vanishes on passing two-loop bases, on
four-port gadgets of passing families and on tensors of rank at most one
across some cut.
\end{theorem}
\begin{proof}
Choose $k$ with $2^{k-1}>2kd^2$, then $m$ so that $h$ in \eqref{eq:gap} exceeds the upper bound
in \eqref{eq:spanupper}. Take a bound $B\ge1$ from Lemma~\ref{lem:span} for $\ell=m$, and list
all diagrams $\Gamma$ with the specified boundary, no bare circles and exactly $B$ copies of $Z$.
When $\Tr Z\ne0$, shorter diagrams can be padded by disjoint closed copies of $Z$, each
contributing $\Tr Z$, without changing the span.

Regard the value $T_\Gamma(Z)$ of $\Gamma$ as a column vector in the ordered boundary basis, and
define
\begin{equation}\label{eq:cutcriterion}
 G_{\Gamma\Delta}=\big(T_\Gamma(Z^{\mathsf T})^{\mathsf T}T_\Delta(Z)\big)^m,
 \qquad p_d(Z)=[z^h]\det(I+zG).
\end{equation}
To implement both transposes by wiring, view the diagrams as maps on $X^{\otimes k}$ and let
$\Gamma^{\rm rev}$ be $\Gamma$ with all arrows reversed. For $k$-tuples $a,b$ of boundary indices,
\[
 \sum_{a,b} T_\Gamma(Z^{\mathsf T})_{a,b}\,T_\Delta(Z)_{a,b}
     =\sum_{a,b}T_{\Gamma^{\rm rev}}(Z)_{b,a}\,T_\Delta(Z)_{a,b}
     =\Tr\bigl(T_{\Gamma^{\rm rev}}(Z)T_\Delta(Z)\bigr),
\]
which is the scalar inside the parentheses in \eqref{eq:cutcriterion}. Closing the wires in this
way uses $2B$ copies of $Z$ and no complex conjugates, and the two wire types give two
permutations. Expanding the determinant therefore gives \eqref{eq:poly} with $q=2mBh$ and integer
coefficients, counting any bare circles by $d$.

For Hermitian $Z$, the identity $Z^{\mathsf T}=\overline Z$ makes $G$ the Gram matrix of the
vectors $T_\Gamma(Z)^{\otimes m}$. If $0\ne Z\succeq0$ fails \eqref{eq:positive}, then $\Tr Z>0$,
so the padding argument and \eqref{eq:gap} give $\rank G\ge h$. The coefficient in
\eqref{eq:cutcriterion} is the sum of the principal minors of order $h$, all nonnegative and at
least one positive. Thus $p_d(Z)>0$ for every nonzero $Z\succeq0$ without matched form.

For general $Z$, $\rank G$ is at most the dimension of the span of the right-hand vectors
$T_\Delta(Z)^{\otimes m}$, so \eqref{eq:spanupper} gives vanishing in the matched and rank-one
cases. For a passing two-loop base, or a connected gadget of a passing family, we balance the base
obtained by closing the two loops, expanding the gadget first. Each entry of $G$ is a closed
contraction of copies of this base and is therefore unchanged. If the minimum-norm representative
is zero, then $G=0$. Otherwise the open tensors extend by zero from a passing cone, with separate
bare wires left intact, so the first case of \eqref{eq:spanupper} applies. A disconnected gadget
either splits across a cut or differs from a connected gadget by a scalar.
\end{proof}

\step{A permutation observable for exact recovery}
A real-valued degree-$q$ polynomial in the entries of a state is the expectation of an observable
on $q$ copies~\cite{brun}. For $p_d$ we need only the local permutations used by Leifer, Linden
and Winter~\cite{llw} to estimate local unitary invariants. With $q,c_{\pi,\sigma}$ as in
\eqref{eq:poly}, and with $P_\pi$ and $P_\sigma$ permuting the $q$ copies of $X$ and of $Y$ as
in Section~\ref{sec:intro}, set
\[
   W_d=\frac12\sum_{\pi,\sigma\in S_q} c_{\pi,\sigma}
       \bigl(P_\pi\otimes P_\sigma+P_\pi^*\otimes P_\sigma^*\bigr).
\]
Each permutation commutes with the same change of basis on all copies of its system, so $W_d$ is
independent of the local bases. Since $p_d(\rho)$ is real, taking the Hermitian part leaves its
value unchanged. With $F$ and $\omega$ as in Section~\ref{sec:entropy} for $M=\rho$,
Theorem~\ref{thm:decide} and Lemma~\ref{lem:twooutputs} give
\[
     \Tr(W_d\rho^{\otimes q})=p_d(\rho),\qquad
     \Tr(W_d\rho^{\otimes q})=0
        \quad\Longleftrightarrow\quad F^2=F
        \quad\Longleftrightarrow\quad I(Y:X'\mid X)_\omega=0 .
\]
This identifies the zero set. The expectation need not equal the Markov gap, and we make no
efficiency claim for estimating it from copies of an unknown state.

\begin{corollary}[Finite witnesses]\label{cor:finitecuts}\resultmark{Corollary}
For a computable $B(d,r)=(r+1)^{O_d(1)}$, a family of maximum arity $r$ fails
if and only if it has a connected witness on at most $B(d,r)$ vertices.
Evaluating two-loop covers of any witness is $\hard$-hard.
\end{corollary}
\begin{proof}
If a base fails, Corollary~\ref{cor:width} gives a positive return on two single wires violating
\eqref{eq:positive}. Since its wires may have been restricted to supports of dimension less than
$d$, we extend it by zero to dimension $d$, using dual bases at the two ends of each wire. By
Theorem~\ref{thm:decide}, $p_d$ is nonzero there, hence also on some actual diagram
(Section~\ref{sec:interpolation}) by homogeneity and closure. The \emph{cut condition} (vanishing
of $p_d$ on tensors of rank at most one across a cut) forces all four ports into one component.
We remove scalar components. Every term of \eqref{eq:poly} now closes copies without bare
circles, so restoring unused dimensions and then the original vertex tuple $x$ in place of $y$
preserves the value by invariance, even for repeated or dual types. We then forget the types and
suppress binary equalities.

Since $p_d(T)$ is linear in $T^{\otimes q}$, Lemma~\ref{lem:span} for $\ell=q$ on four ordinary
ports gives a violating diagram (one with $p_d\ne0$) of the claimed size, from which we again
remove scalar components. Finally, by Theorem~\ref{thm:decide} any violating gadget defines a
failing two-loop base, to which Theorem~\ref{thm:positive} applies.
\end{proof}

In particular, for each fixed \emph{format} (domain size and list of arities), the
\emph{passing locus}, the set of passing signature lists of that format, is Zariski closed over
$\Z$ and preserved under specialization and gadget substitution. By multilinearity on the grouped
wires, we may keep just a basis among the $f^{\otimes q}$ of each arity. Thus any failing list has
a failing sublist of size at most $\min\{B(d,r),\sum_{a=1}^r\binom{d^a+q-1}{q}\}$.

\subsection{Finding a smallest witness}\label{sec:search}

Corollary~\ref{cor:finitecuts} bounds the size of a smallest witness; we now find one in
polynomial time for fixed $d$. Put $N=d^q$, with $q$ as in \eqref{eq:poly}. We seek a diagram
over the grouped tensors $f^{\otimes q}$, whose wires have dimension $N$, on which the linear
functional representing $p_d$ is nonzero. Since the size bound alone leaves too many wirings to
enumerate, we store bases of tensors on only $O_N(r+1)$ open legs. The point is that a wiring
with no narrow bisection may still be a linear combination of wirings that admit one.

Partition the slots of $(\C^N)^{\otimes n}$ into blocks of size at most $R\ge1$
and pair the blocks, allowing empty blocks. A cut is \emph{balanced} if it
separates the two blocks of every pair (each side taking one block per pair).
A \emph{slot pairing} is the invariant obtained from a perfect matching of the slots by placing
$\sum_{i=1}^N\ket{i}\otimes\ket{i}$ on each matched pair; its \emph{crossing wires} for a cut are
the matched pairs with one slot on each side.

\begin{lemma}[Balanced cuts]\label{lem:bisect}\resultmark{Lemma}
The $O(N)$-invariants are spanned by slot pairings admitting a balanced
cut with at most $L=C_NR$ crossing wires, for a computable integer $C_N$.
\end{lemma}
\begin{proof}
Suppose a nonzero invariant $v$ is orthogonal to all such pairings. We work with the compact
group $O(N)$ and the standard Hermitian inner product. Choose a side $S$ by independent fair
choices within each block pair, and write $U_S(g)$ for the action of $g$ on the chosen slots
alone. The idea is that if many slots must cross every cut, the action on each side has to vary
rapidly near the identity; averaging over $S$ rules this out.

\step{Averaging over cuts}
Put $\epsilon=1/(8R)$. We claim that
\[
      F(g)=\EE_S\langle v,U_S(g)v\rangle>0
              \qquad(\|g-I\|_{\HS}\le2\epsilon).
\]
Write $g=h^2$ with $\|h-I\|_{\HS}\le2\epsilon$ by halving rotation angles. By invariance of $v$
we can remove a simultaneous action of $h$ on all slots, after which each block pair of sizes
$a,b$ contributes the Hermitian part of $h^{\otimes a}\otimes(h^{-1})^{\otimes b}$ to the
averaged operator. Its operator-norm distance from the identity is at most
$2\epsilon(a+b)\le1/2$, and the tensor product of these positive definite operators is positive
definite.

\step{A small eigenvalue}
Let $\Delta$ be the sum of squares of the coordinate-plane rotation derivatives on $O(N)$, and
let $D_S$ be the positive Casimir operator, the corresponding sum of negative squares of the
generators of $U_S$. We average the orbit of $v$ near the identity under normalized Haar measure,
\[
 u(g)=\|g-I\|_{\HS}^2,\qquad
 \phi(g)=(\epsilon^2-u(g))_+^3,\qquad
 w_S=\int\phi(g)U_S(g)v\,dg .
\]
The weight satisfies $-\Delta\phi\le A_N\epsilon^{-2}\phi$ for $A_N=(N^2+2)^2$. Indeed,
$\Delta u=2(N-1)\Tr g$, and $|\nabla u|^2=2\|g-g^{\mathsf T}\|_{\HS}^2\ge2u$ on the support,
using $g-g^{\mathsf T}=(I+g^{\mathsf T})(g-I)$.
For $x=\epsilon^2/(\epsilon^2-u)$ on its interior, differentiation gives
$-\epsilon^2\Delta\phi/\phi\le6N(N-1)x-12x(x-1)\le A_N$.

Whenever both weights are nonzero, $g^{-1}h$ lies in the region where $F$ is positive. Thus
\[
\begin{aligned}
 0<\EE_S\|w_S\|^2
   &=\iint\phi(g)\phi(h)F(g^{-1}h)\,dg\,dh,\\
 \EE_S\langle w_S,D_S w_S\rangle
   &=\iint\phi(g)(-\Delta\phi)(h)F(g^{-1}h)\,dg\,dh
      \le A_N\epsilon^{-2}\EE_S\|w_S\|^2 ,
\end{aligned}
\]
where the second line uses integration by parts. Hence, for some $S$, $w_S$ has a nonzero
eigencomponent of $D_S$ with eigenvalue at most $A_N\epsilon^{-2}$.

\step{Counting the remaining slots}
Any sequence of contractions within $S$ leaving at most $L$ chosen slots annihilates $v$.
Indeed, the result is invariant, and any pairing of its remaining slots yields a pairing of the
original slots with at most $L$ crossings, so the first fundamental theorem \cite{weyl} applies.
Contractions intertwine the actions on the chosen slots, hence also their Casimir operators.
Such a sequence therefore annihilates $w_S$ and each of its eigencomponents.

We contract as many pairs within $S$ as possible while keeping the low eigencomponent nonzero.
The resulting vector has $j>L$ chosen slots, and every two-slot trace among them vanishes.
Let $E_{il}$ be the sum over these $j$ slots of the matrix unit $\ket{i}\bra{l}$ on each slot.
On the common kernel of these traces, which contains our vector, the trace terms in
the expansion of $D=-\sum_{i<l}(E_{il}-E_{li})^2$ vanish. On this subspace,
\[
 D=j(N-1)I+2\sum_{a<b}\swap_{ab}
   =\sum_{i,l} E_{il}E_{li}-jI\ \succeq\ (j^2/N-j)I .
\]
Here the off-diagonal products are positive and $\sum_i E_{ii}=jI$. For
$C_N=N+8N(N^2+2)$ this lower bound exceeds $A_N\epsilon^{-2}$, contradicting preservation of
the eigenvalue.
\end{proof}

\step{The search}
Set $R=\max\{4,r\}$. For each size $s\le B(d,r)$ and ordered boundary size $b\le2L$, we store
a basis of the span of all grouped diagram tensors of this size and boundary, retaining a
realizing diagram for every basis vector. For zero or one vertex, we generate a spanning set of
pairings on the boundary and vertex slots by closing a basis under adjacent transpositions,
starting from one pairing; an odd total gives no pairing. We then insert each possible vertex
and keep independent outputs.

For $s\ge2$, we pair the vertex blocks (the slots of each vertex) and separately pair the $b$
single-slot boundary blocks, padding either list with an empty block if needed, and apply
Lemma~\ref{lem:bisect} to the wiring before inserting the vertices. It therefore suffices to
combine bases at sizes $\lfloor s/2\rfloor$ and $\lceil s/2\rceil$ over the allowed boundary
splits, joining $j\le L$ additional slots in order. Each child needs at most
$\lceil b/2\rceil+L\le2L$ slots, and bilinearity gives the desired span. Because pairing tensors
have rational coordinates, the spanning assertion holds over the input number field.

For $d\ge2$ the cost of the arrays, bases and boundary splits is $N^{O_N(R)}$ times a polynomial
in the input length. This is polynomial, since a dense table of arity $r$ has $d^r$ entries.
Each stored contraction uses polynomially many vertices and at most exponentially many summands.
Clearing denominators in the entries and the field multiplication table gives polynomial bit
lengths, so exact elimination suffices.

We test the stored bases with four boundary legs in order of increasing size. The first basis
vector on which the functional for $p_d$ is nonzero gives a smallest witness: its ports are
connected by the cut condition, and minimality excludes extra vertices. We suppress bare circles.
For $d=1$ the cut condition rules out every witness.
\section{Exact evaluation}\label{sec:algorithm}

This section proves the tractable half of Theorem~\ref{thm:main}. Suppose that the
search of Section~\ref{sec:search} finds no witness for $\Sig$. Then $\Sig$ passes by
Corollary~\ref{cor:finitecuts}, and we must compute $Z(H)$ in polynomial time for an
arbitrary network $H$ over $\Sig$.

The equality tensor $E$ of Section~\ref{sec:gap} illustrates the idea. On a connected
graph, the label of one edge determines all the others, and each of the $d$ choices
contributes one. Theorem~\ref{thm:ports} suggests a similar calculation for every
passing family: once a sector is chosen on each edge, what remains is a product of local
scalars, traces of matrix products and a stabilizer overlap. Two difficulties arise.
There may be exponentially many choices of sectors, and even writing down the
decomposition may require a large number field. We therefore recover the factors over
small finite fields, sum over the sectors by grouping proportional rows, and reconstruct
$Z(H)$ from its residues. Section~\ref{sec:overview-recovery} describes the evaluation
modulo a prime, Section~\ref{sec:overview-sum} explains how the sum over sectors is
organized, and Section~\ref{sec:parameters} reconstructs the exact value for arbitrary
fixed complex weights. The proofs in Appendix~\ref{sec:evalproofs} use the results
on closed orbits from Appendix~\ref{sec:appendix}.

\subsection{Evaluation modulo a prime}\label{sec:overview-recovery}

Consider first integer weights of absolute value at most $W$, where $W\ge1$. Since the
values of connected components multiply and isolated vertices contribute scalars, we may
assume that $H$ is connected, with $n$ vertices and $m\ge1$ edges. The sum defining
$Z(H)$ has $d^m$ terms, each of absolute value at most $W^n$, so $B=d^mW^n$ bounds
$|Z(H)|$. We use only primes that do not divide the integer $M$ of
Proposition~\ref{prop:uniform} below.

A \emph{sector assignment} $s$ chooses one sector label for each edge, and
$\overline F(s)$ denotes its contribution over the finite field. \textsc{ContractMod}
makes two passes over the edges. The first pass contracts all $m$ edges but keeps all
$m$ sector labels; only the second pass sums over them. Throughout, a data structure
$R$ stores the surviving assignments implicitly, as explained in
Section~\ref{sec:overview-sum}.

\begin{figure}[!htbp]
\centering
\begin{minipage}{\linewidth}
\small
\hrule\smallskip
\noindent\textsc{Evaluate}$(H)$ \hfill \textit{Integer weights}\par
\smallskip
\begin{tabular}{@{\hspace{1em}}l@{}}
Choose distinct small primes $p\nmid M$ with product greater than $2B$.\\
\textbf{for each} chosen prime $p$ \textbf{do}\\
\qquad $r_p\gets\textsc{ContractMod}(H\bmod p)$\\
\textbf{return} the integer in $[-B,B]$ congruent to $r_p$ modulo each $p$.
\end{tabular}
\par\smallskip\hrule\smallskip
\noindent\textsc{ContractMod}$(\bar x)$ \hfill \textit{One connected component over a finite field}\par
\smallskip
\begin{tabular*}{\linewidth}{@{\hspace{1em}\extracolsep{\fill}}lr@{}}
$z\gets\textsc{ClosedRepresentative}(\bar x)$ & \cref{sec:flagalgorithm}\\
\textbf{if} $z=0$ \textbf{then return} $0$ &\\
$\mathcal D\gets\textsc{RecoverFactors}(z)$ & \cref{sec:local}\\
Initialize $R$ from the nonzero blocks at each vertex of $\mathcal D$. & \cref{sec:prefixes}\\
\textbf{for} $i=1,\ldots,m$ \textbf{do} &\\
\qquad Restrict $R$ to assignments surviving the contraction of edge $i$. & \cref{sec:forward}\\
\textbf{for} $j=m,\ldots,1$ \textbf{do} &\\
\qquad Group rows for label $j$ up to scale and record a row $v_j$ per class in $R$. & \cref{sec:backward}\\
\qquad Discard from $R$ the classes for which $\sum_a v_j(a)=0$. &\\
\textbf{if} $R$ is empty \textbf{then return} $0$ &\\
Choose any surviving assignment $s$ with its recorded rows $v_m,\ldots,v_1$. &\\
$q\gets\overline F(s)$ & \cref{sec:evaluate}\\
\textbf{for} $j=m,\ldots,1$ \textbf{do} &\\
\qquad $q\gets q\cdot(\sum_a v_j(a))/v_j(s_j)$ &\\
\textbf{return} $q$ &
\end{tabular*}
\par\smallskip\hrule
\end{minipage}
\end{figure}

For algebraic weights we need \textsc{ContractMod} over finite extensions of $\F_p$.
Fix bounds $d$ and $r$ on the dimension and the arity. The input $\bar x$, over a finite
field $k$ of characteristic $p$, is the reduction of an instance $x$ over a passing
algebraic family with these bounds, at a place above $p$ where all entries of $x$ are
integral.

\filbreak
\begin{proposition}[Modular evaluation]\label{prop:uniform}\resultmark{Proposition}
Given $d,r$, one can compute an integer $M\ge1$ and a deterministic algorithm
that evaluates $\bar x$ from its reduced tables alone whenever $p\nmid M$.
Its running time is polynomial in the input size and $|k|$.
\end{proposition}

We first move $\bar x$ to a point $z$ on the closed orbit by taking a limit of
edge gauges. This preserves the contraction.

We match each vertex of $z$ to one of finitely many templates (Lemma~\ref{lem:finite}).
The search takes place over an extension $K/k$ of degree bounded in terms of
$d$ and $r$ (\cref{sec:local}). At each slot we thus have at most
$|K|^{d^2}=|k|^{O_{d,r}(1)}$ matrices to try.
Whenever a comparison or a swap reveals a splitting at one end of an edge, we impose the
dual splitting at the other end, and each edge splits only a bounded number of times.

A change of basis over $\C$ can become singular modulo $p$, so the tests cannot simply
be transported from characteristic zero. \Cref{sec:bridge} shows that $z$ is the
reduction of a network related by edge gauges to a balanced complex network with the
same local templates. The lift is used only in the proof. The algorithm uses the
projectors of \cref{sec:canonical} to perform the tests without complex conjugation.

\subsection{Summing over the sectors}\label{sec:overview-sum}

For a given assignment $s$, the value $\overline F(s)$ is the product of the local
scalars $c_{v,\alpha}$, the traces of the pair matrices around the loops of unmarked
factors, and the overlap of the stabilizer states on the marked factors, all as in
Theorem~\ref{thm:ports}. Even if every
block chosen by $s$ is nonzero, a loop of invertible matrices can close with trace zero,
so the first pass determines the support of $\overline F$ one edge at a time.
In the complex lift, the support of the reduced state on the two slots of
the next edge partitions the surviving assignments into classes. Distinct
supports are orthogonal by Lemma~\ref{lem:classical}, so there are at most $d^2$ classes.
The contraction retains or discards each class as a whole. The algorithm
distinguishes the classes from the residue data alone and tests just one
assignment per class (\cref{sec:forward}).

For the second pass, fix the first $m-1$ labels and let the last one vary. Suppose that
the resulting row is $(c,2c)$ with $c\ne0$. We store only $(1,2)$: if we later know the
first entry, we multiply it by $3$ to obtain the row sum, and if we know the second, we
multiply it by $3/2$. Both multipliers can be read off from $(1,2)$, and a row of the
form $(c,-c)$ drops out altogether.

More generally, after summing out labels $m,\ldots,j+1$, we group the nonzero rows for
label $j$ up to proportionality and store one representative $v_j$ per class,
normalized at its first nonzero entry. There are at most $d$ classes by
Lemma~\ref{lem:classical}, since distinct classes are orthogonal in the lift. For a
surviving assignment $s$, multiplying the entry at $s_j$ by
\[
                         \frac{\sum_a v_j(a)}{v_j(s_j)}
\]
gives the row sum. Thus the final loop of \textsc{ContractMod} starts with the
contribution of a single assignment and ends with the sum over all of them. For $E$ the
multiplier is one until only the first label remains; its row is $(1,\ldots,1)$, which
gives back the factor $d$.

To find representatives without listing all assignments, $R$ stores examples of how
prefixes of labels extend to surviving assignments, and one example can serve many
prefixes. If $ua$, $ub$ and $u'a$ extend to surviving assignments, then so does $u'b$,
by the Mal'tsev property of Lemma~\ref{lem:classical}, and the same holds for class
names. Hence two prefixes of equal length reach identical or disjoint sets of classes,
and once one prefix has been explored, we can skip any other prefix that reaches a class
already found. \Cref{sec:prefixes} bounds the total work, and \cref{sec:modular-proof}
gives the uniform choice of $M$.

\subsection{Exact reconstruction}\label{sec:parameters}

For fixed integer weights $\log B=O(n+1)$, so polynomially many primes of polynomial
size suffice in \textsc{Evaluate}. Over a fixed number field we clear denominators and
reconstruct each coefficient in a power basis. For arbitrary fixed complex weights, the
output is the list of polynomial coefficients in the presentation of
\cref{sec:exact-proof}.

\begin{theorem}[Fixed complex weights]\label{thm:complex}\resultmark{Theorem}
Theorem~\ref{thm:main} holds in this presentation with the same $p_d$ and
witness bound. For fixed $d,r$ and a fixed number field, evaluation on passing
families is uniform in the signature list.
\end{theorem}

The proof in \cref{sec:exact-proof} obtains the evaluation by interpolation and Chinese
remaindering. For hardness it suffices to specialize the weights while preserving a
single witness. Together with Corollary~\ref{cor:finitecuts}, this completes the proof
of Theorem~\ref{thm:main}.

\pdfbookmark[1]{Acknowledgments}{acknowledgments}
\section*{Acknowledgments}
We thank Zhengfeng Ji and Boning Meng for fruitful discussions.

\step{AI use}
OpenAI's GPT-6.3~Astra helped us explore mathematical ideas, develop proofs,
and improve the writing and presentation of this paper.

\clearpage
\pdfbookmark[1]{References}{bibliography}
\begingroup
\renewcommand{\bibfont}{\small}
\setlength{\bibsep}{2.5pt plus 1pt minus .5pt}

\endgroup

\clearpage
\appendix
\section{Proofs for exact evaluation}\label{sec:evalproofs}

We prove Proposition~\ref{prop:uniform} and Theorem~\ref{thm:complex} of
Section~\ref{sec:algorithm}. Throughout the modular algorithm, $d,r$ are fixed,
$k$ is a finite field of characteristic $p$, and $\bar x$ is the reduction of
an integral instance $x$ as in Proposition~\ref{prop:uniform}.

On each connected component with an edge, Theorem~\ref{thm:flag} finds a point
$z$ on the closed orbit in $\overline{G\bar x}$, where $G$ is the edge-gauge group of
Section~\ref{sec:ordinary}. By invariance, $z$ and $\bar x$ have the same contraction.
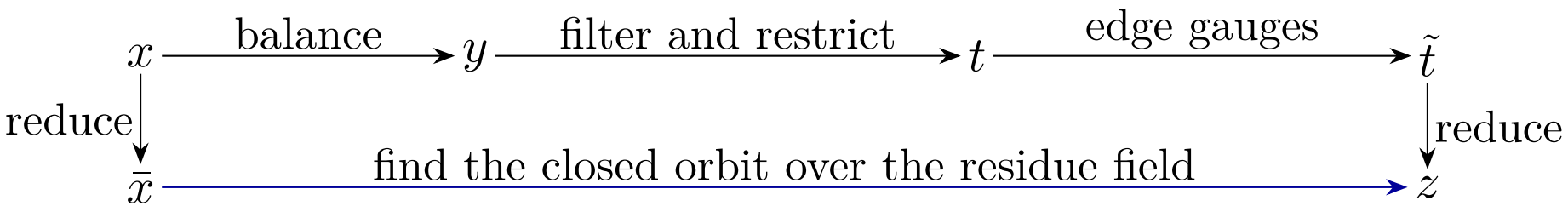
\[
\begin{tikzpicture}[x=1cm,y=1cm,>=Stealth,every node/.style={inner sep=1.4pt}]
 \node (x) at (0,0) {$x$};
 \node (y) at (2.6,0) {$y$};
 \node (t) at (6.5,0) {$t$};
 \node (l) at (10,0) {$\tilde t$};
 \node (r) at (0,-1.02) {$\bar x$};
 \node (z) at (10,-1.02) {$z$};
 \draw[->] (x)--node[above,font=\small]{balance} (y);
 \draw[->] (y)--node[above,font=\small]{filter and restrict} (t);
 \draw[->] (t)--node[above,font=\small]{edge gauges} (l);
 \draw[->] (l)--node[right,font=\small]{reduce} (z);
 \draw[->] (x)--node[left,font=\small]{reduce} (r);
 \draw[->,draw=sea] (r)--node[above,font=\small]{find the closed orbit over the residue field} (z);
\end{tikzpicture}
\]
The algorithm follows the lower path; the upper path appears only in the proof. When
$z\ne0$, Theorem~\ref{thm:lift} constructs an integral lift $\tilde t$ of $z$ related by
edge gauges to a balanced tuple $t$, and Theorem~\ref{thm:local} recovers the sectors and
tensor factors of $t$ over the residue field directly from $z$.

The appendix proceeds in this order. \Cref{sec:canonical} constructs projectors that
perform the tests of Section~\ref{sec:controls} without complex conjugation, and
\cref{sec:bridge,sec:local} prove Theorems~\ref{thm:lift} and~\ref{thm:local}. We then
evaluate a fixed assignment in \cref{sec:evaluate} and use the prefix algorithm of
\cref{sec:prefixes} in both passes of the summation (\cref{sec:forward,sec:backward}).
\Cref{sec:modular-proof} completes the proof of Proposition~\ref{prop:uniform}, and
\cref{sec:exact-proof} proves Theorem~\ref{thm:complex}.

\subsection{A canonical projector}\label{sec:canonical}

The tests of Section~\ref{sec:controls} use the pure-state projector $tt^*/\|t\|^2$, but
complex conjugation need not descend to the residue field. Even over $\C$, a change of
basis $g$ takes $tt^*$ to $gtt^*g^*$, whereas compatibility with contractions requires
similarity. We therefore take the adjoint at one representative $s$ and transport its
projector by similarity, which yields a possibly nonorthogonal idempotent.

For this local question, let $G=\prod_i\GL(X_i)$ act independently on the slot spaces $X_i$
of one star, including the two ends of any loop. Write $[t]$ for the line through $t\ne0$
and $D_i(t)=\Tr_{\ne i}(tt^*)/\|t\|^2$ for its normalized one-slot marginals.
We call $s\in Gt$ \emph{canonical} if every two-slot reduction of $ss^*$ has matched
form~\eqref{eq:positive} and
\begin{equation}\label{eq:starbalance}
                    \bigl(\bigotimes_i D_i(s)\bigr)s\in\C^\times s .
\end{equation}
As in Section~\ref{sec:classical}, \emph{available} means lying in $\CC^\#$, and a slot
filter applies an invertible operator to one slot (see the proof of
Lemma~\ref{lem:mark}).

\begin{lemma}[Canonical dual]\label{thm:canonical}\resultmark{Lemma}
Suppose $tt^*$ is available and $D_i(t)\succ0$ for every $i$.
Available positive definite slot filters take $t$ to a canonical $s$, unique in
$Gt$ up to scaling and local unitaries. The stabilizer of $[s]$ is closed
under adjoints, and
\begin{equation}\label{eq:stardual}
                B([gs])=g\,\frac{ss^*}{\|s\|^2}\,g^{-1}
\end{equation}
defines a regular equivariant map on $G[s]$.
\end{lemma}
\begin{proof}
We first maximize the sum of the marginal entropies using only available filters.
Apply Theorem~\ref{thm:ports} to the two stars $t$ and $t^*$ joined along corresponding
slots; their marginals balance by construction, and the proof uses only their densities.
As in Lemma~\ref{lem:finite}, filtering each slot by $D_i(t)^{-1/4}$ makes the conditional
marginals maximally mixed within each sector. Let $\tau$ be the resulting distribution on
sector tuples, given by the normalized squared block norms, let $R$ be its support, and
let $d_i(a)$ be the dimension of sector $a$ on slot $i$.

Let $U$ consist of the functions $u(\alpha)=\sum_i u_i(\alpha_i)$ on $R$ for which each
$e^{u_i}$ is an available positive invertible sector weight on slot $i$, that is, an
available operator acting on sector $a$ by $e^{u_i(a)}$. Then $U$ is a real subspace with
a rational basis. Indeed, for any such weight $w$ on a set $A$ of sector labels, the
spectral characters of Section~\ref{sec:controls} give every $e^b$ satisfying
\[
       \prod_{a\in A} w(a)^{n_a}=1
       \quad\Longrightarrow\quad n\cdot b=0 \qquad (n\in\Z^A).
\]
These rational subspaces contain the original logarithms. Since products of weights add
their logarithms and a finite spanning set suffices, the controls can be fixed. Finally,
constants belong to $U$.

Filtering by the weights $e^{u_i/2}$ gives a \emph{filtered law} $q\propto\tau e^u$. In
sector $a$ the marginal remains scalar, with eigenvalue $q_i(a)/d_i(a)$, where $q_i$ is
the $i$th marginal of $q$: the conditional densities are unchanged, and by
Section~\ref{sec:ports} the marginal commutes with the sector projections. Consider the
negative sum of marginal entropies,
\[
  J(q)=\sum_{i,a} q_i(a)\log\frac{q_i(a)}{d_i(a)} .
\]
For a filtered law, $\nabla J(q)\in U$, since its value at $\alpha$ is the sum of
$1+\log(q_i(\alpha_i)/d_i(\alpha_i))$ over $i$ and the marginals themselves are available.

We claim that these filters attain the minimum of $J$ over \emph{all} laws on $R$. Given
any strictly positive law $r$, minimize the relative entropy
$\KL(q\Vert\tau)=\sum_\alpha q(\alpha)\log(q(\alpha)/\tau(\alpha))$ subject to
$\langle q-r,u\rangle=0$ for all $u\in U$. Mixing toward $r$ rules out zero entries at the
minimum, and stationarity gives $\log(q/\tau)\in U$, so the minimizer is a filtered law.
By convexity, and since $r-q$ is orthogonal to $\nabla J(q)\in U$,
\[
       J(r)\ge J(q)+\langle r-q,\nabla J(q)\rangle=J(q).
\]
By compactness, some limit $q^*$ of filtered laws minimizes $J$ globally. All marginals of
$q^*$ are positive, since at a missing symbol mixing toward $\tau$ has derivative $-\infty$.
For each filtered law, iterating the factorization~\eqref{eq:unary} of
Lemma~\ref{lem:classical} gives $q(\alpha)\ge\prod_i q_i(\alpha_i)$ on $R$, because each
denominator is at most one. Consequently $q^*>0$, and $\log(q^*/\tau)\in U$ by continuity.
At this interior minimum $\sum_i\log(q_i^*(\alpha_i)/d_i(\alpha_i))$ is constant on $R$,
which is~\eqref{eq:starbalance}. The filters commute with the initial inverse fourth
roots. Since the permitted positive weights satisfy monomial equations with integer
exponents, real closed field transfer gives algebraic filters for algebraic data. Finally,
the filtered density is available, so all its two-slot reductions have matched form. This
proves existence.

\step{The stabilizer}
Put $D_i=D_i(s)$, and let $\rho_{ij}$ denote the normalized reduction of $ss^*$ to slots
$i,j$. By~\eqref{eq:starbalance}, $D_i\otimes D_j$ preserves the support of $\rho_{ij}$,
since the action on the complementary slots is invertible. In a matched block the shared
Schmidt terms acquire multipliers $\lambda_a^2$, where $\lambda_a$ are the positive
Schmidt probabilities, and preservation of the shared line forces these to coincide. Thus
each shared pair is maximally entangled, and $[\rho_{ij},D_i\otimes I]=0$.

Let $\mathfrak h_s$ be the Lie algebra of the stabilizer of $[s]$. For
$(A_i)_i\in\mathfrak h_s$ write $A=\sum_i A_i$, extending each operator by identities,
so that $As=\lambda s$ for some $\lambda\in\C$. Multiplying by $s^*/\|s\|^2$ on the
right and tracing out all slots except $i$ gives
\[
       A_i D_i=\lambda D_i-\sum_{j\ne i}\Tr_j[(I\otimes A_j)\rho_{ij}].
\]
The right-hand side commutes with $D_i$, hence so does $A_i$. Since operators on
distinct slots commute,
\[
  \|(A-\lambda I)^*s\|^2
     =\bra{s}[A,A^*]\ket{s}
     =\|s\|^2\sum_i\Tr(D_i[A_i,A_i^*])=0 .
\]
Thus $\mathfrak h_s$ is closed under adjoints.

\step{Uniqueness}
By polar decomposition we may compare $s$ with $s'=e^H s$ satisfying the same hypotheses,
where $H=\sum_i H_i$ with $H_i$ Hermitian on slot $i$. Both $\mathfrak h_s$ and
$\mathfrak h_{s'}=\Ad_{e^H}\mathfrak h_s$ are closed under adjoints, so $\Ad_{e^{2H}}$
preserves $\mathfrak h_s$. As this is a positive definite operator on the direct sum of
the slot matrix spaces, all its real powers preserve $\mathfrak h_s$. The lines $[e^{uH}s]$
therefore have the same stabilizer Lie algebra. Each element of this algebra acts on these
lines by a continuous choice from a finite set of eigenvalues, hence by a constant.

Write $D'_i=D_i(s')$. Taking logarithms in~\eqref{eq:starbalance} puts $(\log D_i)_i$ and
$(\log D'_i)_i$ in this common algebra, and equating the expectations of their difference
at the two endpoints gives
\[
        0=\sum_i\Tr\bigl((D_i-D'_i)(\log D_i-\log D'_i)\bigr).
\]
Each term is the sum of the two relative entropies between $D_i$ and $D'_i$, so
$D_i=D'_i$. The derivative of $\log\|e^{uH}s\|^2$ is $2\sum_i\Tr(H_i D_i(e^{uH}s))$, which
therefore takes equal values at $u=0,1$. Its second derivative is four times the variance
of $H$ in the normalized state along the path. This variance must vanish, so $e^H$ fixes
$[s]$.

Hence both polar factors of a stabilizer element fix $[s]$. Their adjoints do as well,
and they commute with $ss^*/\|s\|^2$. Thus the stabilizer group is closed under adjoints,
and \eqref{eq:stardual} is well defined. Regularity follows by descent to the homogeneous
space $G/\operatorname{Stab}([s])$.
\end{proof}

Each $B([t])$ is a rank-one idempotent with image $[t]$. Thus $B([t])=t\ell_t$ determines
a covector $\ell_t$ for each $t\in Gs$; idempotence gives $\ell_t t=1$, and equivariance
gives $\ell_{gt}=\ell_t g^{-1}$.

\subsection{Lifting a closed orbit}\label{sec:bridge}

We now prove Theorem~\ref{thm:lift}, which relates the closed representative $z$ to a
balanced complex tuple with the same local templates. A change of basis over $\C$ can
become singular on reduction, and a change at one end of an edge forces the inverse
transpose at the other. We therefore need a single choice of edge gauges that preserves
every \emph{local orbit}, the orbit of a star under independent changes of basis on its
slots.

Let $x$ be as in Proposition~\ref{prop:uniform}, on a connected graph with at least one
edge. Fix a place above $p$ on the algebraic numbers, with additive valuation $\nu$
normalized by $\nu(p)=1$; thus $a$ is \emph{integral} if $\nu(a)\ge0$ and a \emph{unit} if
$\nu(a)=0$. Write a bar for reduction, and let $z\ne0$ lie on the closed orbit in
$\overline{G\bar x}$, with $G$ again the edge-gauge group. In this and the next subsection
we exclude finitely many characteristics depending only on $d,r$. A star's \emph{support}
at a slot is the image of its flattening at that slot, opposite supports \emph{pair
perfectly} if the edge pairing is nondegenerate on them, and compression restricts edges
to subspaces (Section~\ref{sec:interpolation}). Balance is as in
Section~\ref{sec:ordinary}, $\CC^\#$ is the set of available tensors of
Section~\ref{sec:classical}, and templates are the orbit representatives of
Lemma~\ref{lem:finite}.

\begin{theorem}[Simultaneous lift]\label{thm:lift}\resultmark{Theorem}
Opposite slot supports of $z$ pair perfectly. After compression and a finite
extension of the number field, $z$ has an integral lift $\tilde t=gt$, where
$g$ is an edge gauge and $t$ is balanced with full slot supports and $t_v\in\CC^\#$.

At each vertex $v$, $\tilde t_v$ and $z_v$ lie in the local orbits of $s_v$
and $\bar s_v$, respectively, with $s_v$ drawn from a finite list of templates
depending only on $d,r$.
\end{theorem}

\begin{proof}
Let $y$ be the algebraic minimum tuple for $x$, of minimum norm in $\overline{Gx}$
(Sections~\ref{sec:ordinary} and~\ref{sec:interpolation}). If $y=0$, then $x$ and zero
agree on invariants, contradicting $z\ne0$ by Lemma~\ref{lem:integral}. We work on the
\emph{active spaces}, the supports of the edge marginals of $y$, in the frames of
Theorem~\ref{thm:ports}. To identify the coordinates of $y$ that can survive reduction
together, we first express their valuations through one-slot filters; an entropy
minimization then selects the surviving coordinates while keeping every edge balanced.

\step{Available filters}
Write $I_e$ for the basis indices of edge $e$, and $L_e\subseteq\R^{I_e}$ for the
logarithms of available positive definite diagonal returns on $e$, identifying the two
ends by duality. As in Lemma~\ref{thm:canonical}, $L_e$ is a rationally defined real
subspace containing the constants. Indeed, the logarithms of any one diagonal annihilate
its integer multiplicative relations, and every vector annihilating these relations is
realized as a logarithm by a spectral character. Taking products for finitely many
spanning directions gives all of $\exp L_e$ with fixed controls.

Apply filters from $\exp L_e$ independently to the slots of a star; its one-slot marginals
then remain diagonal. Indeed, by the swap argument of Section~\ref{sec:ports} the filters
factor within each sector. On a marked factor each filter is scalar, since its
vectorization is a pure state on marked spaces with full marginals and hence has flat
marginals by Lemma~\ref{lem:mark}. The unmarked pair matrices remain diagonal, and the full
marginal, being an available positive definite return, commutes with the sector
projections; its diagonal therefore has logarithm in $L_e$.

Two indices in $I_e$ have the same \emph{colour} if every vector in $L_e$ agrees on them;
these colour classes serve a different purpose from the sectors of Theorem~\ref{thm:ports}.
Every filtered marginal is scalar on each colour. In fact, the components of a star
indexed by colour tuples satisfy the flatness condition~\eqref{eq:flatstars} of
Section~\ref{sec:blockflag} separately, with colour classes as blocks. To see this, leave
one slot unfiltered and vary the other filters: each tuple of colours on the other slots
contributes a distinct exponential of the filter parameters, so by linear independence
each coefficient is block scalar. This gives both the scalar diagonal blocks and the
vanishing mixed partial traces required in~\eqref{eq:flatstars}.

\step{The valuation of a coordinate}
Give the two slots $h$ of each edge $e$ opposite signs $\epsilon_h=\pm1$. Write $e(h)$ for
the edge containing slot $h$, and $h\ni v$ when $h$ is a slot at $v$. For every
\emph{occupied} coordinate $i=(i_h)_{h\ni v}$, that is, one with $y_v(i)\ne0$, we claim that
\begin{equation}\label{eq:cost}
 \nu(y_v(i))=\sum_{h\ni v}\bigl(b_h+\epsilon_h g_{e(h)}\bigr)(i_h),
 \qquad b_h\in L_{e(h)},\quad g_e\in\R^{I_e},
\end{equation}
where all vectors can be chosen rational. The $b_h$ describe independent available
filters, whereas the $g_e$ need only describe compatible gauges: the two slots of $e$
carry $g_e$ with opposite signs, so their contributions cancel in every closed
contraction, where both slots of an edge carry the same index.

We compute two contributions. On a supported sector tuple $\alpha$ we use the scalar
$c_{v,\alpha}$ of Theorem~\ref{thm:ports}, with fixed unit representatives of the marked
states. For the unmarked pairs, let $C$ be each pair's strong component, with diagonal
matrix $R_C$ as in Theorem~\ref{thm:ports}, and put
\[
 d_{Cj}=\nu((R_C)_{jj}),\qquad \mu_C=\min_j d_{Cj},\qquad
 w_v(\alpha)=\nu(c_{v,\alpha})+\sum_{\text{pairs in }\alpha}\mu_C .
\]
Away from fixed primes the nonzero marked entries are units. Thus $w_v$ accounts for the
sector, leaving an excess $d_{Cj}-\mu_C$ for every pair in component $C$ carrying index $j$.

\step{Sector contributions}
We read $w_v$ from closed networks on a common cover, controlling two cancellations.
First, every nonzero contraction of standard marked states is a unit at good primes.
Indeed, compare the product of the vertex states with the product of normalized evaluation
pairs, and let $S,S'$ be their stabilizer label groups. By~\eqref{eq:stabilizer}, their
squared overlap in dimension $D$ is zero or $|S\cap S'|/D$, since the phases on
$S\cap S'$ sum as a character. Here $|S\cap S'|$ divides $D$, and the prime divisors of
$D$ and of the normalization factors are bounded locally. Both the contraction and its
conjugate are integral, so a nonzero contraction is a unit even when $\nu$ is not
invariant under conjugation.

Second, choose a period $M$ (as in Section~\ref{sec:covers}, not the constant of
Proposition~\ref{prop:uniform}) divisible by the multiplicative orders of the residues of
all unit ratios of diagonal entries of each $R_C$. For every exponent $r$ (not the arity
bound) with $M\mid r$ and $p>d$,
\[
                         \nu(\Tr R_C^r)=r\mu_C .
\]
Indeed, after division by the $r$-th power of an entry of minimum valuation, the trace
reduces to the number of minimizers, which is at most $d<p$.

Take rational flows affinely spanning the polytope of flows of Section~\ref{sec:covers}.
Include a strictly positive flow; the squared sector norms of $y$ give one, and
rationality gives a rational one. Sample the flows on one cover as in that section, making
all sampled marked contractions nonzero, and impose the divisibility condition with $M$ on
the shortest period of each walk of unmarked positions. These walks are cyclically
nonbacktracking, since a pair always uses distinct slots, so every lifted unmarked loop
has length divisible by $M$.

Retaining all lifted edge labels by comparisons gives an available contraction table $F$,
since each $y_v\in\CC$. On the samples, $\nu(F)$ is exactly the sum of $w_v$ over the
lifted vertices. Apply the spectral character $a\mapsto 2^{\nu(a)}$ to the nonzero entries
of $F$, keeping zeros fixed. By~\eqref{eq:unary} the resulting available table factors on
its support into unary weights, each with full support because the positive flow samples
every label at every lifted edge. Taking base-two logarithms, averaging over samples for
each flow $q$, and dividing by the cover degree gives
\[
              \sum_v\langle w_v,q_v\rangle=\sum_e\langle u_e,q_e\rangle ,
              \qquad u_e\in L_e .
\]
Here $q_v$ is the law of $q$ at $v$, $q_e$ is the common edge marginal, and $u_e$ is the
average of the lifted unary logarithms, viewed as constant within sectors. By affine
spanning, the equality extends to every flow. Subtracting $u_e$ at one end of each edge
leaves a linear functional vanishing on the affine hull, which by strict positivity is
defined by normalization and edge matching alone. It is therefore a sum of vertex
constants and opposite edge terms. Absorbing the constants into one slot at each vertex
gives~\eqref{eq:cost} for $w_v$, with a rational solution since the spaces and equations
are rational.

\step{The excess within a sector}
At a fixed position, choose one of the periodic sequences of positions followed by an
unmarked pair. Repeat it to a length $N$ divisible by all periods at this position and
for which the induced permutation of the cover is the identity. Apply the path test of
Section~\ref{sec:ports}, requiring equal endpoint labels and summing over the intermediate
labels. Every starting label has a returning history, obtained by following the walk in a
sample carrying that label.

Within each sector, apart from identity factors, the endpoint density is either a full
product or an invertible pure pair with matrix $K$. Among unmarked starts the latter case
occurs exactly for the chosen sequence, where $K$ is proportional to $R_C^N$; indeed, a
different periodic sequence diverges within $N$ steps. For a marked pure pair, $K$ has
finite projective order, because all its powers are available marked pairs and
\eqref{eq:stabilizer} gives only finitely many lines.

Let $P$ be the support projection of the endpoint density, and regard the normalized-slice
map $L_P$ of~\eqref{eq:normalize} as an operator on the vectorized matrix space of the
edge. It kills the off-diagonal sector blocks and projects a product sector onto the
identity line. On a pure sector with spectator $U$ it acts as $\Ad_K\otimes P_{I_U}$,
where $P_{I_U}$ projects onto the identity line of $\End(U)$. Apply the spectral character
$\eta\mapsto 2^{n\nu(\eta)}$ for $n\ge1$ and trace out the dual leg. On product and marked
sectors the resulting diagonal return $B_n$ is positive definite and independent of $n$,
since the nonzero eigenvalues there are roots of unity. On an unmarked transmission the
matrix units diagonalize $\Ad_K$, giving
\[
 (B_n)_{jj}=\frac{1}{\dim U}\sum_l 2^{nN(d_{Cj}-d_{Cl})},
 \qquad
 \lim_{n\to\infty}\frac{\log_2(B_n)_{jj}}{nN}=d_{Cj}-\mu_C .
\]
The limit is zero elsewhere. Since each $B_n$ is an available positive definite diagonal
return, the logarithmic vectors and their limit belong to $L_e$. Summing over distinct
sequences at each position and assigning half of each excess to each end of its pair
proves~\eqref{eq:cost}.

\step{From restricted moments to balance}
Let $\Omega$ be the disjoint union of the coordinate supports of the $y_v$.
For $\lambda\ge0$ define a probability law on $\Omega$ by
\[
 r_\lambda(v,i)\ \propto\ |y_v(i)|^2
             \exp\Bigl(-2\lambda\sum_{h\ni v}b_h(i_h)\Bigr).
\]
Minimize $\KL(q\Vert r_\lambda)$ over probability laws whose opposite slot marginals agree
when tested against $L_e$; here a slot marginal has total mass $q(v)$ at its vertex. The
minimizing law is positive on $\Omega$, since at any missing coordinate mixing toward the
feasible law $r_0$ has derivative $-\infty$. The multiplier equations give
$q(v,i)=|t_\lambda(v,i)|^2$, where
\[
 t_\lambda(v,i)=c_\lambda y_v(i)
      \exp\Bigl(\sum_{h\ni v}(-\lambda b_h+\epsilon_h\ell_{e(h)})(i_h)\Bigr),
 \qquad \ell_e\in L_e,\quad c_\lambda>0 .
\]
The single normalization on $\Omega$ gives a common $c_\lambda$ for all vertices. All
filters in this expression are available, so the opposite marginal matrices are diagonal
and their diagonals $u,u'$ satisfy $\log u,\log u'\in L_e$. The restricted conditions
therefore already imply
\[
 0=\langle u-u',\log u-\log u'\rangle
   =\sum_j(u_j-u'_j)(\log u_j-\log u'_j).
\]
Each summand is nonnegative and vanishes only when $u_j=u'_j$. Hence $t_\lambda$ is
balanced on every edge.

Pass to a convergent subsequence as $\lambda\to\infty$, with limit $t$ and support
$S\subseteq\Omega$. By balance and connectivity, each star has the same nonzero norm
throughout. The limit is available as a tensor, because the filters use fixed control
registers. Indeed, in a controlled realization we divide every nonzero branch by its norm,
using the inverse square root of its squared norm on support. The resulting bounded
tensors have a convergent subsequence in the closed diagram cone, with the same controls,
and we restore the common norm on the designated branch. Moreover, each colour tuple is
rescaled or deleted, so~\eqref{eq:flatstars} persists.

\step{A common choice of exponents}
We now turn this limit into exponents for edge gauges. Set $f(v,i)=\nu(y_v(i))$, and let
$A$ send a scalar and a tuple of edge vectors to
\[
           (Aa)(v,i)=a_0+\sum_{h\ni v}\epsilon_h a_{e(h)}(i_h).
\]
On $\Omega$ the entrywise ratios $t_\lambda/y$ are positive, and by~\eqref{eq:cost}
\[
 \log(t_\lambda/y)=-\lambda f+Aa_\lambda,\qquad
 (a_\lambda)_0=\log c_\lambda,\quad (a_\lambda)_e=\ell_e+\lambda g_e .
\]
These logarithms converge to finite values on $S$ and tend to $-\infty$ elsewhere.

Write $A_S$ for the restriction of $A$ to the rows in $S$. Since $A_Sa_\lambda/\lambda\to f|_S$
and $\im A_S$ is closed, $f|_S\in\im A_S$, so the bounded log ratios on $S$ also lie in
$\im A_S$. Subtract from $a_\lambda$ a bounded preimage of these ratios, using a fixed
linear right inverse on the image. For large $\lambda$ the corrected log ratios vanish on
$S$ and remain negative elsewhere. Divide the corrected parameters by $\lambda$ and write
them as $(\delta,(-k_e)_e)$, with $k_e\in\R^{I_e}$ (unrelated to the residue field $k$).
Since the resulting equalities and strict inequalities have rational data, we can take
rational parameters satisfying
\[
        f(v,i)+\sum_{h\ni v}\epsilon_h k_{e(h)}(i_h)\ \ge\ \delta ,
             \qquad\text{with equality exactly on } S .
\]
The correction need not lie in the spaces $L_e$, but it is used only to choose edge-gauge
exponents; the available tensor $t$ is still the limit of the uncorrected sequence.

Moreover, $\log(t/y)|_S\in\im A_S$, so $t$ is obtained from $y$ restricted to $S$ by
positive diagonal edge gauges and a common positive scalar. These factors can be chosen
algebraic. Indeed, balance and unit total norm are real algebraic conditions on them, and
the resulting tuple is unique: if a second such tuple is proportional to $e^Ht$ for a real
diagonal edge direction $H$, then $\log\|e^{uH}t\|^2$ has zero derivative at $u=0,1$ by
balance, and since its second derivative is four times a variance, $H$ is constant on $S$.
The normalized tuples therefore coincide, and real closed field transfer gives algebraic
factors. We rescale $t$ to remove the common scalar.

\step{Reduction and compression}
Apply the edge gauges $p^{k_e}$ and the common scalar $p^{-\delta}$ to $y$, using coherent
roots. The result $w$ is integral, with unit entries precisely on $S$. Setting the
remaining entries to zero gives $w^0$, so that $\overline{w^0}=\bar w$ and $w^0$ is gauge
equivalent to $p^{-\delta}t$. We restore unused dimensions by zeros.

By Lemma~\ref{lem:finite} the possible truncations belong to finitely many diagonal
orbits. For each orbit and colour partition admitting~\eqref{eq:flatstars}, choose an
algebraic representative satisfying it, and exclude primes at which its nonzero entries or
chosen maximal nonzero slot minors fail to be units. The diagonal factors taking this
representative to $w_v^0$ may then be chosen units: their valuations sum to zero on each
occupied entry, so cancelling each valuation by a power of $p$ preserves the tensor.
Hence the reduction stays in the prescribed local orbit. The squared norms of the
surviving colour components of $t$, normalized at each vertex, give strictly positive laws
with matching marginals by balance. Lemma~\ref{thm:blockflag} now gives semistability of
$\bar w$ ($0\notin\overline{G\bar w}$, Appendix~\ref{sec:flagalgorithm}) and preservation
of the local orbits on passing to its closed representative.

In fact $\delta=0$. If $\delta<0$, then $w$ and $p^{-\delta}x$ agree on
characteristic-zero invariants, but the latter reduces to zero, contradicting
semistability by Lemma~\ref{lem:integral}. If $\delta>0$, comparing $p^\delta w$ with $x$
in the same way contradicts $z\ne0$. Thus $z$ lies in the orbit closure of
$\overline{w^0}$. We lift the one-parameter move to this closed orbit by
Lemma~\ref{lem:integral}, followed by a lift of the residual change of basis.

Finally, the opposite supports at $z$ pair perfectly. Otherwise a nonzero direction
annihilated by the other support could be scaled away, lowering a slot rank within a
closed orbit. Since all slot ranks have survived reduction, unit minors give integral bases
for the lifted supports whose pairing is invertible over the valuation ring. Dualizing
these bases compresses the edges compatibly. The corresponding projections for $t$ are
available from its marginals, which are diagonal and scalar on each colour, so their
supports are sums of whole colour blocks. In template coordinates the compression is
therefore one of finitely many coordinate deletions, followed by invertible slot maps.
Including these deletions in the list gives the required $\tilde t$.
\end{proof}
\subsection{Recovering the local factors}\label{sec:local}

This subsection carries out the step \textsc{RecoverFactors} of \textsc{ContractMod}: from
the closed representative $z$ we compute the sectors, tensor factors, pairs and marks of the
balanced tuple $t$ of Theorem~\ref{thm:lift}. Only the local part of the edge decomposition
(Theorem~\ref{thm:ports}) is needed. Fix a position in $t$ (a slot and factor index, as in
Section~\ref{sec:ports}) and its slot label. Its normalized marginal must have full rank and
be the same in all supported blocks $t_v(\alpha)$ with that label (the nonzero projections
of $t_v$ onto sector tuples). Likewise, for any set of other
positions, the choice between independence and full sharing must be the same in all these
blocks. Marks start at all unpaired nontrivial positions and propagate through pairs. Below,
a \emph{frame} is a change of basis on each tensor factor.

\begin{theorem}[Local recovery]\label{thm:local}\resultmark{Theorem}
From $z$ alone one can recover such a decomposition, including its supported
tuples, pairs and marks. The frames lift to dual integral frames for $\tilde t$,
and the comparisons and simultaneous swaps lift to available gates for $t$.
The algorithm runs in time polynomial in the graph size and $|k|$ over
an extension of $k$ of bounded degree.
\end{theorem}
\begin{proof}
Fix one of finitely many algebraic templates $u$, acted on by a product $G$ of general
linear groups, so that frames are elements of $G$. Outside finitely many characteristics we
have the following lifting property: if $w\in Gu$ is integral and $\bar g\bar u=\bar w$,
then after a finite extension $\bar g$ lifts to a frame $g$ with $gu=w$ and both $g$ and
$g^{-1}$ integral.

We first undo an arbitrary invertible lift of $\bar g$, so that $w\equiv u$
modulo the maximal ideal. In characteristic zero the orbit is smooth and open in its
closure. For $l=\dim Gu$, choose $l$ output coordinates on which the derivative of
$g\mapsto gu$ at the identity has rank $l$. The Jacobian of the closure's defining equations
at $u$ has full column rank on the remaining coordinates, since its kernel is the tangent
space of the orbit. We require both witnessing minors to be units. Hensel's lemma first
gives a frame near the identity matching the chosen coordinates of $w$, with unused matrix
entries fixed; applied to the complementary minor, it gives uniqueness of the remaining
coordinates near $u$. As $gu$ and $w$ lie in the orbit closure, are congruent to $u$
and agree on the chosen coordinates, $gu=w$. These steps take place in the
henselization, so a finite extension suffices.

For a closed orbit the \emph{residue orbit hypothesis}, that $\bar w$ lies in the orbit of
$\bar u$, is automatic. Indeed, by elimination, outside finitely many primes the defining
equations still cut out the orbit, and the same argument keeps distinct orbits on a finite
list disjoint. In particular, tuples of Hermitian operators have closed orbits under the
simultaneous similarities induced on tensor and dual spaces: by Schur triangularization each
operator minimizes its Hilbert--Schmidt norm among its conjugates, so the tuple has a closed
orbit by Kempf--Ness~\cite{kn}.

The algorithm finds a template and a residue frame by enumeration. For an \emph{intrinsic}
output, one preserved by the template's stabilizer, lifting shows that any such frame gives
the same transported answer. All systems of equations here have bounded size and degree, so
elimination and successive univariate root choices bound the extension degrees needed to
find frames. An intrinsic output descends by Frobenius to the field containing the input and
fixed constants; thus repeated tests need no growing tower of extensions.

\step{The projector at each star}
In each relevant star orbit on the finite list of Theorem~\ref{thm:lift}, choose a
canonical representative as in Lemma~\ref{thm:canonical}. Theorem~\ref{thm:lift}
supplies the residue orbit hypothesis even when the star orbit is not closed.
Lifting a frame via~\eqref{eq:stardual} shows that the projector $B([\tilde t_v])$ is
integral and that its reduction is computable from $z_v$.

To explain what the algorithm sees, write $s=h t_v$ for a canonical representative obtained
by available positive filters $h=\bigotimes_i h_i$, and $\tilde t_v=b t_v$ with edge gauges
$b$ at $v$. Then
\[
       B([\tilde t_v])=(b h^{-1})\,\frac{ss^*}{\|s\|^2}\,(b h^{-1})^{-1}.
\]
We can thus analyze each test at $s$ via $ss^*/\|s\|^2$. By
Section~\ref{sec:ports}, $h_i$ commutes with the projections of any available comparison
whose sectors exhaust the slot, and within a sector it is a product over the factors exposed
by any available swaps. Hence $h_i^{\otimes 2}$ commutes with each of these gates, including
any new gate from the test. Transporting the gates uses only the edge gauges $b$, which are
dual at opposite ends; the two local filters on an edge need never agree.

\step{Finite lists for the tests}
A positive operator $R$ of matched form whose marginal spectra come from fixed finite lists
has only finitely many forms up to local unitaries. Indeed, in~\eqref{eq:positive} each block
mass is a partial sum of either marginal spectrum. Dividing the left block spectrum by that
mass gives the products of private eigenvalues and shared Schmidt probabilities, and in the
correct rectangular arrangement the two lists are the row and column sums. We try all
arrangements on both sides and apply the spectral and Schmidt decompositions.
A block of mass $m$ with normalized private spectra
$(a_j)$ and $(b_k)$ has nonzero eigenvalues $m a_j b_k$, since the shared state
is pure. Thus, whenever the reductions are matched across these cuts, splitting
off one position at a time bounds all subset marginal spectra from single-position spectra.

Given an integral transport of such an $R$ (its image under a similarity as above), the
frame argument recovers the comparison and the shared swap on its left support, since both
gates are intrinsic. The normalized slice algebra $\DD_X(R)$ of~\eqref{eq:slicessupport}
transforms by conjugation on $X$. Its primitive central idempotents determine the
comparison, and on each simple summand the shared swap is $\sum_{a,b}E_{ab}\otimes E_{ba}$
for any system of matrix units $E_{ab}$. We exclude primes at which any nonzero test
spectral value fails to be a unit.

\step{Refining the edges}
We start with one sector and one factor per edge. Let $P_{i,a}$ denote the current sector
projections at slot $i$, and put
\[
  P_\alpha=\bigotimes_i P_{i,\alpha_i},\qquad
  q_\alpha=\frac{\|P_\alpha s\|^2}{\|s\|^2},\qquad
  \omega_\alpha=\frac{P_\alpha}{\rank P_\alpha}.
\]
Write $\rho_{A\mid\alpha}$ for the normalized marginal on a slot or position set $A$ of the
conditional state $P_\alpha s$, omitting terms with $q_\alpha=0$. By uniqueness in
Lemma~\ref{thm:canonical}, the one-slot spectra at $s$ range over a finite list. Each sector
mass is a partial sum of such a spectrum, and Lemma~\ref{lem:classical} determines the joint
law $q$ from its support and these masses, so $q$ also ranges over a finite list.

We first test each whole slot $i$ against all labels, using
\[
               \sum_\alpha q_\alpha\,\rho_{i\mid\alpha}\otimes\omega_\alpha .
\]
By commutation with the sector projections, the left marginal is $D_i(s)$ of
\cref{sec:canonical}, and the right eigenvalues are $q_\alpha/\rank P_\alpha$. The resulting comparison refines the current one, since the right
register records the left label. Unless it splits a sector, Lemma~\ref{lem:classical} shows
that every conditional density $\rho_{i\mid\alpha}$ is the normalized restriction of
$D_i(s)$ to its sector, a full-rank product over the current factors. This excludes isolated
pairs within one slot. Summing product eigenvalues over the other factors gives finite lists
for the conditional one-position spectra, hence for all conditional reductions.

Once no slot splits, we test each position $p$ (not the characteristic) against each subset
$S$ of the others, setting $A=\{p\}\cup S$. We expose each $j\in A$ on a fresh copy of its
slot and write $\eta_{j,\alpha}$ for the normalized identity on the spectator factors there.
The test is
\[
      \sum_\alpha q_\alpha
      \left(\rho_{A\mid\alpha}\otimes\bigotimes_{j\in A}\eta_{j,\alpha}\right)
                           \otimes\omega_\alpha ,
\]
with the copy carrying $p$ on the left. The left marginal is fixed within each sector up to
the sector mass, and the right one has orthogonal label blocks, so both spectra have finite
lists. Both test types are integral wirings of the transported projector with the current
comparisons and swaps. Tracing one copy of a comparison or factor swap gives the sector or
spectator dimensions, whose inverses supply the displayed normalizations without selecting
individual labels.

On any strict central refinement we adopt the finer comparison and restart with one factor
on that edge. Otherwise, if a proper nontrivial factor is shared, we use its swap and its
product with the old swap to split the position in two, padding by trivial factors as
needed. Both decisions are visible in the residue field. In the first case the old
comparison minus the new one is a nonzero projection of bounded rank, whose trace stays
nonzero. In the second, the shared swap acts only on the target factor; together with the
old swaps and comparison it has finitely many simultaneous templates specified by
dimensions, so the frame test detects a proper split.

After either update we use the dual gates at the other end and restart the scan. The number
of sectors and then the total number of nontrivial factors increase lexicographically on the
affected edge. Both are bounded in terms of $d$, so the number of updates is linear in the
number of edges. Since the tests treat all labels simultaneously, the gates on whole slots
descend after each update.

At termination the tuple of comparisons and swaps has finitely many Hermitian templates,
specified by dimensions. A frame for that tuple gives simultaneous integral tensor
coordinates on each edge, with duals at the opposite end. Once the labels are fixed, adapted
frames differ factorwise, since the swaps determine the full matrix factors by slicing and
their automorphisms are inner.

\step{Reading the pairs}
The control argument of Section~\ref{sec:ports} gives independence or full sharing at $s$,
uniformly for each target label. These alternatives persist at $t_v$: invertible
product filters transform the support of a conditional reduction by acting on the retained
factors. In~\eqref{eq:positive} the left operators preserving the joint support form exactly
$\bigoplus_i\End(U_i)\otimes I_{V_i}$, by orthogonality of the right sectors and full
Schmidt rank of each shared pair. Its commutant is the slice algebra, so the shared
dimensions persist. Full conditional ranks and Lemma~\ref{lem:classical} give identical
normalized marginals whenever the target label agrees, and two dependent positions split off
an invertible pure pair. The algorithm reads dependence directly: on a nontrivial target
factor the final shared swap is either the identity or the full target swap, and the two
remain distinct on reduction.

After the fixed exclusions, each nonzero $q_\alpha$ is a unit equal to
$\Tr(P_\alpha B([\tilde t_v]))$ in the transported frames. Write
$B([\tilde t_v])=\tilde t_v\ell$ with covector $\ell$ (\cref{sec:canonical}). Each
$z_v$ lies in the orbit of a nonzero reduced template, so $\tilde t_v$ is \emph{primitive},
that is, has a unit entry. Hence $\ell$ is integral, and $\ell(P_\alpha\tilde t_v)=q_\alpha$
shows that every supported projection $P_\alpha\tilde t_v$ is primitive. Slicing at a unit
entry separates its tensor factors up to units. For a primitive pair matrix $X$, the
normalized slice map~\eqref{eq:normalize} is $\Ad_X$ by covariance. By the finite spectral
lists, the conditional marginal is integral with unit determinant, so $\Ad_X$ is integral.
Its matrix entries include $X_{ia}(X^{-1})_{bj}$ for every $i,a,b,j$, so choosing a unit
$X_{ia}$ shows that $X^{-1}$ is integral too.

\step{Reading the marks}
For an unpaired nontrivial position, we partition a minimal correlated subset of the other
positions into two nonempty sets. The position is independent of each set separately and
shared in full with their union, so Lemma~\ref{lem:mark} gives a mark. Every available
positive definite operator on this position is then scalar, since its vectorization has
flat full marginals. Thus the whitening in that lemma is scalar, and the local filters
preserve the mark.

To compute the line comparison $\sum_gQ_g\otimes Q_g$ of the mark
(Section~\ref{sec:stabilizer}), we vectorize the return $R$ yielding the mark in
Lemma~\ref{lem:mark}. We form the bra by reversing the matrix indices of $R$, since $R$ is
Hermitian before transport and the reversed indices transform dually. For each cut, the
finitely many unitary templates of $R$ yield finitely many Schmidt spectra for its
vectorization. Applying the same frame test to the reduction on the first two doubled
systems, namely $\End(V)$ and $\End(B)$ in the notation of the proof of
Lemma~\ref{lem:mark}, recovers the comparison. To propagate marks through a pair $X$, we
transpose to the dual space before applying the integral action $\Ad_X$, as in
Lemma~\ref{lem:mark}. A pair on marked spaces is proportional to a unitary in the original
orthonormal frames.

Finally, the line comparisons have finitely many Hermitian templates in Weyl coordinates,
and we lift their frames under conjugation on matrix space. Undoing transport, any such
frame $g$ is unitary up to scale: it conjugates finite-order Weyl generators to finite-order
elements of unitary lines, which are unitary, so $g^*g$ commutes with a matrix basis. We use
dual frames at opposite ends. The finitely many standard stabilizer lines remain distinct
outside a fixed set of primes, so we identify them by enumeration and recover the scalar
coefficients by unit pivots.

Each scan makes a bounded number of tests per star, and its gates descend to the field of
the input and fixed constants. Taking a common multiple of the possible degrees gives a
single bounded-degree extension for all factor bases, and one further such extension
suffices for all Weyl bases. Enumeration in these fields takes time polynomial in $|k|$.
\end{proof}

\subsection{Evaluating an assignment of sector labels}\label{sec:evaluate}

This subsection sets up the two passes of \textsc{ContractMod} and gives the procedure that
evaluates a single sector assignment.

We compute the closed representative $z$ by Theorem~\ref{thm:flag}. If $z=0$, the
contraction is zero by invariance. Otherwise we apply Theorem~\ref{thm:local} and work over
the resulting finite extension $K$ of $k$. Number the edges $1,\ldots,m$. For a sector
assignment $s$, let $T_\kappa(s)$ be the tensor obtained from $t$ by
projecting onto the indicated sectors and contracting edges $1,\ldots,\kappa$, and write
$\overline T_\kappa(s)$ for its counterpart at $z$. Throughout, reduction uses the
transported frames of $\tilde t$, whereas the algorithm uses only $z$ and the local data
recovered from it.

The sector comparisons make $F(s)=T_m(s)$ an available table (Section~\ref{sec:classical}).
The edge gauges cancel in this scalar, so it is integral. Our task is to compute
$\sum_s\overline F(s)$. An assignment may cease to contribute either when contracting an
edge annihilates a nonzero tensor or when summing over a label cancels nonzero entries. We
handle these in two passes:
\[
\begin{array}{rcll}
  R_0&\supseteq\ \cdots\ \supseteq&R_m=\supp\overline F
      &\qquad R_\kappa=\{s:\overline T_\kappa(s)\ne0\},\\[2pt]
  \overline F_m&\longrightarrow\ \cdots\ \longrightarrow&
        \overline F_0=\sum_s\overline F(s)
      &\qquad F_{j-1}(x)=\sum_a F_j(x,a).
\end{array}
\]
Here $x$ labels edges $1,\ldots,j-1$, $a$ labels edge $j$, and $\overline F_j$ is the
reduction of $F_j$. The first pass keeps all $m$ labels; the second starts at $F_m=F$ and
removes one label at a time, from edge $m$ downward. Neither enumerates assignments. Both
rely on two procedures: evaluating an assignment (below) and extending a label prefix to a
surviving one (\cref{sec:prefixes}).

\algorithmstep{Matrix traces and stabilizer overlaps}
We keep the local scalar factors read from $z$ (the $c_{v,\alpha}$ of
Theorem~\ref{thm:ports}). Each unmarked loop contributes the trace of a matrix product. On
the marked factors, let $\psi$ be the tensor product of the standard stabilizer states
(Lemma~\ref{lem:mark}) and $\Phi$ that of the unnormalized evaluation pairs
$\sum_x\ket{x,x}$ performing the contractions. To compute $\langle\Phi\mid\psi\rangle$, we
project $\psi$ onto the common $+1$ eigenspace of the stabilizer generators of $\Phi$, one
generator at a time. This space is the line spanned by $\Phi$, whose amplitude at zero is
one, so multiplying the final amplitude at zero by $\|\Phi\|^2$ gives the desired
contraction.

We follow the stabilizer measurement rule and amplitude description over finite abelian
groups~\cite[Theorems~5 and~8]{bv}, keeping track of the overall scalar. Let $S$ be the Weyl
stabilizer of the current vector $\xi$, the group of Weyl lines fixing the line of $\xi$ (as
in the proof of Lemma~\ref{lem:mark}). Its order is the total Hilbert space dimension $N$.
For the next generator $U$, let $S_U$ be its centralizer in $S$ and put $c=[S:S_U]$. The
commutation phases with $U$ form a group of order $c$, so $U^c$ commutes with $S$. Since the
commutator pairing on the $N^2$ Weyl lines is nondegenerate, the $N$ lines of $S$ are their
own orthogonal complement, so $U^c$ is a scalar times an element of $S$ (which fixes
$\xi$). If the scalar differs from one, the projection vanishes. Otherwise the update is
\[
           \xi'=\frac1c\sum_{a=0}^{c-1}U^a\xi,\qquad S'=\langle S_U,U\rangle .
\]
The translates $U^a\xi$ are mutually orthogonal, having distinct characters under $S$. The
new stabilizer has order $N$, because $c$ is the least positive exponent with $U^c\in S_U$.

It suffices to keep generators and one nonzero amplitude. A Weyl operator acts as
$\ket{x}\mapsto\omega\chi(x)\ket{x+a}$ for a phase $\omega$, a character $\chi$ and a shift
$a$. If $B$ is the shift subgroup of $S$, its zero-shift elements supply all $N/|B|$
characters annihilating $B$. Their eigenvalue equations determine a single coset of $B$ as
the support, and translations determine all amplitude ratios there. We solve for a point of
the new coset and compute its amplitude by averaging the translates of the old state. These
computations use Smith normal form on shift and character labels. In particular, to find the
scalar we express the line of $U^c$ in the generator lines of $S$ and multiply their
representatives with phases. The kernel of the commutation character with $U$ gives
generators of $S_U$. Each $U$ has bounded order.

Over $\C$, each successful projection divides the squared norm by $c$, and all amplitudes on
a coset have the same modulus. For standard inputs, the squared modulus of each
\emph{pivot}, the stored nonzero amplitude, is therefore a unit. The pivot and its conjugate
are both integral, hence units. The computation in $K$ uses the reductions of the fixed
phase tables and standard states. To test whether an open marked tensor vanishes, we set
aside the local scalars and contract it against the prescribed conjugate tensors (the
conjugate standard states, fixed in \cref{sec:modular-proof}). The resulting squared norm is
a closed marked contraction of standard states, hence zero or a unit by \cref{sec:bridge}.

\subsection{Extending prefixes and finding classes}\label{sec:prefixes}\label{sec:unknown-maltsev}

Both passes handle sets of sector assignments far too large to list. Here we implement the
data structure $R$ of Section~\ref{sec:overview-sum}, which stores such a set implicitly and
extends label prefixes to members at small total cost.

Call the set of unit entries of an integral table (those nonzero on reduction) its
\emph{residual support}. The common Mal'tsev operations of Lemma~\ref{lem:classical} can
also be chosen to preserve residual supports of integral available tables. Indeed, on
nonzero entries $a$ apply the character $a\mapsto u^{\nu(a)}$ for $u>0$, with $\nu$ the
valuation of \cref{sec:bridge}, leaving zero fixed. As $u\downarrow0$ this gives the
indicator of residual support. The rectangle argument in the lemma still applies to any
finite network of these indicators, since rows overlapping in the limit overlap for all
sufficiently small $u$, so their two-by-two minors vanish in the limit. We fix such
operations (extended to appended class names as below) and call a set or relation on
tuples \emph{preserved} if applying them coordinatewise maps it into itself.

Consider a relation of length $n$ on bounded alphabets, preserved coordinatewise by Mal'tsev
operations $\mu_1,\ldots,\mu_n$, and suppose a routine can extend a given prefix to a member
or report failure. We show how to answer any sequence of prefix queries with polynomial work
per query and only $O(n+1)$ calls to the routine \emph{in total}. This bound lets us compose
polynomially many stages.

We use the fork witnesses of Bulatov and Dalmau~\cite{bd}; the difficulty is that the
preserving operations $\mu_i$ are unknown. For each alphabet $A$ let $Q$ be the set of all
operations on $A$ satisfying $q(a,b,b)=q(b,b,a)=a$. Lift $a\in A$ to the constant vector
$\hat a\in A^Q$. This enlarged alphabet still has bounded size and supports the computable
operation
\[
           M_A(u,v,w)_q=q(u_q,v_q,w_q) \qquad(q\in Q).
\]
Call a lifted tuple \emph{safe} if reading each position $i$ at the true index $\mu_i\in Q$
gives a member of the relation. Constant lifts of members are safe, and applying the $M_A$
coordinatewise, an operation we denote by $\mathcal M$, preserves safety.

We first ask once for a member, stopping if the relation is empty, and start each query with
its lift $x$. Suppose that $x$ matches the query before position $i$ and that we want to set
$x_i$ to $\hat a$. A pair of safe tuples $u,v$ with
\[
             u_{<i}=v_{<i},\qquad (u_i,v_i)=(x_i,\hat a)
\]
witnesses this \emph{fork}, and we replace $x$ by $\mathcal M(x,u,v)$; the two Mal'tsev
identities preserve the matched prefix and set the desired letter. If no witness of the fork
is known, we ask the routine for the requested prefix \emph{only through position $i$}. A
successful answer $y$ supplies the witnesses $x,\hat y$. Failure rules out this fork at
every prefix, since any witnesses could have been used on $x$ and read at the true indices.
We cache either outcome under $(i,x_i,\hat a)$; there are boundedly many such keys per
position, even for nonconstant $x_i$. After matching the prefix, we complete the tuple
greedily by trying letters, and safety guarantees a choice at each position. The final tuple
is a constant lift, which yields the answer without knowing any $\mu_i$.

\algorithmstep{Retaining classes}
We start with all assignments. At each stage we classify the current tuples into boundedly
many classes, append the class name as a coordinate and retain a union of classes. We
require that both the same-class relation and the retained set be preserved. The first
condition induces a well-defined Mal'tsev operation on names, by applying the old operations
to representatives. The second ensures that the extended tuples, called \emph{histories}
(not those of Section~\ref{sec:ports}), are again preserved. We keep the original labels
first in every history.

To find all attainable names below a prefix, we search the tree of old histories using its
prefix cache. At any fixed depth, the sets of names below two nodes are equal or disjoint.
Indeed, the projection of the history--name graph onto the prefix and name is preserved, so
the Mal'tsev identities complete any three corners of a rectangle. For each feasible child
we classify one extension; we skip the child if its name occurred in a fully searched
sibling, and otherwise search it recursively. The nodes entered at each depth have disjoint
name sets, so their number is bounded. We run this search first at the root to assign names
by representatives. It then supplies an extension routine for the new histories, choosing a
retained name and respecting any prescribed final name.

Each stage has its own cache. Each direct extension uses polynomial work and polynomially
many calls to the preceding cache, provided comparison and retention obey the same bounds.
The total number of direct extensions at each stage is linear in its history length, so
summing over stages gives a polynomial bound.

\subsection{Contracting the edges in the forward pass}\label{sec:forward}

The forward pass computes the chain $R_0\supseteq\cdots\supseteq R_m$ of \cref{sec:evaluate}
as successive stages of the scheme of \cref{sec:prefixes}. We construct $R_0$ by imposing
the supported label tuples one vertex at a time, using the incident label tuple as the class
name. We first prove that every $R_\kappa$ is preserved and then give the classification
for passing from $R_\kappa$ to $R_{\kappa+1}$.

The condition $T_\kappa(s)\ne0$ is preserved because its squared norm is available. A
further loss under reduction can occur only on an unmarked loop, since the local scalar
factors are units, the open chains are invertible, and the marked part survives by the norm
test of \cref{sec:evaluate}. An invertible matrix product, however, can have trace zero in
$K$.

We work on $R_0$ and extend the tables below by zero elsewhere, using the available local
support indicators. Fix a possible cycle that uses only the first $\kappa$ edges and repeats
no factor position. We cut one join and compose two-position densities as in
Section~\ref{sec:ports}, using a fresh star at each visit and imposing the labels of the
common assignment $s$. If transmission is interrupted, the endpoint support projector is the
identity. If every step transmits, we obtain a whole loop, possibly marked, and the
projector is onto the line of its product matrix $V$ in vectorized form. We suppress
identity spectators.

Take $b$ divisible by every $|\GL_j(K)|$ ($1\le j\le d$). Close $b$ copies of this projector
at equal labels by a single $b$-cycle on the bra. On the ket, compare separate closures with
a single $b$-cycle, using the simultaneous swaps and identical spectator wirings. On a
transmitting branch the ratio of the two tables in characteristic zero is
\[
          \frac{(\Tr V)^b\,\Tr(V^b)^*}{|\Tr(V^b)|^2}
                   =\frac{(\Tr V)^b}{\Tr(V^b)} ,
\]
where the common normalization of the line projectors cancels. The ratio is unchanged by
similarity and rescaling. In the primitive coordinates at $\tilde t$ the product is
invertible modulo the place, so $V^b$ reduces to the identity and $\Tr(V^b)$ is a unit for
$p>d$. On an interrupted branch with endpoint dimension $j$ the ratio is $j^{1-b}$, again a
unit. Thus division on support gives an available integral table whose residual support
excludes precisely the transmitting loops with vanishing residual trace. Intersecting these
supports with $T_\kappa(s)\ne0$ shows that $R_\kappa$ is preserved. The algorithm neither
enumerates possible cycles nor constructs the $b$ copies; on a given assignment it follows
the actual chains and computes their traces in $K$.

\algorithmstep{Closing the next edge}
Let $A$ consist of the two slots of edge $\kappa+1$ and put
$\rho_s=\Tr_{\ne A}(T_\kappa(s)T_\kappa(s)^*)$. We apply Lemma~\ref{lem:classical} to the
entire available family before restricting to $R_\kappa$. Its nonzero supports coincide or
are orthogonal, so classifying $s\in R_\kappa$ by this support gives at most $d^2$ classes.
The same-class relation is preserved, being the support of $\Tr(\rho_s\rho_{s'})$ restricted
to $R_\kappa^2$.

We compare these characteristic-zero supports using the residue data. First we compare the
edge label. Within a label, an unmarked chain with both endpoints in $A$ gives a pure
two-position marginal, whereas endpoints from different unmarked chains have a product
marginal of full rank. We therefore compare the internal pairings and their matrix lines,
ignoring trivial factors. Distinct lines $X,Y$ at the same endpoints stay distinct. Indeed,
their normalized left marginals coincide by full rank and Lemma~\ref{lem:classical}.
Whitening that marginal gives two unitaries up to scale, orthogonal by the same lemma
applied to the whitened line projectors. Hence $\Tr(XY^{-1})=0$. This equality survives the
common frame changes and separate rescalings, whereas proportional invertible reductions
would give nonzero trace for $p>d$.

Once the unmarked data agree, we test the marked supports for nonzero overlap. Let $P,Q$ be
the unnormalized reductions of the two standard marked networks, omitting local scalar
factors. Their overlap $\Tr(PQ)=\bra{I}(P\otimes Q^{\mathsf T})\ket{I}$ is a closed
stabilizer contraction, hence zero or a unit by \cref{sec:bridge}. The marked support
determines whether projection onto the evaluation pair vanishes. The internal unmarked
chains determine the traces of newly closed loops up to units, and any remaining open chain
stays invertible. Thus $R_{\kappa+1}$ retains whole classes, and we test retention on a
representative. At the last edge we obtain $R_m=\supp\overline F$.

\subsection{Summing the rows in the backward pass}\label{sec:backward}

The backward pass computes $\overline F_m\to\cdots\to\overline F_0$ of \cref{sec:evaluate},
summing out one label at a time. Following Cai and Chen~\cite{cc}, we group the rows of
$F_j$ up to proportionality. These tables are integral and available. In characteristic
zero, nonzero rows are proportional or orthogonal by Lemma~\ref{lem:classical}, giving at
most $d$ classes with the Gram-matrix support as same-class relation. We claim that two
surviving rows are proportional over $K$ exactly when they were proportional in
characteristic zero.

Proportional survivors have unit ratio, and disjoint supports stay disjoint. Consider
overlapping nonproportional rows $u,v$. By the rectangle property of $|F_j|^2$ they have the
same support. Regard $v$ as a diagonal return in a controlled branch of $\CC^\#$
(Section~\ref{sec:classical}). For $h>0$, the spectral character $z\mapsto h^{\nu(z)}/|z|$ on
the group generated by its nonzero entries gives the weights $w_a=h^{\nu(v_a)}/|v_a|$ on
this support. Multiplying column $a$ by $w_a$ preserves nonproportionality, so
Lemma~\ref{lem:classical} gives
\[
         0=\sum_a w_a^2u_a v_a^*
           =\sum_a h^{2\nu(v_a)}u_a/v_a .
\]
Letting $h\downarrow0$ gives $\sum_{\nu(v_a)=0}u_a/v_a=0$. If the reduced rows were
proportional, this sum would reduce to a nonzero scalar times the number of surviving
columns, which is impossible for $p>d$. This proves the claim.

For $j=m,\ldots,1$ we append the name of the row of $\overline F_j$ at the first $j-1$
labels. We represent each of the at most $d$ names by its row $v_j$, normalized at the first
nonzero entry, and retain the classes with nonzero row sum. The first $j-1$ labels now range
over $\supp\overline F_{j-1}$. These supports are preserved by the residual support
argument of \cref{sec:prefixes}, and the claim gives preservation of the same-class
relation.

To compute a row at $x$, we ask the preceding cache to extend $(x,b)$ for each letter $b$.
Failure gives a zero entry. Otherwise the returned history supplies a full assignment $y$
and its previously stored rows $v_l$ for $l>j$. Their normalizations cancel, giving
\[
       \overline F_j(y_{\le j})=\overline F(y)
                \prod_{l=j+1}^m\frac{\sum_a v_l(a)}{v_l(y_l)} ,
\]
where $\overline F(y)$ is computed as in \cref{sec:evaluate}. Indeed, the factor at $l$ is
$\overline F_{l-1}(y_{<l})/\overline F_l(y_{\le l})$, with nonzero denominator by
construction. Applying the same formula at $j=0$ to an extension of the empty prefix, and
returning zero if none exists, gives the contraction in polynomial time.

\subsection{Uniformity and excluded primes}\label{sec:modular-proof}

It remains to assemble the components and to check that the constants and excluded primes
used above depend only on $d$ and $r$.

\begin{proof}[Proof of Proposition~\ref{prop:uniform}]
We multiply the values obtained in \cref{sec:backward} over connected components with edges,
and include the scalar at each isolated vertex. Invariance under edge gauges and orbit
limits puts the result in the input field.

To choose the constants uniformly, for fixed $d,r$ we enumerate the templates of
Lemma~\ref{lem:finite}, their coordinate truncations, colour partitions (\cref{sec:bridge})
and compressions. In each diagonal orbit we seek a representative
satisfying~\eqref{eq:flatstars}, and in each local orbit a full-support representative
satisfying~\eqref{eq:starbalance} with matched two-slot reductions. Elimination over real
closed fields gives algebraic choices whenever these exist. For the orbit tests of
\cref{sec:local} we compute defining ideals by elimination and choose the indicated Jacobian
minors. The orbit conditions and the bounded flag patterns of Lemma~\ref{thm:blockflag} are
constructible. Elimination over algebraically closed fields therefore gives effective prime
exclusions, by keeping nonzero constants in the elimination steps invertible.

We put all constants, including spectral lists, standard Weyl stabilizer states and their
conjugates, in a Galois number field $\Q(\eta)$ with $\eta$ integral. We choose $M$
divisible by all excluded primes, including all primes up to $d$ and the small primes in the
dimension and order bounds, and enlarge $M$ to put all constants and required inverses in
$\Z[1/M,\eta]$.

We reduce $\eta$ to any root of its minimal polynomial in a bounded extension of the input
field. For a promised lift $x$ (an integral instance of a passing family reducing to the
input, Section~\ref{sec:algorithm}) at a place $\tau$ of $\overline{\Q}$, the minimal
polynomial splits linearly over $\Q(\eta)$. Reducing this factorization shows that the
chosen root equals $\tau(\sigma\eta)$ for some automorphism $\sigma$ of $\overline{\Q}$. We
then use the lift $\sigma^{-1}x$ at the place $\tau\circ\sigma$. This realizes the chosen
constants and gives the same input residues. The new family passes by the integer
identities~\eqref{eq:poly}, so the structural proof applies afresh. In particular, we never
need $\sigma$ to commute with complex conjugation.
\end{proof}

\subsection{Reconstruction and specialization}\label{sec:exact-proof}

Finally we pass from residues to exact values and prove Theorem~\ref{thm:complex}. We
specify the exact output for complex weights as in \cite[Section~6.1]{plgh}. Fix a
presentation $\Q(X)(\theta)$ of the field generated by the weights, with finite
transcendence basis $X$ and primitive element $\theta$. Scale $\theta$ so that its minimal
polynomial $f(X,Y)\in\Z[X,Y]$ is monic of degree $e$ in $Y$, and fix $0\ne c\in\Z[X]$
clearing weight denominators in the power basis $1,\theta,\ldots,\theta^{e-1}$. For an
$n$-vertex instance we output, in binary, the dense coefficient list of the unique
polynomial $P$ satisfying
\[
           c(X)^n Z(H)=P(X,\theta),\qquad
           P\in\Z[X,Y],\qquad \deg_Y P<e .
\]
The presentation and the expressions for the weights are fixed data.

\begin{proof}[Proof of Theorem~\ref{thm:complex}]
Put $L=c\operatorname{disc}_Y f$, where $\operatorname{disc}_Y f$ is the $Y$-discriminant of
$f$. Reduction modulo the monic $f$ expresses each gadget identity in the power basis, so a
vanishing identity persists under every specialization with $c\ne0$. Conversely, for a
violation we clear a power of $c$ from $p_d(T)$ and, by Zariski density, choose an integer
point $a$ at which $L$ and one nonzero power-basis coefficient remain nonzero. The resulting
polynomial of degree less than $e$ is nonzero at some root $\beta$ of $f(a,Y)$, since the
$e$ roots are distinct. By Corollary~\ref{cor:finitecuts} the specialized algebraic problem
is $\hard$-hard, and its answers follow from the exact oracle by evaluating
$P(a,\beta)/c(a)^n$. The same argument in the weight field of $T$ gives hardness on its
two-loop covers.

For a passing family we reconstruct $LP$ by interpolation. The factor $L$ lets us include
grid points where the specialization is undefined or inseparable. Multiplication by a
cleared weight in the power basis adds at most a constant to the degree and multiplies the
absolute-coefficient sum by at most a constant. Summing over $d^{O(n)}$ assignments
therefore gives degree and coefficient bit bounds $O(n+1)$ for $LP$. For variable lists over
a fixed number field, we use a fixed primitive element of the ambient field even if a list
generates a proper subfield. Then $X=\varnothing$, $f$ is fixed, and we take the product of
input denominators as $c$. The same estimate gives polynomial bit bounds in the input
length.

Take a prime $p\nmid M$, with $M$ as in Proposition~\ref{prop:uniform}, larger than the
degree bound, and use a grid over $\F_p$ with one more point per coordinate of $X$ than this
bound. Where $L$ vanishes the required product is zero. Otherwise we lift the point to an
integer tuple $a$. The algebraic roots of $f(a,Y)$ are integral and reduce to the $e$
distinct residual roots. Since $c(a)$ is a unit, each root gives a promised instance of
Proposition~\ref{prop:uniform}. We evaluate at every root, multiply by $L(a)c(a)^n$, and
interpolate in $Y$ to obtain the grid values of $LP$.

Since $|X|$ and $e$ are fixed, the grid has polynomial size and a bounded field extension
contains the roots. We interpolate in $X$, using a single point in the number field case. By
Chebyshev's bound, polynomially many primes of polynomial size have a product exceeding
twice the coefficient bound. We recover the signed coefficients by Chinese remaindering and
divide exactly by $L$.
\end{proof}
\section{Auxiliary results for exact evaluation}\label{sec:appendix}

This appendix proves the results on closed orbits used in Appendix~\ref{sec:evalproofs}.
The algorithm of Section~\ref{sec:algorithm} takes a limit of compatible changes of basis
on the edges. Section~\ref{sec:flagalgorithm} computes such a limit over a finite field,
and Section~\ref{sec:blockflag} gives conditions under which it preserves the orbit of
each vertex tensor under \emph{independent} changes of basis on its slots.

\subsection{Closed representatives over finite fields}\label{sec:flagalgorithm}

We reach the closed orbit by a sequence of one-parameter limits, each found by linear
programming. Consider a graph with
vertices $V$, edges $E$ and edge spaces $V_e$, let $X$ be the space of tuples
$x=(x_v)_{v\in V}$ of stars (vertex tensors, Section~\ref{sec:ports}), and let
$G=\prod_e\GL(V_e)$ be the group of edge gauges. As in Section~\ref{sec:ordinary}, $g\in G$
acts by $g_e$ on the \emph{primal} slot of $e$ (carrying $V_e$) and by $g_e^{-\mathsf T}$ on
its \emph{dual} slot. We work first over $k=\F_q$, taking orbits and their closures over the
algebraic closure. A tuple $x$ is \emph{semistable} if $0\notin\overline{Gx}$, and a
\emph{closed representative} of $x$ is a point of the closed orbit in $\overline{Gx}$. Let
$d,r$ bound the edge dimensions and vertex arities, respectively. We specify a
one-parameter subgroup $\lambda$ of $G$ by edge-space bases and integer weights in binary,
with $\lambda(t)$ acting by $t^a$ on each weight-$a$ basis vector.

\begin{theorem}[Closed representatives]\label{thm:flag}\resultmark{Theorem}
Given $x\in X(k)$, one can deterministically compute a $k$-defined one-parameter
subgroup $\lambda$ and a limit $z=\lim_{t\to0}\lambda(t)x$ with closed orbit.
The running time is \mbox{$(1+|V|+|E|)^{O(1)}q^{O(rd^2)}$}.
\end{theorem}

Such limits are described by weighted flags. On a space $W$, a \emph{weighted flag}
assigns real weights $a_i$ to a basis $(u_i)$ but retains only the filtration
$s\mapsto\Span\{u_i:a_i\ge s\}$. Such a basis is \emph{adapted} to the flag, and choosing
one gives a \emph{splitting} of the flag. On a dual slot we use the dual basis with weights
$-a_i$. In adapted bases, the \emph{total weight} of a tensor coordinate is the sum of its
basis-vector weights over all slots, and a tuple of edge flags is \emph{feasible} if every
nonzero coordinate has nonnegative total weight. For integral weights, the subgroup acting
by $t^{a_i}$ on $u_i$ has a limit on the tuple as $t\to0$ precisely under this condition,
and the limit keeps just the weight-zero coordinates. By the next lemma only the flags
matter; it also gives the stopping criterion.

\begin{lemma}[Compatible splittings]\label{lem:flagboundary}\resultmark{Lemma}
Changing splittings preserves feasibility and, for integral weights, the orbit
of the limit. If a split torus $T$ fixes $z\in X(k)$ and $Gz$ is not closed, then
some $k$-defined one-parameter subgroup of the centralizer $C_G(T)$ takes $z$ to the
orbit boundary $\overline{Gz}\setminus Gz$.
\end{lemma}
\begin{proof}
A change $b$ of adapted basis and its inverse can only raise weights, so the minimum
occupied weight is intrinsic. For integral weights, the subgroup in the new basis is
$b\lambda(t)b^{-1}$, whose effect differs from that of $\lambda(t)$ by the left factor
$b\lambda(t)b^{-1}\lambda(t)^{-1}$. The limit of this factor is invertible, since the
diagonal blocks of $b^{-1}$ on equal weights survive conjugation.

For the second assertion, we apply Kempf's theorem \cite[Theorems~1.4 and~3.4]{kempf}
with target $\overline{Gz}\setminus Gz$ and the Euclidean norm on weights. The optimal
subgroups are conjugate under their common parabolic subgroup (the stabilizer of their
weighted flags), so the flags are unique. Since Frobenius and $T$ preserve optimality, the
flags are $k$-defined and $T$-invariant. We split them over $k$ within the $T$-weight
spaces and apply the first assertion.
\end{proof}

\begin{proof}[Proof of Theorem~\ref{thm:flag}]
We maintain a decomposition of each edge space into \emph{blocks}, starting with one
block per edge. At each iteration we seek feasible flags within the current blocks that
split a block or erase a nonzero coordinate. Once bases are fixed, this is a system of
linear inequalities; the difficulty is that independently chosen bases at neighbouring
vertices may prescribe incompatible flags on their common edge. We enforce compatibility
by matching averages of flags.

\step{Averaging flags}
Any two flags $F,H$ admit a common adapted basis: for their increasing chains $U_i,W_j$,
successively complement $(U_{i-1}\cap W_j)+(U_i\cap W_{j-1})$ in $U_i\cap W_j$.
Since the intersection dimensions determine the multiplicity of each weight pair, the
Euclidean pairing $\langle F,H\rangle=\sum_i a_i b_i$ and distance
$D(F,H)=(\sum_i(a_i-b_i)^2)^{1/2}$, computed in a common adapted basis with weights $a_i$
in $F$ and $b_i$ in $H$, are well defined. For tuples we sum pairings and squared
distances over blocks.

Let $[U]$ be the flag with weight one on $U\subseteq W$ and zero on $W/U$. If $F$ has
weights $a_1\ge\cdots\ge a_m$ on an adapted basis $u_1,\ldots,u_m$ and
$U_i=\Span\{u_1,\ldots,u_i\}$, then
\[
 \langle F,H\rangle=a_m\langle[W],H\rangle+
     \sum_{i<m}(a_i-a_{i+1})\langle[U_i],H\rangle .
\]
In a common basis, $\langle[U],H\rangle$ is the least $H$-weight of the exterior line
$\bigwedge^{\dim U}U$; in any fixed basis for $H$, it is therefore the minimum weight sum
over nonzero Pl\"ucker coordinates. Since the $[W]$ term is linear, the pairing is concave
in the weights of $H$. Expanding $H$ instead shows that it is linear on each
\emph{chamber} (an ordered basis carrying weakly decreasing weights). For the straight
segment $H_s$ ($0\le s\le1$) joining $H_0,H_1$ in a fixed basis, expanding the squared norm
gives
\[
 D(F,H_s)^2\le (1-s)D(F,H_0)^2+sD(F,H_1)^2-s(1-s)D(H_0,H_1)^2 .
\]

A finite sample of flag tuples has a unique \emph{barycentre} $B$ minimizing
$\EE D(F,B)^2$, where $\EE$ averages over the sample. Existence follows from coercivity
in each of the finitely many bases over $k$, and uniqueness by joining two minimizers in
a common basis. The minimization separates by block, and on each block, by the displayed
expansion, the averages $\EE\langle[U],F\rangle$ over all subspaces $U$ determine the
objective up to an additive constant.

The barycentre of feasible tuples is feasible. Indeed, choose a feasible $P$ nearest to
$B$; it exists because, in each of the finitely many bases over $k$, the feasible weights
form a closed polyhedral cone. In a common basis the segment from $P$ to each sample $F$
stays feasible by linearity, so applying the distance inequality along this segment and
letting $s\downarrow0$ gives
\[
 D(B,F)^2\ge D(B,P)^2+D(P,F)^2 .
\]
Averaging over $F$ forces $B=P$. The same argument for samples in a single prescribed
chamber shows that their barycentre is the ordinary Euclidean average there.

\step{The linear program}
A chamber at $v$ specifies ordered bases on all incident blocks, using one basis
and its dual at a loop. In this proof only, a \emph{witness} is a vertex together with a
chamber at it; we try each witness in turn, prescribing its chamber and requiring
\[
 \sum_{\text{incident blocks}}(a_{\max}-a_{\min})
   +\sum_{\text{nonzero coordinates at }v}\text{total weight}\ \ge 1 ,
\]
where $a_{\max},a_{\min}$ are the largest and smallest weights on the block.
All summands are nonnegative, and a strict split or erasure somewhere suffices to
meet this bound after rescaling.

For each allowed chamber $C$ at each vertex $v$ (only the prescribed one at the witness),
we introduce a weight tuple $F_{v,C}$ feasible there. For every block $W$ of an edge
$e=vw$ and every subspace $U\subseteq W$, we impose the linear equation
\[
 \sum_C\langle[U],F_{v,C}|_W\rangle
  =\sum_C\langle[U],F_{w,C}|_W\rangle ,
\]
using primal flags at both ends. Compatible flags give a solution using one chamber per
vertex and zeros elsewhere. Conversely, given a solution, we pad the lists $(F_{v,C})_C$
with zero tuples to a common length. Their barycentres then agree on each edge by the
matched averages and remain locally feasible. In each prescribed chamber the average is
the chosen tuple divided by the list length, so the witness sum stays positive and can be
rescaled to one.

We can now prescribe chambers at the remaining vertices one at a time, trying
each choice until feasibility persists. With one chamber at every vertex, a rational
solution of the program gives compatible flags directly. We clear denominators,
choose common splittings, take the limit and split blocks by equal weights.

\step{Termination and cost}
The subgroups used so far generate a split torus fixing the current tuple.
Its joint weight spaces are the current blocks, so its centralizer is the product
of their general linear groups. A subgroup of this centralizer taking the tuple
to the boundary would split a block or erase a coordinate. Thus, when the search
fails, Lemma~\ref{lem:flagboundary} implies that the orbit is closed.

There are at most $d|E|$ strict refinements. The sum of dimensions of the occupied
tensor summands indexed by slot blocks never increases and drops at every step
without refinement, which gives at most $d^r|V|$ further steps. A vertex has at most
$q^{rd^2}$ basis choices and a block has $q^{O(d^2)}$ subspaces, so enumeration
and rational linear programming fit the stated time bound.

All successive subgroups are diagonal in the final bases. Let $W$ be the largest absolute total coordinate weight at any step. We
combine the weight lists chronologically as digits, most significant first, in radix
$2W+2$. The first nonzero total weight of any original occupied coordinate is positive,
since the coordinate is still present at that step and the flags there are feasible; as
the radix exceeds $W+1$, this digit dominates the remaining ones. This gives the same limit
in one step, with polynomially many bits in the size of
the computation.
\end{proof}

\subsection{Preservation of local orbits}\label{sec:blockflag}

A limit of edge gauges need not preserve the local orbits of the stars
(\cref{sec:bridge}); it can lower the rank of a vertex tensor across a cut. For the templates in Theorem~\ref{thm:lift}, a one-slot marginal calculation rules
this out. Assume there is at least one vertex. Give the two slots of each edge dual block
decompositions of dimensions $n_a$, with projection $P_{h,a}$ onto block $a$ at slot $h$. Fix a finite list of algebraic star templates. At each vertex $v$, a template
specifies a nonempty set $S_v$ of block tuples $\alpha=(\alpha_h)_{h\ni v}$, indexed by
the slots $h$ at $v$, and a nonzero tensor $s_{v,\alpha}$ on each $\alpha\in S_v$ such
that, in complex orthonormal bases,
\begin{equation}\label{eq:flatstars}
 \Tr_{\ne h}(s_{v,\alpha}s_{v,\beta}^*)=
 \delta_{\alpha\beta}\|s_{v,\alpha}\|^2 P_{h,\alpha_h}/n_{\alpha_h}
\end{equation}
for every slot $h$ at $v$, where $\Tr_{\ne h}$ traces out the other slots
(Section~\ref{sec:ordinary}). Thus every superposition has scalar one-slot marginals on
each block. Over $\overline{\F}_p$, let $x_v$ be obtained from
$\sum_{\alpha\in S_v}c_{v,\alpha}\bar s_{v,\alpha}$, where all $c_{v,\alpha}\ne0$ and the
bar denotes reduction (\cref{sec:bridge}), by independent invertible block-preserving
slot maps.

\begin{lemma}[Preservation of local orbits]\label{thm:blockflag}\resultmark{Lemma}
Suppose the $S_v$ admit strictly positive probability laws $r_v$ with matching
edge marginals, that is, inducing the same law on the blocks at the two slots of
each edge. For $p$ sufficiently large in terms of the templates, $x$ is
semistable and every one-parameter limit of $x$ preserves each star's
local orbit. So does every closed representative in $\overline{Gx}$.
\end{lemma}
\begin{proof}
Fix a feasible integral flag tuple. We realize the stars separately over $\C$ and split
the flags orthogonally, so that the weights become observables. Feasibility makes each
star's expected total weight nonnegative. The key is to choose local inner products so
that the two contributions from every edge cancel, which forces each star to be supported
at weight zero.

\step{Transferring the local data}
On each edge we choose an adapted basis with weights $a_1\ge\cdots\ge a_m$ and its dual
with weights $-a_j$, and pull both back through the given slot maps. For the resulting
primal vectors $u_j$ and dual vectors $f_j$, put
\[
 U_i^+=\Span\{u_1,\ldots,u_i\},\qquad U_i^-=\bigcap_{j>i}\ker f_j .
\]
Before pullback these spaces coincide; afterwards they differ by a block-preserving map.
Their exterior lines therefore have the same \emph{block multidegrees}, the vectors
counting rows from each block in a nonzero Pl\"ucker coordinate, since each multidegree
indexes a summand of the exterior power invariant under block-preserving maps.

Let $z_v$ be the coordinates of the template sum in the pulled-back bases, and $z_v^0$
its weight-zero part. At each star we choose complex coefficients and bases preserving the
multidegrees, the nonvanishing of coefficients, the support of $z_v$ and the truth value of
\[
        z_v^0\in\Big(\prod_{h\ni v}\GL(V_h)\Big) z_v ,
\]
where $V_h$ is the space at slot $h$. These requirements are constructible over the field
of the templates; even the orbit test needs only the signs of total coordinate weights and
quantification over invertible slot matrices. Since there are finitely many patterns per
template, elimination over algebraically closed fields transfers realizability outside
finitely many characteristics, uniformly in the graph. We keep the same symbols for the
complex data; the edge bases may now fail to be dual, but the common multidegrees suffice.

\step{Matching states and observables}
At each slot $h$, we scale the tensor and basis together by
$D(\ell_h)=\bigoplus_a e^{\ell_{h,a}/2}I_{n_a}$, leaving the tensor coordinates
unchanged. Write $p_h=(p_{h,a})_a$ for the block probabilities of the normalized scaled
star at $h$; by \eqref{eq:flatstars} its marginal is $\rho_h=\sum_a(p_{h,a}/n_a)P_{h,a}$.
Let $A_h$ be the weight operator of the orthogonal splitting of the scaled flag (acting by
each weight on its summand), and put $w_{h,a}=\Tr(P_{h,a}A_h)$. Since
$\Tr(\rho_h A_h)=\sum_a p_{h,a}w_{h,a}/n_a$, it suffices to obtain on each edge
\[
                 p_+=p_-,\qquad w_+=-w_- ,
\]
with subscripts $\pm$ for its primal and dual slots. On each edge we write
$\ell_\pm=\delta\pm t$, suppressing the edge index.

We use a simple fact about $\log\sum_{b\in B} C_b e^{b\cdot u}$ with finite $B$ and
$C_b>0$. Its gradient and Hessian are the mean and covariance of $b$ under the normalized
summands. If some strictly positive distribution on $B$ has mean zero, the function has a
unique minimizer on $\Span B$, continuous in the coefficients: the Hessian is positive
definite there, and $\max_b b\cdot u$ is uniformly positive on its unit sphere, giving
locally uniform coercivity. In dimension zero the minimizer is zero.

For fixed $\delta$, we minimize over $t$ the sum of log squared star norms
\[
 \sum_v\log\sum_{\alpha\in S_v}|c_{v,\alpha}|^2\|s_{v,\alpha}\|^2
               \exp\Big(\sum_{h\ni v}\ell_{h,\alpha_h}\Big).
\]
Multiplying out the product of the inner sums gives exponents in $t$ equal to differences
of endpoint block indicators. Choosing block tuples independently with laws $r_v$ gives
these exponents a strictly positive mean-zero distribution, so a continuous minimizer
$t(\delta)$ exists on their span. The derivative in each $t_e$ is $p_+-p_-$, which gives
the first match.

For the second match we take $0\ne\xi_i^\pm\in\bigwedge^i U_i^\pm$, put
$\Delta_i=a_i-a_{i+1}$, and define on each edge
\[
 g_\pm(u)=\sum_{i<m}\Delta_i\log\|({\textstyle\bigwedge}^{i} D(u))\xi_i^\pm\|^2
         =\log\sum_{b\in B} C_b^\pm e^{b\cdot u},
\]
for a common exponent set $B$: each squared minor scales by the exponential of its
multidegree paired with $u$, and the gaps $\Delta_i$ are nonnegative integers. With
$n=(n_a)_a$,
\[
 w_+=a_m n+\nabla g_+(t+\delta),\qquad
 -w_-=a_m n+\nabla g_-(t-\delta).
\]
To see this, write $P_U$ for the orthogonal projection onto $U$. Differentiating a log
squared wedge norm in coordinate $a$ gives the trace of $P_{h,a}$ on the scaled subspace,
since in an orthonormal wedge the derivative sums the expectations of $P_{h,a}$ on the
individual vectors. Now $A_+=a_m I+\sum_{i<m}\Delta_i P_{D(\ell_+)U_i^+}$, and on the dual
side the same expansion for $-A_-^{\mathsf T}$ uses the annihilators $U_i^-$, which scale
by $D(-\ell_-)=D(t-\delta)$.

For fixed $t$, we minimize $g_+(t+\delta)+g_-(t-\delta)$ over $\delta\in\Span(B-B)$.
Its exponent set $B-B$ is symmetric, which gives a continuous minimizer $\delta(t)$ and
equality of gradients. This minimizer is bounded uniformly in $t$. Otherwise, take a
sequence with $\|\delta\|\to\infty$ and $\delta/\|\delta\|\to z$. The laws $P,Q$ on $B$
of the normalized summands of $g_+(t+\delta)$ and $g_-(t-\delta)$ have equal means, yet
\[
        \frac{P(b)}{Q(b)}\ \propto\ \frac{C_b^+}{C_b^-}\,e^{2b\cdot\delta}.
\]
Eventually every strict increase in $b\cdot z$ increases this ratio. Since $z$ is a unit
vector in $\Span(B-B)$, the function $b\mapsto b\cdot z$ is nonconstant on $B$. Pairing
two independent samples shows that the covariance under $Q$ of $b\cdot z$ with $P/Q$ is
strictly positive, contradicting equal means. Brouwer's theorem on a ball containing the
image of $\delta\mapsto\delta(t(\delta))$ now yields both matches simultaneously.

The expected total weights therefore sum to zero. In the orthogonal splittings they are
averages of nonnegative coordinate weights with squared-amplitude probabilities, so every
occupied weight is zero. By the splitting argument of Lemma~\ref{lem:flagboundary}, applied
independently to the slots, the original weight-zero part lies in the same local orbit.
This transfers back to the residue field; in particular, every flattening rank survives.
Applying the Hilbert--Mumford criterion~\cite[Theorem~1.4]{kempf} with any
closed orbit in $\overline{Gx}$ as target shows that such a limit reaches it.
Since the stars remain nonzero, the target cannot be the zero orbit.
\end{proof}

Finally, we compare reductions of integral tuples, as needed in the proof of
Theorem~\ref{thm:lift}. Let $R$ be a mixed-characteristic discrete valuation ring with finite residue
field, and write $\bar x$ for the reduction of $x\in X(R)$ modulo its maximal ideal.

\begin{lemma}[Reduction of integral tuples]\label{lem:integral}\resultmark{Lemma}
If $x,x'\in X(R)$ agree on all $G$-invariant polynomials with coefficients in the
fraction field of $R$, then
$\overline{G\bar x}$ and $\overline{G\bar x'}$ have the same unique closed orbit.
After finite extension each point of this orbit lifts to an integral point of $Gx$.
\end{lemma}
\begin{proof}
Each closure contains a closed orbit of minimal dimension. Suppose that two chosen orbits
differ. We define both over a finite extension of the residue field and extend $R$
accordingly; equality of invariants persists, since invariance in each degree is a system
of linear equations. The disjoint union of these orbits in the special fibre carries an
invariant idempotent taking the values zero and one on them, respectively. By power
reductivity \cite[Theorem~12 and Proposition~6]{power} applied to the surjection from
$R[X]$ onto the coordinate ring of the union, a positive power of the idempotent (hence
the idempotent itself) lifts to a $G$-invariant polynomial over $R$. Its reduction is
constant on each orbit closure, contradicting agreement at $x,x'$. Taking $x'=x$ gives
uniqueness.

To lift a one-parameter limit of the reduction, we lift its adapted bases and
evaluate the subgroup at $\pi^{1/M}$, where $\pi$ is a uniformizer and $M$ exceeds
all absolute coordinate weights. Negative-weight entries are divisible by $\pi$ and still
vanish on reduction, positive-weight entries disappear, and weight-zero entries survive
unchanged. By Theorem~\ref{thm:flag} this reaches the closed orbit; lifting a final change
of basis over a finite extension gives any desired point.
\end{proof}
\end{document}